\documentclass[11pt]{article}

\usepackage[margin=1in]{geometry}
\usepackage{amsmath}
\usepackage{amssymb}
\usepackage{graphicx}
\usepackage{array}
\usepackage{algorithm}
\usepackage{algorithmic}
\usepackage[numbers,sort&compress]{natbib}
\usepackage{xcolor}
\usepackage{etoolbox}
\usepackage[hidelinks]{hyperref}
\usepackage{caption}
\usepackage[section]{placeins}
\usepackage{float}
\IfFileExists{microtype.sty}{\usepackage{microtype}}{}
\makeatletter
\def\swe@medium{m}
\DeclareRobustCommand{\unit}[1]{\ensuremath{\ifx\f@series\swe@medium\mathrm{#1}\else\mathbf{#1}\fi}}
\makeatother
\DeclareRobustCommand{\vec}[1]{\ensuremath{\boldsymbol{#1}}}
\newcommand{\introduction}{\section{Introduction}}
\newcommand{\conclusions}[1][Conclusions]{\section{#1}}
\newcommand{\tophline}{\hline\noalign{\vspace{1mm}}}
\newcommand{\middlehline}{\noalign{\vspace{1mm}}\hline\noalign{\vspace{1mm}}}
\newcommand{\bottomhline}{\noalign{\vspace{1mm}}\hline}
\newcommand{\belowtable}[1]{\par\vspace{1ex}\parbox{\linewidth}{\raggedright\scriptsize #1}}
\AtBeginEnvironment{tabular}{\footnotesize}
\title{GeoSWE: memory-efficient multi-GPU flood simulation from county to continent
         with~the~full shallow-water equations}
\author{\large Peng Chen\\[4pt]
        \normalsize School of Computational Science and Engineering\\
        \normalsize Georgia Institute of Technology, Atlanta, GA 30332, USA\\
        \normalsize \texttt{pchen402@gatech.edu}
        }
\date{}

\begin{document}
\maketitle

\begin{abstract}
Simulating floods at continental scale while resolving local flow paths can require billions of grid cells.
At this scale, flood models have typically simplified the governing equations, simulated regions separately, or
relied on supercomputers. We present GeoSWE, a new open-source model that solves the full shallow-water equations
over one coupled continental domain on a single node with several graphics processing units (GPUs). GeoSWE stores
only land and nearshore cells, in compact arrays that take about 50 bytes of GPU memory per cell on large domains.
Where tide-gauge records are available, they prescribe the water level along the shoreline, so the open ocean can
be left out. With radar rainfall, GeoSWE simulates 72\,\unit{h} of Hurricane
Helene (2024) over Pinellas County, Florida, at 3\,\unit{m} on one GPU, over Florida at 10\,\unit{m} on four,
and over the conterminous United States at 30\,\unit{m} on eight. The continental run, a test of computational
capacity with 8.88 billion cells, takes 8.9\,\unit{h}, eight times faster than real time. In a synthetic test,
the solver scales to one trillion cells on 128 nodes of the Frontier supercomputer with 97\,\% weak-scaling
efficiency. In a benchmark on the Pinellas grid, GeoSWE is more than twice as fast per step as
three other open-source GPU models on the same cells. Leaving out 41\,\% of the cells makes it more than three
times as fast as these models, with at least a third less memory per GPU, and changes maximum depths on land by
about 1\,\unit{cm} (root mean square). In steady rain-driven flow on a slope, its depths differ from a reference
solution by less than 1\,\% on average. Together, these results show that full shallow-water simulation of a
continental domain is possible on a single node, which brings repeated large simulations for calibration, what-if
analysis, and machine learning within reach.
\end{abstract}

\introduction
\label{sec:intro}

A single storm can flood a coast and, within a few days, mountain valleys hundreds of kilometers away. In
September 2024, Hurricane Helene produced coastal inundation depths approaching 5\,\unit{m} along parts of
Florida's Gulf Coast. Rainfall before and during the storm caused catastrophic flooding in the southern
Appalachians, about 600\,\unit{km} from the landfall site \citep{hagen2026helene}. Simulating such an event as a
whole requires a domain that extends from the coast to the mountains and a grid that resolves local flow paths.
The number of cells then grows quickly. At 3\,\unit{m} resolution, a rectangular grid around Pinellas County,
Florida, contains 214~million cells. At 30\,\unit{m}, a grid encompassing the conterminous United States (CONUS)
contains 15~billion.

Three common approaches have enabled flood simulation at these scales. The first simplifies the
governing equations. The 30\,\unit{m} flood maps of CONUS and the globe by
\citet{wing2017validation, wing2024global} use the local-inertial approximation to the shallow-water
equations (SWE). This approximation omits the advective momentum terms, which can be important in
rapidly varying flows and near steep fronts \citep{leijnse2021sfincs}. A second approach is to simulate
regions separately. The global model of \citet{wing2024global} divides rivers and coasts into overlapping
domains, and a flood reanalysis for CONUS solves the full SWE at 10\,\unit{m} separately in each
hydrologic subregion \citep{ghimire2024conus}. A third approach uses supercomputers to solve the full
SWE on large grids. TRITON has simulated a river basin with 33~billion cells \citep{kao2023scaling},
and SERGHEI a synthetic dam break with 786~billion cells on 6,144 graphics processing units (GPUs)
\citep{villalobos2025portability}.

None of these studies solves the full SWE over one coupled continental domain on a single computing node. In a
coupled domain, the flow between regions is part of the solution and need not be prescribed where the regions
meet. A run that fits on one node can be repeated without a supercomputer, since nodes with eight GPUs of the
type used here can be rented from commercial cloud providers \citep{awsg7e, googleg4}. For applications
that require repeated simulations, such as calibration, what-if analysis, and the training of
machine-learning models, the principal computational constraints are execution time and GPU memory.

We met the first of these constraints in our own work. To train CLDNet \citep{si2026cldnet}, a flood prediction
model for the Des Plaines River basin near Chicago, we simulated 114 storms with the GPU-based flood model
SynxFlow \citep{xia2019hipims, synxflow2023}. With 4.2~million cells at 30\,\unit{m}, each 96\,\unit{h}
simulation took about 55\,\unit{min} on one GPU. At 3\,\unit{m}, Pinellas County has 125.6~million cells on land
and near the shore, thirty times as many, and finer cells generally require shorter time steps. To reduce the
cost of reading and writing large spatial datasets, we added binary input and output to SynxFlow for the
Pinellas simulations. Even with this modification, time integration and file access limited the number of storms
we could simulate.

GPU memory capacity becomes increasingly restrictive as the domain expands. On a regular raster, the
position of a cell in memory determines the positions of its neighbors. TRITON and SERGHEI use this
property to access neighboring cells directly and store the full
bounding rectangle \citep{morales2021triton, caviedes2023serghei}. Along an irregular coast, much of this
rectangle can lie outside the region of interest: the Florida domain in this study occupies only 31\,\% of it.
SynxFlow excludes cells without data but explicitly stores the connections between the remaining cells.
For the 8.88~billion cells simulated over CONUS, an additional 10~bytes per cell would require about
89\,\unit{GB}, most of the memory of one GPU in the CONUS simulation.
A model can fit such a domain on one node if it leaves out the cells it does not need and stores the others
compactly. Excluding the open ocean also requires a boundary that follows the coast through the interior of the
raster and accommodates water levels that vary in space and time.

We present GeoSWE (Geophysical Shallow-Water Engine), a new open-source flood model implemented in Python with
its own GPU kernels. The numerical method is an established first-order well-balanced
Godunov scheme. GeoSWE and SynxFlow both use the surface reconstruction of
\citet{xia2017efficient} and the implicit friction update of \citet{xia2018friction}. GeoSWE's principal computational contribution is a compact representation of irregular
domains that retains the local structure of the raster. It stores only the cells selected for the simulation, the
\emph{active set} (here land and nearshore waters), and a two-cell border around them, the \emph{halo}. GeoSWE
packs these cells row by row into one-dimensional arrays, the compressed mesh, and locates their neighbors by
short relative offsets.

On the seaward side, the active set ends at a band of cells that follows the shoreline, the \emph{coastal ring}, where
GeoSWE prescribes water levels interpolated from tide gauges. Where suitable gauge records are available, coastal
floods can thus be simulated without a separate ocean model. The mesh is built once for a domain and serves every
storm whose flow paths and flooded areas lie inside the active set.

\begin{figure}[!htbp]
  \centering
  \includegraphics[width=\linewidth]{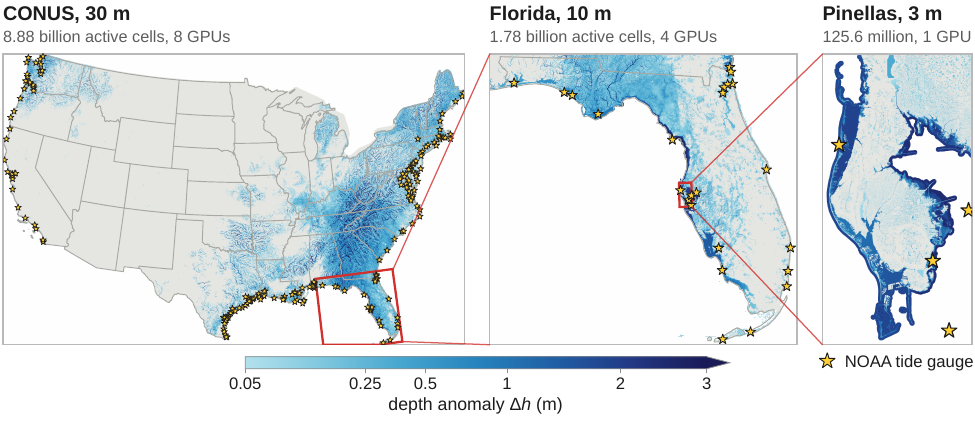}
  \caption{Modeled flooding near $t=52\,\unit{h}$ in three 72\,\unit{h} simulations of Hurricane Helene.
  From left to right: the conterminous United States (CONUS) at 30\,\unit{m}, Florida at 10\,\unit{m},
  and Pinellas County at 3\,\unit{m}. Color shows the depth anomaly
  $\Delta h=h(t)-h(t_0)$ on land, in bays, and in the nearshore band; the open ocean is not
  simulated. Tide gauges of the National Oceanic and
  Atmospheric Administration (NOAA) drive the coastal boundary. The rectangles
  locate the two smaller domains, which are independent runs. State borders: U.S.\ Census Bureau.}
  \label{fig:cascade}
\end{figure}

We test GeoSWE for capacity, speed, and accuracy. For capacity, three independent 72\,\unit{h} simulations of
Hurricane Helene each run on a single node: Pinellas County at 3\,\unit{m} on one GPU, Florida at 10\,\unit{m}
on four, and CONUS at 30\,\unit{m} on eight (Fig.~\ref{fig:cascade}). For speed, a benchmark on the Pinellas
grid compares GeoSWE with SynxFlow, which we used before, and with TRITON and SERGHEI, which have run the
largest single domains cited above. It has two one-hour cases. In the \emph{standing-tide} case, which we use to
compare the speed of the codes, heavy rain falls on a coast that a raised tide has already flooded. In the
\emph{rain-driven} case, still heavier rain falls on dry land. For accuracy, we measure how much leaving out the
cells beyond the active set changes the water depths in both cases, and we compare the depths of all four codes
with a reference solution in steady \emph{sheet flow}, the shallow layer of rainwater that crosses the land
before collecting in channels.

The main contributions are:
\begin{enumerate}
\item We develop a compact storage scheme for irregular raster domains. In the Pinellas benchmark, each
  additional cell takes about 49~bytes of GPU memory, compared with 60 to 145~bytes in the other three codes.
  Once the mesh is saved, runs start in seconds on the county grid and in about two minutes on CONUS.
\item We prescribe coastal water levels from tide gauges on a ring of cells that follows the shoreline. The grid
  can end there, so the open ocean need not be stored or advanced. The released versions of the other three
  codes have no built-in equivalent.
\item We compare GeoSWE with three open-source GPU codes in a benchmark on Pinellas County. In the standing-tide
  case, it is more than twice as fast per step as TRITON and SERGHEI and more than ten times as fast as SynxFlow
  on the same cells. Leaving out 41\,\% of the cells makes it more than three times as fast as TRITON and
  SERGHEI and changes maximum depths on land by about 1\,\unit{cm} (root mean square). In steady sheet flow, its
  mean absolute relative depth error is below 1\,\%.
\item We simulate 72\,\unit{h} of Hurricane Helene over CONUS in one coupled domain of 8.88~billion cells on one
  eight-GPU node, eight times faster than real time. In a separate synthetic test, GeoSWE scales to
  1.02~trillion cells on 128 nodes of the Frontier supercomputer (512 AMD GPUs) with a weak-scaling efficiency
  of 97\,\%.
\end{enumerate}

\section{Related work}
\label{sec:related}

Table~\ref{tab:relwork} groups the flood models most relevant to this study.
TRITON, SynxFlow, and SERGHEI are the full-SWE GPU codes closest to GeoSWE
\citep{morales2021triton, caviedes2023serghei, villalobos2025portability, synxflow2023, xia2019hipims}. They differ in how they store the grid and in how they compute the fluxes, and we run them
on the same type of machine in Sect.~\ref{sec:benchmark}. The adaptive mesh refinement (AMR)
of GeoClaw and the unstructured mesh of HEC-RAS 2D, with property tables for the terrain
within each cell, are complementary strategies
\citep{berger2011geoclaw, leveque2011acta, brunner2016hecras, usace2025gpu}.

\begin{table}[!htbp]
\centering
\caption{Model classes considered in this study and their relation to GeoSWE.
Descriptions refer to the sources and versions cited.}
\label{tab:relwork}
\setlength{\tabcolsep}{5pt}
\ifdefined\CopernicusInfo\linespread{1.15}\selectfont\fi
\begin{tabular}{@{}>{\raggedright\arraybackslash}p{0.20\linewidth}
                  >{\raggedright\arraybackslash}p{0.13\linewidth}
                  >{\raggedright\arraybackslash}p{0.20\linewidth}
                  >{\raggedright\arraybackslash}p{0.19\linewidth}
                  >{\raggedright\arraybackslash}p{0.19\linewidth}@{}}
\tophline
Code or class & Physics & Domain representation & Scale demonstrated in the cited source & Role in this paper \\
\middlehline
\multicolumn{5}{@{}l}{\textit{(i) Full nonlinear shallow-water solvers}} \\
TRITON \citep{morales2021triton} & full SWE & full rectangle & county, 68~million cells; river basin, 33~billion cells \citep{kao2023scaling} & benchmarked \\
SynxFlow / HiPIMS \citep{xia2019hipims, xing2019cityscale, synxflow2023} & full SWE & raster cells with data, stored as a general mesh & city, 67~million cells; river basin, 100~million cells & benchmarked \\
SERGHEI \citep{caviedes2023serghei, villalobos2025portability} & full SWE & full rectangle & synthetic dam break, 786~billion cells on 1,024 nodes & benchmarked \\
GeoClaw / Clawpack \citep{berger2011geoclaw, gonzalez2011validation} & full SWE & patch-based AMR & tsunamis and dam-break floods; validated on national tsunami benchmarks & discussed: adaptive refinement; the public release runs on CPUs, and \citet{qin2019gpu} report a GPU version \\
HEC-RAS 2D \citep{brunner2016hecras, usace2025gpu} & full SWE & unstructured mesh, tables for the terrain within a cell & not stated in the manuals; GPU solver in beta \citep{usace2025gpu} & discussed: operational standard \\[1.5mm]
\multicolumn{5}{@{}l}{\textit{(ii) Reduced-physics models}} \\
Fathom / local-inertial LISFLOOD-FP \citep{bates2010inertial, wing2017validation, wing2024global} & local inertial & regular grid; global model split into overlapping domains & flood maps of CONUS and the globe at 30\,\unit{m} & discussed: maps for return periods, not for one storm \\
SFINCS \citep{leijnse2021sfincs, sfincsdoc} & simplified SWE, advection optional & regular grid; user can leave out cells & coastal city; up to a few million cells & discussed: coastal levels at chosen cells \\
CaMa-Flood \citep{yamazaki2011cama} & river routing and floodplain storage & unit-catchment network & global & discussed: not a 2D SWE solver \\[1.5mm]
\multicolumn{5}{@{}l}{\textit{(iii) Terrain-based and empirical methods}} \\
HAND / GeoFlood \citep{nobre2011hand, zheng2018geoflood} & terrain heuristic (no momentum) & raster post-processing & catchment & out of scope: not hydrodynamic \\[1.5mm]
\multicolumn{5}{@{}l}{\textit{(iv) This paper}} \\
GeoSWE & full SWE & compressed active-cell mesh & county--continent on one node; synthetic lake, 1.02~trillion cells on 128 nodes & -- \\
\bottomhline
\end{tabular}
\end{table}

Reduced-physics models trade momentum terms for cost. The local-inertial
formulation of LISFLOOD-FP omits advective momentum \citep{bates2010inertial}, SFINCS treats it as an option
\citep{leijnse2021sfincs, sfincsdoc}, and Fathom uses the local-inertial equations for its
flood maps of CONUS and the globe \citep{wing2017validation, wing2024global}.
LISFLOOD-FP~8.0 also includes full-SWE finite-volume and discontinuous Galerkin
solvers \citep{shaw2021lisflood8}. HAND (height above nearest drainage) and GeoFlood
map inundation from terrain without solving momentum
\citep{nobre2011hand, zheng2018geoflood}.

There are several ways to avoid advancing a full rectangle of cells. Adaptive mesh refinement
concentrates resolution where it is needed, while dynamic sparse methods can skip unchanged
blocks or add tiles as the wet front advances
\citep{museth2013vdb, brodtkorb2012efficient, saetra2013sparse}. Adding tiles during a run
makes the storage requirement depend on how the flood develops. A different choice is to
specify the domain in advance. SFINCS, for instance, allows users to exclude deep water and to
prescribe water levels at selected cells \citep{leijnse2021sfincs, sfincsdoc}.

GeoSWE also fixes the domain in advance. Its storage scheme takes advantage of the uniform
raster spacing and the order of cells within each row. The bed and flow variables share the
same numbering, so neither requires a full rectangular array on the GPU. Relative offsets
retain the connections across irregular rows, while regular stretches of the raster permit
direct indexing. This approach makes the mesh size predictable and allows reuse across events,
at the cost of retaining dry cells throughout the run. The boundary must be chosen with care
because it can affect depths even inside the active set (Sect.~\ref{sec:maskbias}).

Coastal flood models differ in both the source of the prescribed water levels and the location at
which they are imposed. In some studies, an ocean model supplies the water levels at the seaward
boundary \citep{zhuge2024macau, shen2022norfolk}. In the GeoSWE applications, tide-gauge records
supply these levels along a ring of active cells that follows the coast independently of the edges
of the raster. To our knowledge, none of the full-SWE studies reviewed here combines spatially
varying rainfall and observed water levels along an interior coastal boundary in a single coupled
continental domain on one multi-GPU node.

\section{Governing equations and numerical method}
\label{sec:method}

GeoSWE can store a grid in two ways. The \emph{dense} layout stores the full rectangle, and the \emph{flat} layout
packs the cells chosen for the simulation, all or part of the rectangle, into one-dimensional arrays (Sect.~\ref{sec:compressed}). Both use the same
cell-centered finite-volume discretization on a uniform Cartesian grid with spacings $\Delta x$ and $\Delta y$. We combine a
Harten--Lax--van Leer--contact (HLLC) Riemann solver with a well-balanced reconstruction of the water
surface over variable terrain.
A Courant--Friedrichs--Lewy (CFL) condition limits the time step, and a point-implicit
update accounts for bed friction. We use first-order reconstruction and forward Euler
time stepping throughout the benchmarks, scaling tests, and applications so that the
order of the scheme stays the same across layouts. Appendix~\ref{app:highorder} examines
higher-order reconstruction separately.

\subsection{Continuous formulation and source terms}
\label{sec:governing}

GeoSWE solves the two-dimensional nonlinear shallow-water equations in conservative form. With
water depth $h(x,y,t)$, depth-integrated discharges $hu$ and $hv$, depth-averaged
velocities $u$ and $v$, bed elevation $b(x,y)$, gravitational
acceleration $g$, and conserved vector $\vec{q}=(h,\,hu,\,hv)^{\mathrm{T}}$,
\begin{equation}
\label{eq:swe}
\partial_t \vec{q}
+ \partial_x \vec{F}(\vec{q})
+ \partial_y \vec{G}(\vec{q})
= \vec{S}_{\mathrm{b}} + \vec{S}_{\mathrm{f}} + \vec{S}_{\mathrm{r}} ,
\end{equation}
with physical fluxes
\begin{equation}
\vec{F}=\begin{pmatrix} hu \\[2pt] hu^2 + \tfrac12 g h^2 \\[2pt] huv \end{pmatrix},
\qquad
\vec{G}=\begin{pmatrix} hv \\[2pt] huv \\[2pt] hv^2 + \tfrac12 g h^2 \end{pmatrix}.
\end{equation}

The topographic source is
\begin{equation}
\label{eq:bedsrc}
\vec{S}_{\mathrm{b}} = \big(0,\; -g h\,\partial_x b,\; -g h\,\partial_y b\big)^{\mathrm{T}} .
\end{equation}
In the absence of rainfall and losses, Eqs.~(\ref{eq:swe})--(\ref{eq:bedsrc}) admit a lake at
rest, with $u=v=0$ and $h+b=\eta=\text{const}$ in the wet cells. The pressure gradient then
balances the bed-slope source $\vec{S}_{\mathrm{b}}$. A \emph{well-balanced} scheme preserves this
balance on the discrete grid. Bed friction follows Manning's
law \citep{manning1891formula, chow1959openchannel, xia2017efficient},
\begin{equation}
\label{eq:friction}
\vec{S}_{\mathrm{f}} = \Big(0,\; -C_{\mathrm{f}}\,u\,\lVert\vec{u}\rVert,\; -C_{\mathrm{f}}\,v\,\lVert\vec{u}\rVert\Big)^{\mathrm{T}},
\qquad
C_{\mathrm{f}} = \frac{g\,n^2}{h^{1/3}},
\end{equation}
with $n$ the spatially varying roughness coefficient and
$\lVert\vec{u}\rVert=\sqrt{u^2+v^2}$.
The mass source
\begin{equation}
\label{eq:rain}
\vec{S}_{\mathrm{r}} = \big(r(x,y,t),\;0,\;0\big)^{\mathrm{T}}
\end{equation}
carries a gridded rainfall rate $r$ (\unit{m\,s^{-1}}), held constant
between the time slices of the Multi-Radar Multi-Sensor (MRMS) precipitation
product of the National Oceanic and Atmospheric Administration (NOAA) \citep{zhang2016mrms}. Rainfall adds depth but no horizontal momentum, so
velocity falls as depth rises. Land losses are optional and act in a separate stage after the flow
update (Algorithm~\ref{alg:step}, step~7); they lower the depth and keep the velocity. The Pinellas
event run uses Green--Ampt infiltration \citep{green1911studies} (Appendix~\ref{app:ga}). The Florida
run uses a constant loss rate on land, the \emph{recession sink}, and a cap on the depth in closed
karst basins (Appendix~\ref{app:florida-losses}).

\subsection{HLLC approximate-Riemann flux}
\label{sec:hllc}

GeoSWE computes each face flux with the HLLC approximate Riemann solver
\citep{toro1994hllc, toro2009riemann}, the contact-restoring extension of the
Harten--Lax--van~Leer (HLL) solver \citep{harten1983hll}. In a face-aligned frame with
normal velocity $u_{\mathrm{N}}$ and transverse velocity $u_{\mathrm{T}}$, the left and right face states are
$(h_{\mathrm{L}},u_{\mathrm{N,L}},u_{\mathrm{T,L}})$ and $(h_{\mathrm{R}},u_{\mathrm{N,R}},u_{\mathrm{T,R}})$. With gravity-wave speeds
$a_{\mathrm{L,R}}=\sqrt{g h_{\mathrm{L,R}}}$, GeoSWE uses the two-rarefaction wave-speed estimates
\begin{align}
u_* &= \tfrac12(u_{\mathrm{N,L}}+u_{\mathrm{N,R}}) + a_{\mathrm{L}} - a_{\mathrm{R}}, &
h_*  &= \frac{1}{g}\Big[\tfrac12(a_{\mathrm{L}}+a_{\mathrm{R}}) + \tfrac14(u_{\mathrm{N,L}}-u_{\mathrm{N,R}})\Big]_+^2, \\
S_{\mathrm{L}} &= \min\!\big(u_{\mathrm{N,L}}-a_{\mathrm{L}},\; u_*-a_*\big), &
S_{\mathrm{R}} &= \max\!\big(u_{\mathrm{N,R}}+a_{\mathrm{R}},\; u_*+a_*\big),
\end{align}
with $a_*=\sqrt{g h_*}$ and $[x]_+=\max(0,x)$, and the contact (middle) wave
speed
\begin{equation}
S_{\mathrm{M}} = \frac{S_{\mathrm{L}} h_{\mathrm{R}} (u_{\mathrm{N,R}}-S_{\mathrm{R}}) - S_{\mathrm{R}} h_{\mathrm{L}} (u_{\mathrm{N,L}}-S_{\mathrm{L}})}
           {h_{\mathrm{R}} (u_{\mathrm{N,R}}-S_{\mathrm{R}}) - h_{\mathrm{L}} (u_{\mathrm{N,L}}-S_{\mathrm{L}})} .
\end{equation}
Dry-front states use the standard dry-bed wave speeds
($S_{\mathrm{L}} = u_{\mathrm{N,R}}-2a_{\mathrm{R}}$ when the left state is dry, $S_{\mathrm{R}} = u_{\mathrm{N,L}}+2a_{\mathrm{L}}$ when the
right state is dry, and $S_{\mathrm{L}}=S_{\mathrm{R}}=0$ when both are dry). A face state counts as dry
when its reconstructed depth is at most the depth floor $h_{\min}$ (Sect.~\ref{sec:time}). When both
states are dry, the flux is $\vec{F}_{\mathrm{L}}$ and $S_{\mathrm{M}}$ is not needed. Otherwise, if
the denominator of $S_{\mathrm{M}}$ is at most $10^{-14}$ in magnitude, GeoSWE uses the mean of
the two normal velocities for $S_{\mathrm{M}}$. The HLLC flux is then
\begin{equation}
\label{eq:hllcflux}
\vec{F}^{\mathrm{HLLC}} =
\begin{cases}
\vec{F}_{\mathrm{L}}, & 0 \le S_{\mathrm{L}},\\
\vec{F}_{\mathrm{L}} + S_{\mathrm{L}}(\vec{q}_{\mathrm{L}}^{*}-\vec{q}_{\mathrm{L}}), & S_{\mathrm{L}} \le 0 \le S_{\mathrm{M}},\\
\vec{F}_{\mathrm{R}} + S_{\mathrm{R}}(\vec{q}_{\mathrm{R}}^{*}-\vec{q}_{\mathrm{R}}), & S_{\mathrm{M}} \le 0 \le S_{\mathrm{R}},\\
\vec{F}_{\mathrm{R}}, & 0 \ge S_{\mathrm{R}},
\end{cases}
\end{equation}
where the star states use the HLLC factor
$h_K^{*}=h_K (S_K-u_{\mathrm{N},K})/(S_K-S_{\mathrm{M}})$ for $K\in\{\mathrm{L},\mathrm{R}\}$, the normal momentum
$h_K^{*} S_{\mathrm{M}}$, and the transverse momentum advected with $u_{\mathrm{T},K}$. The $y$-face flux is obtained by exchanging the normal and transverse components.

\subsection{Well-balanced surface-reconstruction method (SRM)}
\label{sec:wb}

To preserve the lake-at-rest state over a variable bed, GeoSWE forms the face states of
Eq.~(\ref{eq:hllcflux}) with the SRM of \citet{xia2017efficient}, which
is related to the Audusse hydrostatic reconstruction \citep{audusse2004fast} and the
Liang--Marche treatment \citep{liang2009numerical}. The face between cells $i$ and $j$
has
\begin{equation}
\label{eq:srmbed}
z_{\mathrm{f}} = \max(b_i,\,b_j),
\qquad
\Delta z = \Big(b_j - \tfrac{\Delta x}{2}\,\partial_x b\big|_j\Big)
         - \Big(b_i + \tfrac{\Delta x}{2}\,\partial_x b\big|_i\Big) ,
\end{equation}
where $z_{\mathrm{f}}$ is the interface bed level and $\Delta z$ the jump left by reconstructing the
bed linearly to the face from each side, with $\partial_x b$ the central difference of
the bed at each cell. The part of the cell-centered bed step that the linear gradients
account for is $\delta=(b_j-b_i)-\Delta z=\tfrac{\Delta x}{2}
(\partial_x b|_i+\partial_x b|_j)$. The free surfaces are corrected before the depths
are formed,
\begin{equation}
\label{eq:srmeta}
\eta_i^{\mathrm{f}} = \eta_i + \max\!\big(0,\ \min(\delta,\ \eta_j-\eta_i)\big),
\qquad
h_i^{\mathrm{f}} = \max\!\big(0,\ \eta_i^{\mathrm{f}} - z_{\mathrm{f}}\big),
\end{equation}
and symmetrically for $j$ with $\delta$ negated. Only the depth is
reconstructed: the face momentum is $h_i^{\mathrm{f}}\vec{u}_i$ with the cell-centered
velocity. The per-face bed-slope source for cell $i$ uses a clipped interface bed
$z_{\mathrm{f}}^{*}=z_{\mathrm{f}}-\delta z_i$,
\begin{equation}
\label{eq:srmsrc}
\delta z_i = \max\!\big(0,\ \min(\Delta z,\ z_{\mathrm{f}}-\eta_i)\big),
\qquad
S_{\mathrm{b}}^{\mathrm{face}} = \tfrac12\, g\,(h_i^{\mathrm{f}}+h_i)\,(z_{\mathrm{f}}^{*} - b_i),
\end{equation}
with the $\Delta z$ argument dropped when the neighbor is dry. A face
whose two cells are dry contributes neither flux nor source.
Equations~(\ref{eq:srmbed})--(\ref{eq:srmsrc}) are written for an $x$-face; the
$y$-direction is analogous. After division by $\Delta x$ and assembly with the
same sign as the flux difference, these face contributions cancel the
pressure-gradient flux difference when $\eta$ is constant and
$\vec{u}=0$.

\subsection{Time integration, CFL condition, and depth floors}
\label{sec:time}

Time integration is explicit forward Euler. Let $\mathcal{R}$ be the discrete residual
of the hyperbolic part of Eq.~(\ref{eq:swe}): the \emph{negative} numerical flux
divergence plus the discretized bed-slope source. A CFL condition on the cell
wave-speed estimate limits the time step,
\begin{equation}
\label{eq:cfl}
\Delta t_{\mathrm{CFL}} = \mathrm{CFL}\cdot
\frac{\min(\Delta x,\Delta y)}
     {\max_{\,h \ge h_{\min}}\big(\,V(\tilde u,\tilde v) + \sqrt{g h}\,\big)} ,
\qquad (\tilde u,\tilde v)=\frac{(hu,hv)}{\max(h,\,h_{\min})}.
\end{equation}
The dense layout uses the velocity norm $V=\max(|u|,|v|)$; the flat layout can use that norm
or the more conservative $\sqrt{u^2+v^2}$. All GeoSWE runs of the benchmark use the former, and the
three applications use the latter.

The depth floor $h_{\min}$ controls wetting and drying. A cell with
$h<h_{\min}$ is treated as dry: its momentum is set to zero, and a face between two
dry cells carries no flux. The cell keeps its depth, and a flux from a neighbor can
still wet it. A negative depth left by the explicit update is reset to zero, which can add a
small amount of mass. The floor in the velocity denominator of Eq.~(\ref{eq:cfl}), the \emph{CFL floor}, can be set separately. The benchmark
and the applications use $10^{-6}\,\unit{m}$ for both floors.
Appendix~\ref{app:hmin} tests a larger floor.

\subsection{Implicit Manning friction}
\label{sec:friction}

The friction term of Eq.~(\ref{eq:friction}) is stiff for small $h$, so GeoSWE updates it
point-implicitly per cell after the hyperbolic update, following
\citet{xia2017efficient}. Let $\vec{U}^{*}$ be the depth-averaged
velocity after the hyperbolic and rainfall update of Algorithm~\ref{alg:step}, and let
$C_{\mathrm{f}}^{\mathrm{imp}}=g n^2 h^{-4/3}$. The friction update solves
\begin{equation}
\label{eq:fricimp}
\vec{U}^{n+1} = \vec{U}^{*}
- \Delta t\, C_{\mathrm{f}}^{\mathrm{imp}}\,\lVert\vec{U}^{n+1}\rVert\,\vec{U}^{n+1}
\end{equation}
in closed form, as \citet{xia2018friction} do. Because the drag is collinear with the
velocity, writing $\vec{U}^{n+1}=\alpha\,\vec{U}^{*}$ reduces
Eq.~(\ref{eq:fricimp}) to a scalar quadratic in $\alpha$ whose physical root is
\begin{equation}
\alpha = \frac{2}{\sqrt{1+2\kappa}+1},
\qquad
\kappa = 2\,\Delta t\,C_{\mathrm{f}}^{\mathrm{imp}}\lVert\vec{U}^{*}\rVert .
\end{equation}
Sharp steps in the digital elevation model (DEM) can produce transient high speeds.
Where $\lVert\vec{U}^{*}\rVert$ exceeds a velocity cap,
15\,\unit{m\,s^{-1}} in the benchmark and the applications, $n$ is raised locally, as in SynxFlow \citep{synxflow2023}, to
$\max(n,n_{\mathrm{cri}})$ with
$n_{\mathrm{cri}}=(\Delta t\,g\,h^{-4/3}\lVert\vec{U}^{*}\rVert)^{-1/2}$, which
damps the excess over several steps instead of clipping the velocity. In the Pinellas runs where we counted it, this safeguard
acted rarely (Appendix~\ref{app:runconfig}).

\subsection{Boundary conditions and the gauge-driven coastal ring}
\label{sec:bc}

GeoSWE provides four treatments for the outer edges of the domain. The coastal ring, described
below, prescribes water levels along a separate boundary inside the grid.
\begin{itemize}
\item \textbf{Closed / wall}: mirror the depth and reflect the normal momentum
      ($h_{\mathrm{g}}=h_{\mathrm{i}}$, $(hu_{\mathrm{N}})_{\mathrm{g}}=-(hu_{\mathrm{N}})_{\mathrm{i}}$,
      $(hu_{\mathrm{T}})_{\mathrm{g}}=(hu_{\mathrm{T}})_{\mathrm{i}}$, with g for the ghost cell and i for the
      interior cell), giving zero normal mass flux.
\item \textbf{Open / extrapolate}: zero-gradient ghost
      ($\vec{q}_{\mathrm{g}}=\vec{q}_{\mathrm{i}}$) on a ghost bed replicated from the adjacent
      interior cell.
\item \textbf{Discharge inlet}: one or more cell sets, each with a
      prescribed discharge $Q(t)$, split across the inlet by depth and imposed
      on its ghost cells as a normal unit discharge $q_{\mathrm{N}}=hu_{\mathrm{N}}$, with the depth
      taken from the interior.
\item \textbf{Open-boundary sponge}: a relaxation band at open edges that damps
      outgoing waves toward an ambient state
      $\vec{q}_{\mathrm{amb}}=(h_{\mathrm{amb}},0,0)$. Once per step the band
      applies
      $\vec{q}\leftarrow(1-\lambda)\,\vec{q}+\lambda\,\vec{q}_{\mathrm{amb}}$,
      with $\lambda$ ramping quadratically from zero at the interior edge to
      $\lambda_{\max}$ at the domain edge. Its width is set in cells and its rate per step, so its strength depends on the grid and the time step.
\end{itemize}

\begin{figure}[!htbp]
  \centering
  \includegraphics[width=\linewidth]{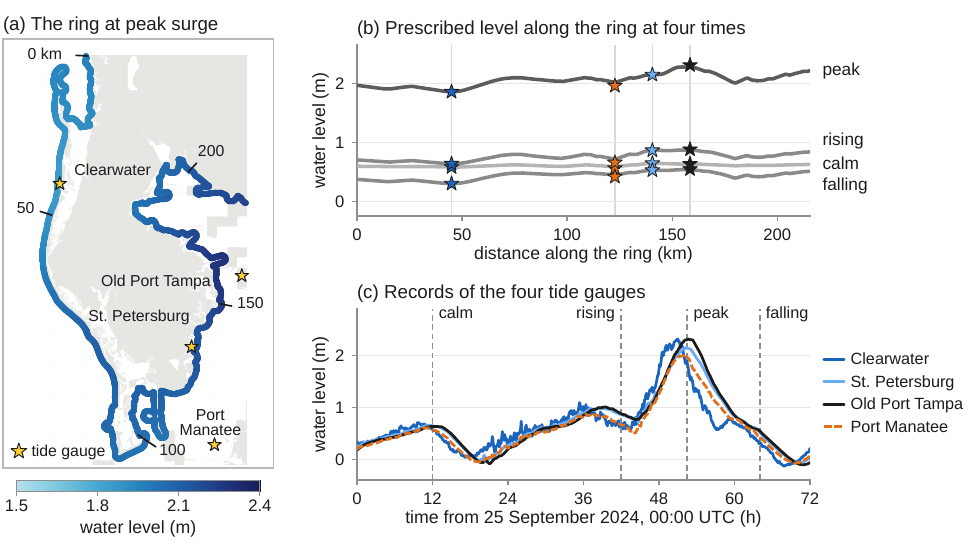}
  \caption{The coastal ring on the Pinellas 3\,\unit{m} domain.
  (a)~The 216\,\unit{km} ring at the peak of Hurricane Helene's surge, colored by the prescribed water
  level, with the distance along the ring in kilometers and the four NOAA CO-OPS gauges.
  (b)~Water level along the ring at four times of the event, interpolated along the ring and
  observed at the gauges, in the gauge colors of panel~(c). The Port Manatee gauge lies several
  kilometers from the ring, so its observations fall off the interpolated curves. (c)~The four gauge
  records, with the times of panel~(b). Appendix~\ref{app:loo} evaluates the interpolation.}
  \label{fig:ring-idw}
\end{figure}

An irregular coastline rarely coincides with the edges of a rectangular grid. We place a band
of active cells, the coastal ring, along the coastline for Pinellas (Fig.~\ref{fig:ring-idw}) and
500\,\unit{m} offshore for Florida and CONUS. The active domain ends at this ring on the seaward
side, so the model need not resolve the open ocean. At each ring cell, we interpolate the observed
water level $\eta(t)$ from the $K=4$ nearest gauges of the Center for Operational
Oceanographic Products and Services (CO-OPS) of NOAA \citep{noaacoops} with
weights proportional to $1/d^{2}$, where $d$ is the distance to the gauge. Water levels computed by an ocean
model at points along the coast can be supplied in the same form. They may be more accurate between widely
spaced gauges, where the interpolation can have large errors (Appendix~\ref{app:loo}). The simulations in this
paper use gauge records only.

Ring cells count toward the active set and receive the same provisional update as other active
cells. We then impose $h=\max(0,\eta(t)-b)$ and set both momentum components to zero.
The flat layout includes ring cells in the time-step limit of Eq.~(\ref{eq:cfl}), whereas the
dense layout excludes them.

In the applications, the outer edges of the rectangle use the open-boundary sponge and the coastline
uses the coastal ring. Where the active set ends on land, as CONUS does at its borders with Canada and Mexico, the ghost
cells are dry, and water that reaches them leaves the domain. Where the sponge and the ring overlap, the ring is applied last, so
the prescribed water level takes precedence. With its momentum set to zero, the ring does not
represent wave setup or nearshore currents in a dynamically consistent way.

\subsection{The complete time step}
\label{sec:step}

Algorithm~\ref{alg:step} collects these components into one time step on the
dense grid. In runs on several GPUs, one process of the Message Passing Interface (MPI)
drives each GPU. It holds one block of the grid and a two-cell border with copies
of its neighbors' cells, the \emph{MPI halo}, which is refreshed once per step. All GPUs advance
with the smallest of their CFL steps, the \emph{common time step}. The benchmark
and the three applications use a CFL number of 0.5, and Appendix~\ref{app:runconfig} lists their other settings.

The flat layout used for the applications records the running maximum depth at the end of
step~5, before boundary and loss terms are applied. The order of those terms differs slightly
from steps~6 and~7 of the dense algorithm. When enabled, the recession sink precedes the sponge
and the ring, while Green--Ampt infiltration or the depth cap follows them.

\begin{algorithm}[!htbp]
\caption{One time step on the dense grid.}
\label{alg:step}
\begin{algorithmic}[1]
\REQUIRE conserved state $\vec{q}^{n}$ and its two-cell halo
\STATE $\Delta t \gets \min(\Delta t_{\mathrm{CFL}},\,t_{\mathrm{end}}-t)$
over the wet non-ring cells (Sect.~\ref{sec:time})
\STATE fill ghost cells and exchange halos between GPUs (Sect.~\ref{sec:bc})
\STATE evaluate the residual $\mathcal{R}$ over the SRM--HLLC faces
(Sects.~\ref{sec:hllc}--\ref{sec:wb})
\STATE $\vec{q}^{*} \gets \vec{q}^{n} + \Delta t\,(\mathcal{R} +
\vec{S}_{\mathrm{r}})$ (Sect.~\ref{sec:governing})
\STATE $\vec{q}^{n+1} \gets$ point-implicit friction on $\vec{q}^{*}$,
with the depth floor (Sects.~\ref{sec:time}--\ref{sec:friction})
\STATE apply the sponge and the prescribed boundary values (Sect.~\ref{sec:bc})
\STATE apply the optional land losses (Sect.~\ref{sec:governing})
\end{algorithmic}
\end{algorithm}

\subsection{Verification of the numerical scheme}
\label{sec:methodverify}

We test the scheme on four standard shallow-water problems, in double precision on a CPU
(Table~\ref{tab:verify}). A lake at rest over a rough bed
checks well balancing, uniform rain into a closed basin checks mass conservation, a dam
collapse in a closed bowl checks wetting and drying, and the one-dimensional Ritter dam
break checks accuracy against an analytical solution. In the Ritter test, depth errors on the
dense grid agree to four digits between the single-precision GPU and double-precision CPU runs
at every resolution tested. The observed orders of 0.75 to 0.78 are consistent with
discretization error concentrated at the moving wet/dry front.

\begin{table}[!htbp]
  \centering
  \caption{Tests of the numerical scheme at the default settings, in double precision on a CPU
  and in single precision on a GPU (dense layout). Mass errors are relative to the initial
  volume, and the front error is the error in the position of the wet/dry front.}
  \label{tab:verify}
  \setlength{\tabcolsep}{3pt}
  \begin{tabular}{@{}llll@{}}
    \tophline
    Test & Set-up & CPU, double precision & GPU, single precision \\
    \middlehline
    Lake at rest, rough bed & $512^2$, 100 steps & largest speed $3.5\times10^{-13}\,\unit{m\,s^{-1}}$ & $3.1\times10^{-6}\,\unit{m\,s^{-1}}$ \\
    Closed-basin rain & $256^2$, 600\,\unit{s} & mass error $2.7\times10^{-16}$ & $1.3\times10^{-9}$ \\
    Dam collapse in a bowl & $256^2$, 30\,\unit{s} & mass error 0 (exact) & $1.4\times10^{-10}$ \\
    Ritter dam break & one-dimensional, 20\,\unit{s}, $\Delta x=0.25\,\unit{m}$ & $L_1$ $2.31\times10^{-3}\,\unit{m}$; front $-12\,\%$ & same to four digits \\
    Grid convergence & $\Delta x$ from 2 to 0.25\,\unit{m} & orders 0.75, 0.76, 0.78 & same to four digits \\
    \bottomhline
  \end{tabular}
\end{table}

\section{Compressed active-cell mesh and GPU implementation}
\label{sec:compressed}

The finite-volume scheme in Sect.~\ref{sec:method} evaluates the residual in each cell using only
the flow variables and bed elevations in a local stencil. For an irregular coastal domain, much of
the bounding rectangle may lie offshore, beyond the prescribed coastal boundary. Omitting these cells reduces storage and computation but complicates access to the
neighbors needed by the scheme.

GeoSWE retains the Cartesian grid spacing and packs the cells needed for the computation into
one-dimensional arrays. The active set is fixed before the simulation and must include the flow
paths and potential inundation areas of the storms under consideration. At the edge of this set,
a two-cell halo supplies the bed elevations required by the surface reconstruction along each
axis. This arrangement allows the dense and flat GPU kernels to use the same spatial discretization
while locating neighboring cells differently. The flat layout also needs less memory per cell than
the dense layout on the same cells (Sect.~\ref{sec:budget}). We run it in two configurations. \emph{Flat-full} stores
every cell of the bounding rectangle, and \emph{flat-active} stores only the active set and its halo.

\subsection{Flat layout and neighbor table}
\label{sec:flat}

\begin{figure}[!htbp]
  \centering
  \includegraphics[width=\linewidth]{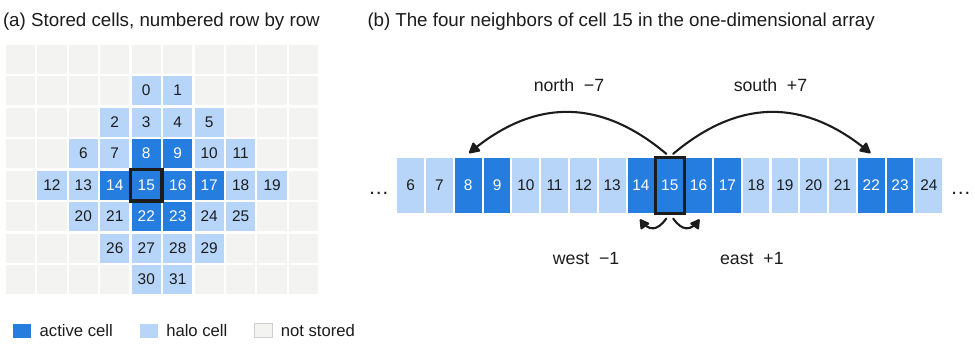}
  \caption{Flat layout and neighbor table. (a)~Active cells and their two-cell halo, numbered
  row by row. The rows are drawn from west to east here; in the code they run from south to north. (b)~The same cells in the one-dimensional array. The table stores the four
  neighbors of a cell as offsets from its own number, here for cell 15.}
  \label{fig:compressed-flat}
\end{figure}

In the dense layout, the array index of cell $(i,j)$ is $i\,n_y+j$, where $n_y$ is the number of
cells from south to north. Its four face neighbors therefore lie at fixed offsets of $\pm 1$ and
$\pm n_y$. We refer to a south--north sequence of cells within a GPU's block as a \emph{stored row}.
When cells are omitted, the offset to a neighbor in the next row can vary along the row, so a
single row length no longer suffices to locate these neighbors. GeoSWE numbers the retained cells
row by row and stores four relative neighbor offsets per cell (Fig.~\ref{fig:compressed-flat}).

The halo around the active set consists of \emph{ghost cells}. They are stored but not updated by
the scheme; their boundary condition resets them every step. They hold the real bed or,
under a zero-gradient condition, the bed of the adjacent active cell. In a run on several
GPUs, the halo also holds copies of the neighboring GPUs' active cells, which are refreshed
every step. Active and ghost cells together are the \emph{stored} cells; in the reported runs,
less than 1\,\% of them are ghost cells.

Four signed 16-bit offsets require 8~bytes per stored cell, compared with 16~bytes for four
32-bit neighbor indices. For 8.88~billion cells, this difference alone amounts to about
71\,\unit{GB} across the GPUs. The saving comes with a constraint: every displacement must
fit in the signed 16-bit range. The largest displacements are those between adjacent rows; they
are about as large as the number of cells in a stored row. They fit in all reported runs, where a
stored row has fewer than $2^{15}$ cells. If an offset cannot be represented, mesh construction stops and the domain must be partitioned differently or the
grid coarsened.

The bed stencil extends two cells along each axis. Following two successive entries in the
neighbor table would make the second memory read wait for the first. During mesh construction,
we flag as \emph{regular} those cells whose neighbors along an axis lie at equal distances on
either side: $\pm1$ within a row or $\pm s$ between rows, where $s$ is the local row length. The kernel then
calculates the two-step neighbor positions directly. Near row ends and holes in the active set,
it follows the neighbor table where the spacing is irregular.

\subsection{Building the active set and dividing it among GPUs}
\label{sec:maskbuild}

\begin{figure}[!htbp]
  \centering
  \includegraphics[width=\linewidth]{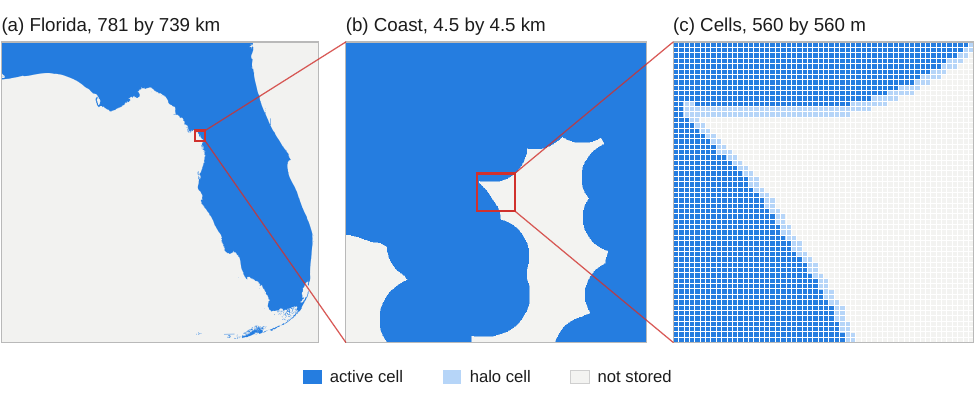}
  \caption{The active-cell mesh of Florida at 10\,\unit{m}.
  (a)~The active set holds 31\,\% of the 5.77~billion cells of the bounding
  rectangle. (b)~Part of the coast near Cedar Key; the edge of the set follows the ring,
  500\,\unit{m} offshore. (c)~Single cells at that edge, with the two-cell halo.}
  \label{fig:compressed-zoom}
\end{figure}

Algorithm~\ref{alg:mask} builds the active set and the flat mesh once, before the runs, from
the terrain and the choice of the domain. For Florida and CONUS, the set contains land,
inland water, and the nearshore band inside a coastal ring 500\,\unit{m}
offshore (Fig.~\ref{fig:compressed-zoom}). For Pinellas, it contains the
county's land and nearshore water, with the ring on the coastline. The set stays
fixed as the flood evolves, so it must include every region that the intended
coastal and rainfall forcing may wet. A saved mesh can be reused as long as the active set, the ring, and the
number of GPUs stay the same. Rainfall, coastal water levels, roughness, and bed elevations are stored in separate
arrays, so a run with other roughness values or a new levee needs no new mesh.

\begin{algorithm}[!htbp]
\caption{Building the active set and the flat mesh (once, before the runs).}
\label{alg:mask}
\begin{algorithmic}[1]
\REQUIRE DEM, the criteria for the domain (ocean, land, nearshore band), the distance of the
ring from the coast, halo width $w=2$
\ENSURE the one-dimensional arrays of bed and flow variables, the neighbor table, the
active-cell flags, and the cuts between GPUs, saved to disk for each GPU
\STATE Find the ocean cells (no DEM data, or bed at or below sea level)
and, among them, the open ocean connected to the domain border
\STATE Place the coastal ring in the open ocean at a fixed distance
from the coast
\STATE Keep the ring cells and all cells landward of the ring (land, inland water,
and the nearshore band), then fill holes
\STATE Divide the domain into $N$ strips with nearly equal numbers of active cells
\STATE Add a two-cell halo around the active cells of each strip
\STATE Number the stored cells row by row within each strip and pack them into arrays
\STATE Build the table of four neighbor offsets and mark the regular cells
\STATE Check that the neighbors one and two cells away from each active cell are stored
\STATE Save one set of files per GPU
\end{algorithmic}
\end{algorithm}

\begin{figure}[!htbp]
  \centering
  \includegraphics[width=\linewidth]{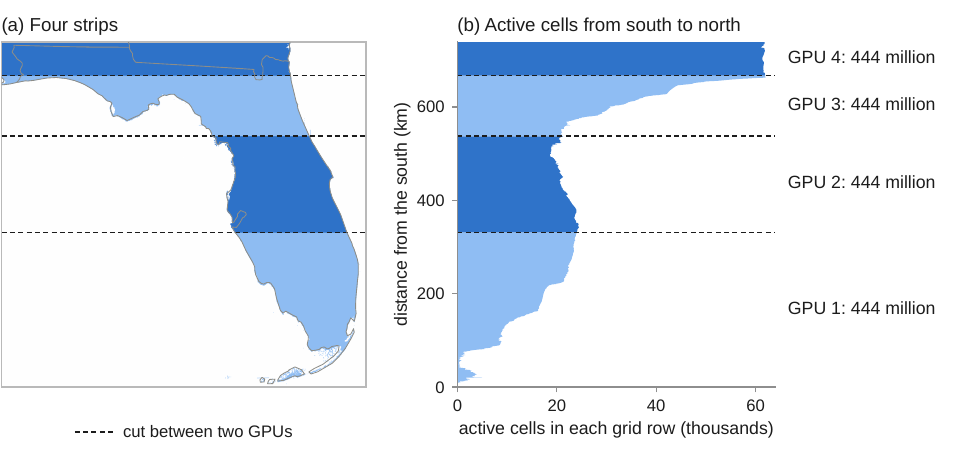}
  \caption{Division of the Florida domain among four GPUs (1.78~billion active cells).
  (a)~The four strips. (b)~Active cells in each west--east grid row, from south to north, and
  the cuts between the strips. The strips differ in height, so that each GPU holds about
  444~million active cells; the largest and the smallest number differ by 0.02\,\%.}
  \label{fig:compressed-partition}
\end{figure}

GeoSWE saves a set of mesh files for each GPU. Preparing the CONUS mesh and inputs takes
about 4\,\unit{h} (Appendix~\ref{app:workflow}). Subsequent runs read these files directly,
so the full rectangular raster never needs to fit in GPU memory. The strips balance the
number of active cells rather than the area of each strip (Fig.~\ref{fig:compressed-partition}).
Neighboring GPUs exchange the MPI halo across each cut.

\subsection{GPU kernels and time stepping}
\label{sec:kernels}

GeoSWE is a Python library with GPU kernels written in CUDA~C and compiled at first use by
CuPy \citep{okuta2017cupy}. Multiple GPUs communicate through mpi4py \citep{dalcin2011mpi4py}.
The same kernel source runs on NVIDIA and AMD GPUs. We use AMD GPUs for the Frontier
weak-scaling test and NVIDIA GPUs for the other measurements. All GPU runs of GeoSWE use
single precision. A double-precision CPU implementation provides the reference in Table~\ref{tab:verify}.

The dense and flat kernels share the source code for the HLLC flux, surface reconstruction,
bed gradient, and residual. They differ in how they locate the data for each cell and its
neighbors. This separation lets us optimize memory access and the sequence of GPU operations
while keeping the residual calculation fixed.

A time step evaluates the residual, adds rainfall, advances the depth and flow, applies
friction, and finds the largest wave speed for the next step. Each time one kernel passes
an intermediate field to another, the GPU writes and rereads that field. The
\emph{three-kernel step} groups these operations into a residual kernel (step~3 of
Algorithm~\ref{alg:step}), an update kernel for rainfall and friction (steps~4 and~5),
and a kernel for the wave speed.

The \emph{combined step} (``fused'' in the code) merges the first two kernels. Each cell's
residual is used immediately, without writing a residual array to GPU memory. The space
previously used by that array holds the new depth and flow, and the two copies of the
state exchange roles after each step. In the flat benchmark and scaling runs, the combined
kernel also finds the largest wave speed. The reduction across GPUs starts at the end of
the step and overlaps the next halo exchange.

The benchmark, scaling tests, and Florida and CONUS simulations use the combined step.
In Florida and CONUS, the wave speed is computed separately after the boundary and loss
terms have been applied. The Pinellas event simulation and the
fixed-state tests of Sect.~\ref{sec:verify} use the three-kernel step. Both implementations give the same final
depth and flow in the benchmark. On the H100, limiting the benchmark kernels to 40 registers
per thread (the \emph{register cap}) allows more threads to run concurrently without
changing the results.

The GPUs exchange their MPI halos directly or, where the MPI library does not support this,
through CPU memory. During the transfer, the solver updates the interior cells, and afterward
the narrow band that needs the halo. The dense runs of the benchmark instead wait for the exchange to finish; the scaling runs compute during the
transfer in both layouts. The results are the same either way. Long runs write
checkpoints from which they can resume.

\subsection{Memory budget per cell}
\label{sec:budget}

In the Florida and CONUS applications, the measured GPU memory is about 50~bytes (B) per
active cell, including the fixed cost on each GPU. To separate this cost from the part that
grows with the grid, we fit a straight line to the Pinellas measurements on one, two, and
four GPUs. Each additional cell accounts for 48--49\,\unit{B} with the flat layout and
69\,\unit{B} with the dense layout, compared with 60--145\,\unit{B} in the other three codes
(Appendix~\ref{app:memrates}). Table~\ref{tab:membudget} distinguishes these fitted rates from
the solver's array sizes and the total memory measured during a run.

\begin{table}[!htbp]
\centering
\caption{Memory per cell of the flat layout, in bytes (B), and what each number
includes.}
\label{tab:membudget}
\setlength{\tabcolsep}{5pt}
\begin{tabular}{@{}>{\raggedright\arraybackslash}p{0.24\linewidth}
                  >{\raggedright\arraybackslash}p{0.33\linewidth}
                  >{\raggedright\arraybackslash}p{0.36\linewidth}@{}}
\tophline
Quantity & Value & What it includes \\
\middlehline
Allocated by the solver & 46\,\unit{B} per stored cell (42\,\unit{B} without the rain-grid index) & the solver's own arrays (Fig.~\ref{fig:compressed-budget}a) \\
Measured on Florida and CONUS & about 50\,\unit{B} per active cell & all GPU memory in use, including a fixed amount per GPU \\
Measured on the Pinellas benchmark & 53--79\,\unit{B} per cell & the same; the fixed amount weighs more on a small domain \\
Fitted rate & 48\,\unit{B} per cell (flat-full) and 49\,\unit{B} per active cell (flat-active), plus about 1.1\,\unit{GB} per GPU & a straight line fitted to the one-, two-, and four-GPU benchmark runs, which separates the fixed amount \\
\bottomhline
\end{tabular}
\end{table}

\begin{figure}[!htbp]
  \centering
  \includegraphics[width=\linewidth]{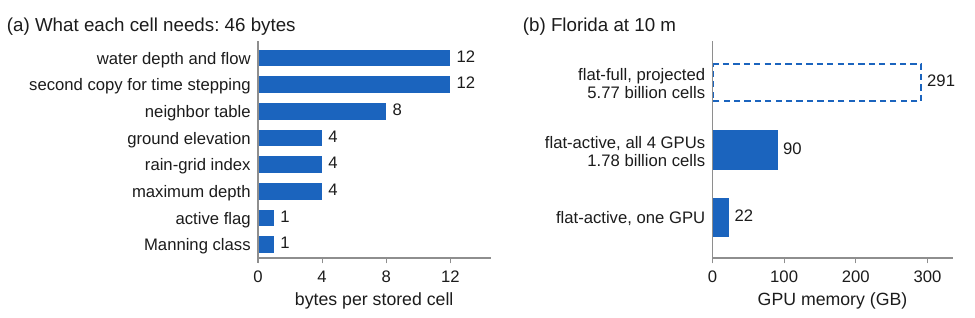}
  \caption{(a)~GPU memory of the flat layout for each stored cell. The rain-grid index tells a
cell which value of the rainfall grid applies to it; the rainfall table itself stays in CPU
memory. (b)~Memory measured in the Florida run, for one GPU and for all four.
The flat-full projection applies the same rate per cell to all 5.77~billion cells of the bounding rectangle.}
  \label{fig:compressed-budget}
\end{figure}

The depth and flow and their second copy take the largest share of the solver's own arrays
(Fig.~\ref{fig:compressed-budget}a). The measured values are higher because each GPU also holds a fixed
amount of memory for the GPU software itself (CuPy and CUDA) and for the halo exchange, and a few bytes per cell of
temporary arrays. The projections of
Sect.~\ref{sec:scalelimits} use the fitted rates.

The Florida run, which uses flat-active, takes 90\,\unit{GB} on its four GPUs together. At the same rate per cell,
flat-full over the entire bounding rectangle would require about 291\,\unit{GB} (Fig.~\ref{fig:compressed-budget}b).

The rainfall table is the one large array whose size does not depend on the number of active cells.
It is stored on the MRMS grid of about 1\,\unit{km}, so it grows with the area of the domain,
to 0.30\,\unit{GB} on Florida and 8.52\,\unit{GB} on CONUS.
The reported runs keep it in CPU memory and hold only two of its time slices,
the current and the next, on the GPU (Appendix~\ref{app:rainwindow}).

\subsection{Verification of the flat layout against the dense layout}
\label{sec:verify}

Here we test whether the flat layout changes the solution when the simulated cells are the same
(Table~\ref{tab:implverify}); Sect.~\ref{sec:maskbias} tests the effect of the active set
separately. In the fixed-state tests, both layouts start from the same depth and flow. Their
results are identical in every active cell, including those at the edge of the active set,
after one evaluation of the residual and after five time steps.

Dense and flat-full take the same 16,051 steps in the 1\,\unit{h} Pinellas standing-tide
benchmark (214.4~million cells). Here we score the full rectangle outside the 60-cell
margin, using the wet-cell criterion of Sect.~\ref{sec:benchsetup}. The critical success
index (CSI) is 1.000 for both maximum and final depths. The corresponding root-mean-square errors (RMSE) are
0.007 and 0.009\,\unit{cm}. In each field, more than 99.8\,\% of wet cells agree within
0.01\,\unit{cm}. Differences exceed 1\,\unit{cm} in 555 cells for maximum depth and
1,365 cells for final depth, mostly near wet/dry fronts. The largest difference is
12.4\,\unit{cm}.

On the Pinellas 3\,\unit{m} grid, each configuration gives identical final fields on one, two, and
four GPUs. In a separate test on one GPU, the final fields of a run resumed from a checkpoint are
identical to those of an uninterrupted run. These comparisons apply to the precision, compiler, and
domain divisions tested here.

\begin{table}[!htbp]
  \centering
  \caption{Tests of the flat layout against the dense layout, both in single precision on a
  GPU. For the dam collapse we give the RMSE, because the wet/dry front dominates the largest
  difference.}
  \label{tab:implverify}
  \setlength{\tabcolsep}{4pt}
  \begin{tabular}{@{}lll@{}}
    \tophline
    Test & Set-up & Flat against dense \\
    \middlehline
    Fixed state: residual and five steps & part of the Florida 10\,\unit{m} grid & identical \\
    Lake at rest, rough bed & $512^2$, 100 steps & identical \\
    Dam collapse in a bowl & $256^2$, 30\,\unit{s} & mass error $2.9\times10^{-9}$; RMSE 0.33\,\unit{mm} \\
    Ritter dam break & one-dimensional, 20\,\unit{s}, $\Delta x=0.25\,\unit{m}$ & $L_1$ difference $2.4\times10^{-7}\,\unit{m}$ \\
    Run of 1\,\unit{h}, dense and flat-full & Pinellas standing tide & 16,051 steps; CSI 1.000; RMSE $<0.01\,\unit{cm}$ \\
    Resumed from a checkpoint & Pinellas 3\,\unit{m}, one GPU & identical to the uninterrupted run \\
    One, two, and four GPUs & Pinellas 3\,\unit{m} & identical in all three configurations \\
    \bottomhline
  \end{tabular}
\end{table}

\subsection{Strong and weak multi-GPU scaling}
\label{sec:scaling}

Strong scaling divides a fixed domain of 640~million cells among
1 to 16 GPUs. Weak scaling keeps 640~million
cells per GPU, so the domain grows with the number of GPUs. Both series use a
synthetic flat-bed lake with a smooth standing wave. The lake is wet
everywhere, so every GPU has the same work, and the tests show the costs of the solver and of
communication without the uneven load of real terrain. Every cell is
active, so the flat runs are flat-full and store the same cells as the dense
runs. Both use the combined step, but they also differ in how they find
neighbors and in when they communicate, so the comparison covers more than the layout.

\begin{figure}[!htbp]
  \centering
  \includegraphics[width=\linewidth]{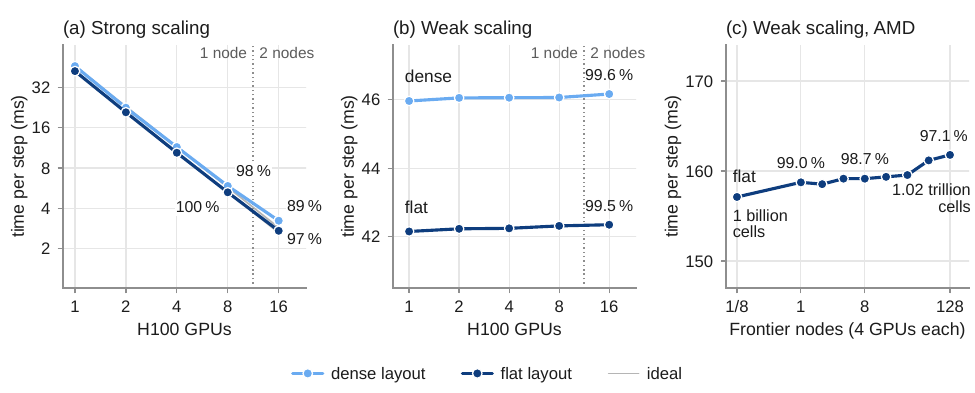}
  \caption{Strong and weak scaling on the everywhere-wet synthetic domain, without the register
  cap. (a)~Strong scaling of the dense and flat layouts on 1 to 16 H100 GPUs, with the
  ideal time $T_1/N$. (b)~Weak scaling on the same GPUs at 640~million cells per GPU, up to
  10.24~billion cells on 16 GPUs. (c)~Weak scaling of the flat layout on Frontier, from
  one GCD (half a GPU, one eighth of a node) to 128 nodes, at 1~billion cells per GCD. Percentages are efficiencies. Points in (a) and (b) are means of three timed
  intervals after a warm-up, with standard deviations below 0.2\,\%; those in (c) are single
  intervals. Figure~\ref{fig:scaling-full} adds the register cap, the RTX~PRO~6000 GPUs, and
  the memory per GPU.}
  \label{fig:scaling}
\end{figure}

We test 1 to 16 H100 GPUs across two nodes (Fig.~\ref{fig:scaling}a, b), without the register cap. Appendix~\ref{app:scaling} repeats the
measurement with the cap and on up to 32 RTX~PRO~6000 GPUs. A larger weak-scaling test
runs the flat layout on up to 128 nodes of the Frontier supercomputer (Fig.~\ref{fig:scaling}c). Each node
has four AMD MI250X GPUs, and each of these GPUs consists of two graphics compute dies (GCDs), which a program
uses as two separate devices. Every GCD computes 1~billion cells, so a node computes 8~billion.
With $T_N$ the time per step on $N$ GPUs (on Frontier, $N$ GCDs),
strong-scaling efficiency is $T_1/(N\,T_N)$ and weak-scaling efficiency is
$T_1/T_N$.

\emph{Strong scaling} (Fig.~\ref{fig:scaling}a) shows the cost of communication: it stays about
the same per step, while the work of each GPU shrinks as GPUs are added. At 16 H100 GPUs, the flat layout
still has an efficiency of 96.8\,\%, against 88.8\,\% for the dense layout. With the
flat layout, the halo transfer takes about 1\,\% of a step on eight GPUs, and the GPUs agree on the time step in the
background, whereas the dense layout waits for this agreement at every step.

In \emph{weak scaling} (Fig.~\ref{fig:scaling}b), the step time stays nearly
constant: efficiency is 99.5\,\% (flat) and 99.6\,\% (dense) at 16 H100 GPUs and
10.24~billion cells, and 98.9\,\% and 98.5\,\% at 32 RTX~PRO~6000 GPUs and 20.48~billion cells.

On Frontier (Fig.~\ref{fig:scaling}c), increasing the grid from 1~billion cells on one GCD
to 1.02~trillion cells on 128 nodes (512 GPUs) increases the time per step from 157 to 162\,\unit{ms}.
This corresponds to 97\,\% weak-scaling efficiency relative to one GCD and 98\,\% relative
to one full node. At 1~billion cells per GCD, the halo accounts for only a small fraction of
the work. On the same number of Frontier nodes, SERGHEI reports an efficiency of about 94\,\% relative to one
node, with about one sixteenth of the cells per node \citep{villalobos2025portability}.

At equal work per GPU, the flat layout is also faster than the dense layout on the
same cells, by 9\,\% on H100 GPUs and by 17\,\% on RTX~PRO~6000 GPUs. The gain depends on the
case: on the Pinellas benchmark, with real terrain, rainfall, and dry land, the factor is 1.50
(Sect.~\ref{sec:bench-results}). Part of the gain comes from the combined kernel of the flat layout, which also finds the
wave speed. The dense layout needs a separate kernel for this, which takes 4.6\,\unit{ms} of its
46\,\unit{ms} step on an H100 GPU. Memory use per GPU remains nearly constant in weak scaling
(Fig.~\ref{fig:scaling-full}c). In strong scaling, the solver's own arrays shrink as $1/N$,
but the fixed cost per GPU remains.

Strong scaling reaches its limit when each GPU has little work: on 32 RTX~PRO~6000 GPUs, with only
20~million cells each, efficiency is about 70\,\% for both layouts. The strips are then
thin and their halos weigh more, and agreeing on the common time step sets a lower limit on the time per step. On real terrain, the wet area and thus the load
are uneven, and every GPU waits for the slowest one; we did not measure scaling there beyond one node.

\section{Benchmark: cross-code comparison on Pinellas 3\,\unit{m}}
\label{sec:benchmark}

We compare GeoSWE with three open-source full-SWE GPU flood codes on Pinellas County at 3\,\unit{m}
resolution: TRITON \citep{morales2021triton}, SERGHEI \citep{caviedes2023serghei}, and SynxFlow
1.0.2, whose flood solver comes from HiPIMS \citep{xia2019hipims, synxflow2023}. The comparison measures the cost of the tested configurations and the
agreement among their flood fields; it is not a general ranking of the codes. The
public versions of the other codes have no built-in equivalent of the coastal ring, so we
use two 1\,\unit{h} cases that do not need it, on the same
grid of 214.4~million cells (UTM zone 17N, EPSG:26917; Fig.~\ref{fig:pin3m-domain}). The
\emph{standing-tide} case starts from raised still water and applies
rainfall from Hurricane Helene (2024) over the full rectangle. The
\emph{rain-driven} case starts from a sea at rest and applies rainfall from
Hurricane Milton (2024) over the active set only. In both cases we
multiply the rainfall by 10, so that a sheet of water forms on the land within the hour.

\subsection{Set-up and measurements}
\label{sec:benchsetup}
All four codes use first-order well-balanced Godunov schemes with $\mathrm{CFL}=0.5$:
HLLC for GeoSWE and SynxFlow, and augmented Roe for TRITON and SERGHEI. The standing-tide
comparison uses single precision throughout. We also report TRITON's double-precision
default for the rain-driven case (Sect.~\ref{sec:milton}). We checked the common DEM,
Manning, initial-condition, and rainfall fields after conversion to each code's format.
The timing comparisons use the same type of node with NVIDIA H100 GPUs, each with
85.5\,\unit{GB} of memory.

The depth floors and the outer boundaries differ among the codes. GeoSWE uses a floor
of $10^{-6}\,\unit{m}$, and SERGHEI runs both cases with a floor of 5\,\unit{mm},
the smallest tested value at which its time step does not
collapse at $\mathrm{CFL}=0.5$ (Appendix~\ref{app:serghei-floor}); Appendix~\ref{app:hmin} gives the other
floors. The codes have no outer boundary condition in common, so each uses the closest one that it offers
(Table~\ref{tab:bcimpl}).

GeoSWE uses the combined step and computes a new time step after every update. To speed up SynxFlow's reading and
writing, we added binary input and output and used them in the benchmark in place of the release's text files.
Appendix~\ref{app:repro} lists the versions and settings of all four codes and describes our changes to
SynxFlow and SERGHEI.

The standing-tide case represents Helene's coastal water level by still water at the start.
Cells below the \emph{still-water level} $\eta=2.114\,\unit{m}$, which the Clearwater gauge
on the open Gulf recorded 1\,\unit{h} before its Helene peak, are filled to that level; land above
it begins dry. Each code then applies the MRMS rainfall field \citep{zhang2016mrms} of the
hour of that peak (03:00\,UTC on 27~September 2024), held constant for 1\,\unit{h}. After the
multiplication by 10, it rains 22\,\unit{mm\,h^{-1}} on average over the cells that receive
rain, and 117\,\unit{mm\,h^{-1}} at most. The cells outside the active set all receive
21\,\unit{mm\,h^{-1}}; a \emph{masked} configuration, which computes only the active set, receives only
the rain that falls inside it.

The shared DEM is terrain from the 3D Elevation Program (3DEP) of the U.S. Geological Survey
(USGS) \citep{usgs3dep}, and we derive the Manning field from the National Land Cover
Database (NLCD) \citep{dewitz2023nlcd}. The DEM differs from the real bed in two ways.
First, it contains no bathymetry, so the offshore water of the standing-tide case starts only 2.1 to
2.8\,\unit{m} deep; in NOAA's Continuously Updated Digital Elevation Model (CUDEM) \citep{cudem}, the sea floor
there is typically about 4\,\unit{m} below zero. Second, in a block of 19 by 12\,\unit{km} in
the northeast, which holds 21\,\% of the active cells, it repeats the values of a 10\,\unit{m} grid merged from
3DEP and CUDEM instead of 3\,\unit{m} terrain. All four codes
read this bed, so the comparison between them stands, but the depths are not those of the real coast.

\begin{figure}[!htbp]
  \centering
  \includegraphics[width=\linewidth]{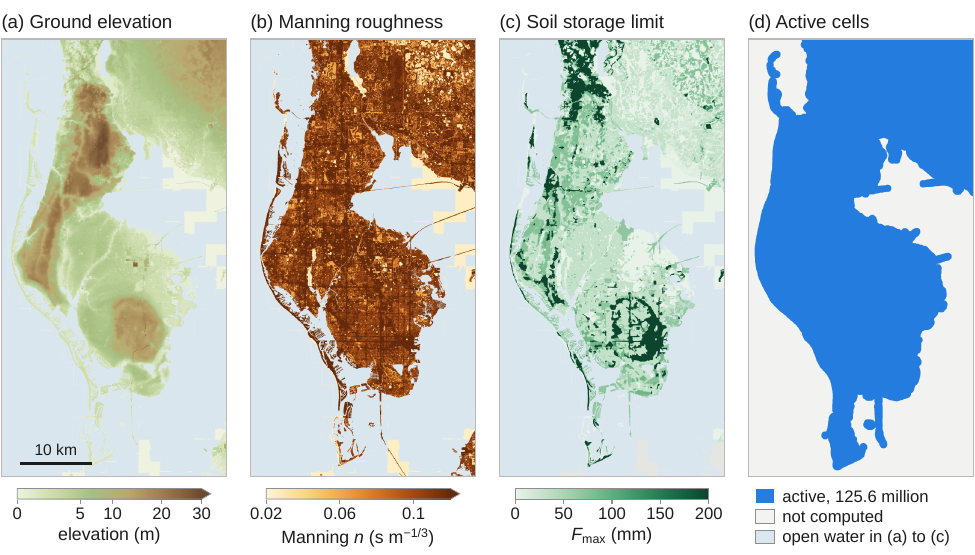}
  \caption{The Pinellas 3\,\unit{m} benchmark domain, a rectangle of $10{,}500\times20{,}420$ cells
  (214.4~million). (a)~Ground elevation. (b)~Manning
  roughness, derived from NLCD land cover. (c)~Largest depth of water that the soil can store
  ($F_{\max}$, from the Soil Survey Geographic database, SSURGO), used only in the Pinellas event run. (d)~Active cells of the masked configurations, land and nearshore
  water (125.6~million).}
  \label{fig:pin3m-domain}
\end{figure}

GeoSWE dense and flat-full, TRITON, and SERGHEI run on all 214.4~million
cells. GeoSWE flat-active runs on the active set of 125.6~million cells, the land
and the nearshore water (Fig.~\ref{fig:pin3m-domain}d). SynxFlow runs on both, as its full and
its masked configuration. At the edge of the active set, flat-active applies a \emph{hybrid}
condition to the ghost cells. Those with a bed below 0\,\unit{m} count as water and hold the
still-water level with zero momentum. The others have a zero gradient: they
copy the bed, depth, and momentum of the adjacent active cell.

Our main measure of speed is the wall time per step. It includes all work on the GPU and the
CPU, the communication, and the waiting, but not the start-up or the final
output. SERGHEI does not time the output that it writes between steps separately, so its
time per step includes that work. Times in the text and
figures are means of three runs with equal numbers of steps. Table~\ref{tab:master}
lists these means for GeoSWE and SERGHEI, and single runs for TRITON and SynxFlow,
which differ from their means by up to 4\,\% (Appendix~\ref{app:repeat}).

GPU memory is the amount in use that the GPU driver reports, the largest over GPUs and repeats.
We read it after the time stepping for GeoSWE and at regular intervals during the run for the
other codes (Appendix~\ref{app:master}). We report these readings in MiB or GiB in the
benchmark tables and in GiB in the text. We use decimal GB for total memory, projections,
and GPU capacities, and bytes per cell for fitted rates. One GiB is 1.074\,\unit{GB}.

We measure the agreement of flood fields by the critical success index,
$\mathrm{CSI}=\mathrm{hits}/(\mathrm{hits}+\mathrm{misses}+\mathrm{false~alarms})$,
for a depth threshold of 0.1\,\unit{m} unless stated otherwise, and by the RMSE over
cells above that threshold in either field. Both leave out a margin of 60 cells along the edge
of the rectangle, where the outer boundaries differ. Each comparison names its field: the maximum depth
in each cell over the hour, or the depth at the end of the hour.

\subsection{Sensitivity of water depths to the active set}
\label{sec:maskbias}

The Pinellas active set retains 125.6~million of the 214.4~million cells in the rectangle
(59\,\%). Relative to flat-full, this reduces GPU memory from 10.5 to 6.6\,\unit{GiB} in
the one-GPU standing-tide case. The speedup per step is 1.54 in this case and about 1.2
in the rain-driven case. These savings come with a change in the position and treatment
of the boundary (Table~\ref{tab:bcimpl}).

To measure how far the influence of the boundary extends, we widen the active set by
250\,\unit{m} and by 1\,\unit{km} and also run the flat layout on the full rectangle
(Table~\ref{tab:maskbias}). For each run we compare the maximum depth in each cell with
the dense solution. In Sect.~\ref{sec:verify} we scored the full rectangle. Here we score
only the original active set, even when the simulated domain is larger. Both comparisons
exclude the 60-cell outer margin and count a cell as wet if its depth exceeds
0.1\,\unit{m} in either field.

On land, the RMSE for the original active set is 1.1\,\unit{cm} in the standing-tide case
and 1.3\,\unit{cm} in the rain-driven case. Widening the set by 1\,\unit{km} adds 18\,\%
more cells and reduces these differences to 0.7 and 0.1\,\unit{cm}, respectively.

Over all active cells, which include the nearshore water, the RMSE is
1.4\,\unit{cm} in the standing-tide case and 6.0\,\unit{cm} in the
rain-driven case. The second value comes almost entirely from a strip along the edge, where runoff collects
in the shallow water and the masked run holds the sea outside at its initial level. More than
1\,\unit{km} inside the edge, where 78\,\% of the wet cells lie, the RMSE is 0.6\,\unit{cm}. The value
over all active cells falls to 3.0\,\unit{cm} when both runs use the sea floor of CUDEM (Appendix~\ref{app:repro}), and
to 1.1\,\unit{cm} when the edge lies 1\,\unit{km} farther out.

Across the original active set, the masked run underestimates maximum depth relative to
dense by an average of 1\,\unit{cm} in the standing-tide case and 2\,\unit{cm} in the
rain-driven case. A wider active set hardly changes the \emph{final} depth in the standing-tide case:
its RMSE is 1.6 to 1.7\,\unit{cm} in all three masked runs. These results apply to two forcings on one domain. For a new domain, repeating
the simulation with a wider active set provides a direct check on boundary sensitivity.

\begin{table}[!htbp]
\centering
\caption{Sensitivity to the active set on the one-GPU Pinellas 3\,\unit{m} benchmark:
RMSE of maximum depth against dense, in cm, within the original active set excluding the
60-cell margin. We include cells deeper than 0.1\,\unit{m} in either field. Land has a
bed above zero, and ``all'' adds the nearshore
water. CSI at 0.1\,\unit{m} is at least 0.997 in every row. Step time and memory are
those of the standing-tide case. The dense field of the rain-driven case was saved in 16-bit
numbers, and this rounding accounts for the 0.02\,\unit{cm} in the last row.}
\label{tab:maskbias}
\setlength{\tabcolsep}{5pt}
\begin{tabular}{l r rr rr r r}
\tophline
Active set & Active cells & \multicolumn{2}{c}{Standing tide} & \multicolumn{2}{c}{Rain-driven} & Step time & Memory \\
 & (million) & land & all & land & all & (ms) & (GiB) \\
\middlehline
Land and nearshore (flat-active) & 125.6 & 1.12 & 1.36 & 1.31 & 5.97 & 7.6 & 6.6 \\
The same, 250\,\unit{m} wider & 131.9 & 1.06 & 1.29 & 0.39 & 4.24 & 8.0 & 6.9 \\
The same, 1\,\unit{km} wider & 148.2 & 0.74 & 0.84 & 0.10 & 1.11 & 9.0 & 7.5 \\
Full rectangle (flat-full) & 214.4 & 0.02 & 0.01 & 0.01 & 0.02 & 11.7 & 10.5 \\
\bottomhline
\end{tabular}
\end{table}

\subsection{Standing-tide comparison}
\label{sec:bench-results}

\begin{figure}[!htbp]
  \centering
  \includegraphics[width=\linewidth]{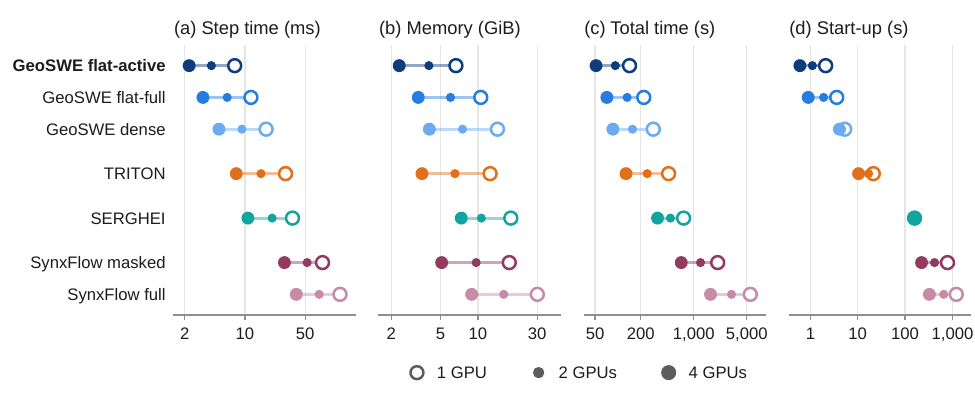}
  \caption{Pinellas 3\,\unit{m} standing-tide benchmark on one, two, and four H100 GPUs: (a)~wall
  time per step, (b)~memory per GPU, (c)~estimated total time from prepared inputs, and
  (d)~start-up time. GeoSWE flat-active has the lowest time per step and memory per GPU at every
  number of GPUs. All axes are logarithmic. The times in (a) are means of three runs, whose
  standard deviations (at most 3.4\,\%) are smaller than the markers. The total in (c) is the
  number of steps times that mean, plus the separately measured start-up and final output (for
  SERGHEI, the output is part of the steps), so the TRITON and SynxFlow totals differ from the
  single runs of Table~\ref{tab:master}. Panels (c) and (d) leave out the preparation of the
  grid, which is done once (Appendix~\ref{app:startup}).}
  \label{fig:bench3m}
\end{figure}

Every code completes the standing-tide case with valid results at the settings above.
Across all tested configurations, GeoSWE flat-active has the lowest time per step and memory
per GPU on one, two, and four GPUs (Fig.~\ref{fig:bench3m}). The next-fastest code, TRITON, advances the
full rectangle. On 59\,\% of those cells, flat-active is 3.5 to 3.9 times faster per step,
and TRITON uses 1.5 to 1.9 times as much GPU memory per device. TRITON completes the hour
in fewer steps (14,318 versus 16,051), so the speedup of flat-active over the simulated hour is
3.1 to 3.5. Including start-up and output, it is an estimated 2.5 to 3.3 (Fig.~\ref{fig:bench3m}c).

On one H100 GPU, more than half of the reduction in time per step from dense to flat-active is
achieved without omitting any cells. For the full 214.4~million cells, a step takes 17.61\,\unit{ms} with dense
and 11.73\,\unit{ms} with flat-full, a speedup of 1.50. Restricting the mesh to the active set
reduces the time to 7.60\,\unit{ms}, a further speedup of 1.54. All three configurations take
16,051 steps, so the reductions in time per step translate directly into shorter integration times.

The factor of 1.50 compares two optimized implementations. With a separate kernel for each
stage of the step, the advantage of the flat layout on the same cells is a factor of 1.30
(Appendix~\ref{app:ablation}). Combining stages, using direct neighbor access in regular
regions, and limiting register use together give a larger gain for flat-full than for dense:
a factor of 1.92 versus 1.66 relative to their respective separate-kernel runs. Combining the
kernels leaves the final fields unchanged.

Relative to GeoSWE dense, flat-active is about 2.3 times faster per step on one GPU and
2.2 times faster on four. The ratio of dense to flat-active memory per GPU falls from 2.2
to 1.7 because the fixed cost of about 1.1\,\unit{GB} per GPU accounts for a larger share
of the total as the work is divided among more GPUs.

In the \emph{full-domain} comparison, all codes advance the same 214.4~million cells.
GeoSWE flat-full is 2.4 to 2.5 times faster per step than TRITON and uses 7 to 16\,\% less
memory per GPU. GeoSWE dense is 1.6 to 1.7 times faster per step than TRITON and uses about 15\,\%
more memory per GPU. Over the simulated hour, excluding start-up and output, flat-full is about
2.2 times faster than TRITON and dense 1.4 to 1.5 times.
SERGHEI needs more steps, more time per step, and more memory than GeoSWE dense
(Table~\ref{tab:master}). On one GPU, SynxFlow's full configuration takes
127\,\unit{ms} per step against 17.6\,\unit{ms} for GeoSWE dense.

The \emph{active-domain} comparison pairs GeoSWE flat-active with SynxFlow's masked
configuration. Both use the same target water level along the seaward edge. GeoSWE
imposes it separately at each ghost cell classified as water, whereas SynxFlow sets
the depth in each boundary segment using its mean bed elevation (Table~\ref{tab:bcimpl}).
On one GPU, a step takes 7.6\,\unit{ms} with flat-active
and 79.5\,\unit{ms} with masked SynxFlow, so the difference in cost remains when both
codes leave out the inactive cells. Their depths at the end of the hour agree, with
CSI 0.990 at 0.1\,\unit{m} and an RMSE of 2.4\,\unit{cm}.

\begin{figure}[!htbp]
  \centering
  \includegraphics[width=\linewidth]{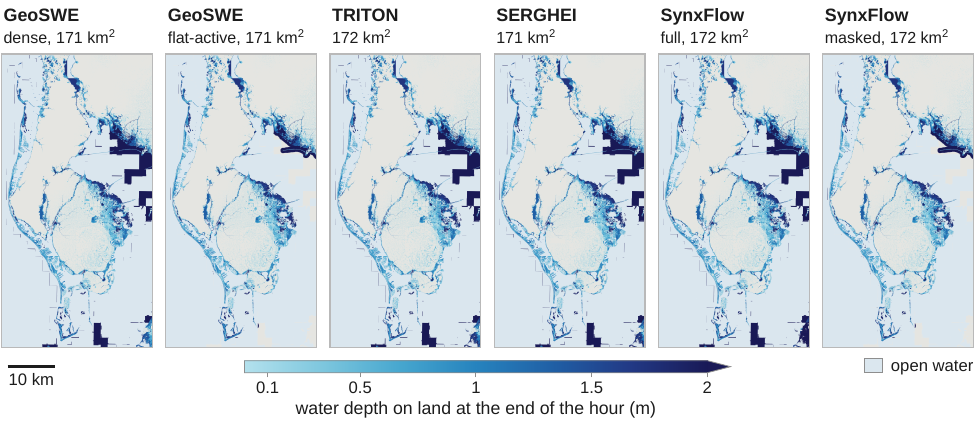}
  \caption{Standing-tide case: water depth on land at the end of the hour, where it exceeds
  0.1\,\unit{m}. Headings give the area of land inside the active
  set that is flooded deeper than 0.3\,\unit{m}. It is 171--172\,\unit{km^2} in every
  configuration, and about 96\,\% of it was already that deep in the still water at the start. The
  full-domain runs hold a further 60\,\unit{km^2} outside the active set. Most of it is open water that
  the DEM stores slightly above zero, which appears as deep blocks.}
  \label{fig:helene-fields}
\end{figure}

The full-domain runs of the four codes give similar depths at the end of the hour inside the common
active set (Fig.~\ref{fig:helene-fields}). Across the six pairs of codes, CSI at
0.1\,\unit{m} ranges from 0.983 to 0.994 and RMSE from 0.9 to 3.0\,\unit{cm}. About
96\,\% of the land flooded deeper than 0.3\,\unit{m} at the end was already that deep
at the start. This case is therefore better suited to comparing computational cost and
stability than to assessing how the codes route rainfall over initially dry land.

\subsection{Rain-driven case}
\label{sec:milton}

The standing-tide test begins with much of the coastal lowland already flooded. To examine
runoff over initially dry land, we start instead with the sea at rest and no surge and
apply ten times the MRMS rainfall of Milton's peak hour to the active set. The mean over
cells receiving rain is 348\,\unit{mm\,h^{-1}}, and the maximum is 748\,\unit{mm\,h^{-1}}.
We use this stress test to check whether each code completes the hour with valid depths
and how the treatment of the boundary affects the volume of water retained.

GeoSWE completes the case in all three configurations with the settings of the standing-tide case.
TRITON completes the hour in double precision, its default, but its single-precision run ends without
a usable final field. SERGHEI retains the 5\,\unit{mm} depth floor of the standing-tide case
(Appendices~\ref{app:triton} to~\ref{app:serghei-floor}). SynxFlow uses its single-GPU solver on the
full domain and its multi-GPU solver, with two GPUs, on the masked domain.

\begin{figure}[!htbp]
  \centering
  \includegraphics[width=\linewidth]{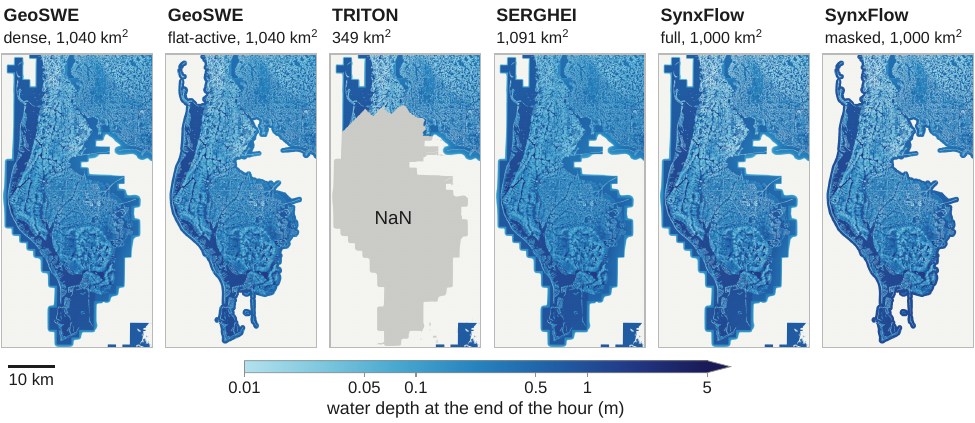}
  \caption{Rain-driven case: water depth at the end of the hour, where it exceeds
  0.01\,\unit{m}, on a logarithmic color scale. Headings give the area above that depth inside
  the active set, land and water together. TRITON's field is that of the single-precision run, in
  which 65\,\% of the active set has no valid value (``not a number'', NaN; 45\,\% of the full rectangle,
  Table~\ref{tab:nanloss}). SERGHEI runs with the 5\,\unit{mm} floor, and the masked
  SynxFlow field comes from its multi-GPU solver.}
  \label{fig:milton-final}
\end{figure}

GeoSWE, SynxFlow, and SERGHEI end the hour with valid fields that agree closely
(Fig.~\ref{fig:milton-final}). We compare depths at the end of the hour over the
active set, for cells deeper than 0.3\,\unit{m} in
either field. Against GeoSWE dense, SynxFlow's full configuration scores CSI
0.990 with 1.4\,\unit{cm} RMSE, and SERGHEI scores CSI 0.987 with
1.8\,\unit{cm}. On land, the wet areas of GeoSWE and SynxFlow agree within 0.1\,\% at a 30\,\unit{cm}
threshold and differ by 5\,\% at 1\,\unit{cm}.

In the GeoSWE and SynxFlow full-domain runs, the change in stored water accounts for
99.8\,\% of the $393\times10^{6}\,\unit{m^3}$ of rain supplied (Table~\ref{tab:massbal}). About 8\,\%
of this rain ends the hour outside the active set, nearly all of it in the
surrounding sea. The masked configurations give nearly the same inland depths as the
full-domain runs and differ from them near the shore.

A masked domain has no open sea into which the runoff can spread, so the condition at its edge
controls how the water near the shore drains. With the hybrid condition, the active set of GeoSWE
flat-active gains $345\times10^{6}\,\unit{m^3}$ of water during the hour, against
$361\times10^{6}\,\unit{m^3}$ in the full-domain runs, and with the edge 1\,\unit{km} farther out
$359\times10^{6}\,\unit{m^3}$. The other conditions we tested give 317 to
$385\times10^{6}\,\unit{m^3}$ (Table~\ref{tab:ringvol}).

\subsection{Steady sheet-flow test}
\label{sec:kinematic}
\begin{figure}[!htbp]
  \centering
  \includegraphics[width=\linewidth]{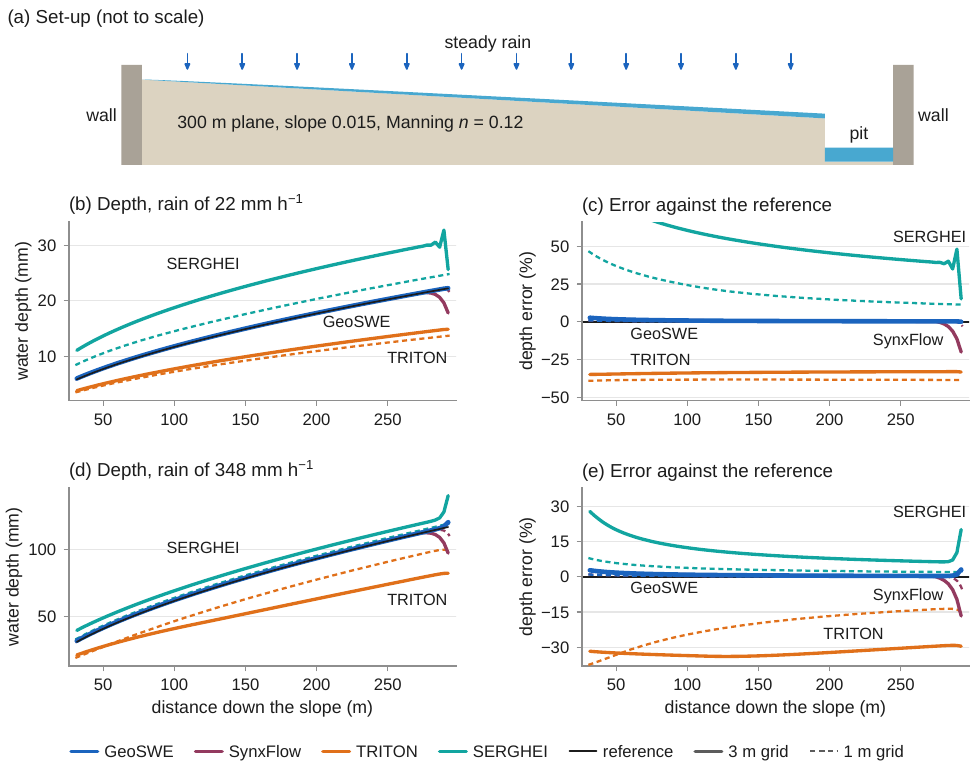}
  \caption{Steady sheet-flow test on grids of 3 and 1\,\unit{m}.
  (a)~Set-up. (b, c)~Water depth and signed relative error against the steady reference at
  22\,\unit{mm\,h^{-1}}, the mean rain rate of the standing-tide case. (d, e)~The same at
  348\,\unit{mm\,h^{-1}}, the mean rain rate of the rain-driven case. Over the scored
  part of the slope ($x=30$--294\,\unit{m}) on the 3\,\unit{m} grid, mean absolute relative
  errors are about 1\,\% for GeoSWE and SynxFlow at both rates and range from
  11 to 53\,\% for TRITON and SERGHEI.}
  \label{fig:plane-kinematic}
\end{figure}

The main inundation scores use thresholds of 0.1 or 0.3\,\unit{m}, above much of the
sheet flow that feeds the flooded areas. To examine these shallower depths, we apply
uniform rain to a 300\,\unit{m} plane of slope $S=0.015$ with $n=0.12$. The plane is
walled on the sides and drains into a pit at its foot (Fig.~\ref{fig:plane-kinematic}a).
We run each code to steady state at two rain rates, using the mean over cells receiving
rain in each benchmark case: $r=22\,\unit{mm\,h^{-1}}$ for the standing-tide case
(Fig.~\ref{fig:plane-kinematic}b, c) and $r=348\,\unit{mm\,h^{-1}}$ for the rain-driven
case (Fig.~\ref{fig:plane-kinematic}d, e).
At the lower rate, the water is only 6--22\,\unit{mm} deep, less than the bed step of
45\,\unit{mm} between neighboring cells of the 3\,\unit{m} grid. At the higher rate,
it is 30--117\,\unit{mm} deep. SERGHEI runs this test with a depth floor of 1\,\unit{mm}
instead of the 5\,\unit{mm} of the benchmark. At the lower rain rate, a floor of
$10^{-6}\,\unit{m}$ gives the same depths within 0.01\,\%.

The reference is a numerical solution of the steady governing equations. Under uniform rain, mass balance
gives the discharge per unit width, $q(x)=hu=r\,x$, with $x$ measured from the top of the slope, and the
steady momentum balance determines the depth:
\begin{equation}
\label{eq:sheetflow}
\frac{\mathrm{d}}{\mathrm{d}x}\!\left(\frac{q^{2}}{h}+\tfrac12 g h^{2}\right)
   = g\,h\,\big(S-S_{\mathrm{f}}\big),
\qquad
S_{\mathrm{f}}=\frac{n^{2}q^{2}}{h^{10/3}},
\qquad
q(x)=r\,x ,
\end{equation}
with $S_{\mathrm{f}}$ the Manning friction slope of Eq.~(\ref{eq:friction}).
We solve Eq.~(\ref{eq:sheetflow}) by iteration (script in the repository). The reference leaves out the
drawdown toward the pit.

On the 3\,\unit{m} grid, GeoSWE's mean absolute relative depth error over the scored
part of the slope is 0.75\,\% at the lower rain rate and 0.80\,\% at the higher rate,
compared with 1.21\,\% and 1.15\,\% for SynxFlow (Fig.~\ref{fig:plane-kinematic}c, e).
On the 1\,\unit{m} grid, both models have mean absolute relative errors below
0.4\,\% at both rates.

At 3\,\unit{m}, TRITON underestimates depth by 34\,\% at the lower rain rate and 32\,\% at the
higher rate, while SERGHEI overestimates it by 53\,\% and 11\,\%, respectively. At
1\,\unit{m}, the corresponding error magnitudes are 38\,\% and 21\,\% for TRITON and
20\,\% and 3\,\% for SERGHEI. The four codes thus give similar inundation extents in
Pinellas but differ substantially in a flow regime that the inundation thresholds
largely exclude.

\subsection{Feasibility of the Florida and CONUS simulations}
\label{sec:scalelimits}

Of the four codes, only GeoSWE is expected to accommodate the CONUS grid on eight GPUs of the
types considered here, given the projected memory requirements and cell-count limits. The Florida
grid is also projected to fit within the memory and cell-count limits of SynxFlow on four GPUs.
Only GeoSWE was run on these domains. For the other three codes, we estimate GPU memory requirements
from the Pinellas benchmark. For TRITON and SynxFlow, we also account for a limit of approximately
537~million cells per GPU in the single-precision versions tested here (Appendix~\ref{app:capacity}).

\begin{figure}[!htbp]
  \centering
  \includegraphics[width=\linewidth]{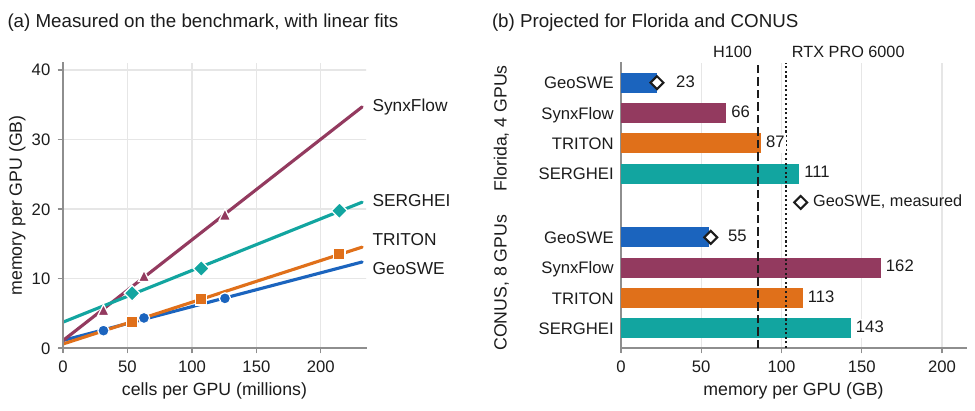}
  \caption{(a)~Memory per GPU against cells per GPU in the benchmark: the measurements of
  Table~\ref{tab:master} on one, two, and four GPUs and straight lines fitted to them.
  (b)~Projected memory per GPU for Florida and CONUS, with the memory of one H100
  of the benchmark (85.5\,\unit{GB}) and of one RTX~PRO~6000 of the Florida and CONUS runs
  (102.6\,\unit{GB}), and the values measured in the GeoSWE runs on the GPU with the highest use. Those runs keep the
  rainfall table in CPU memory, so neither the projection nor the
  measurement includes it.}
  \label{fig:memfit}
\end{figure}

Figure~\ref{fig:memfit} projects the memory of each code to the numbers of GPUs of our
application runs, four for Florida and eight for CONUS. We fit a rate per cell and
a fixed amount per GPU to the benchmark measurements and apply them to the cells that the code
must store: the full rectangle for TRITON and SERGHEI, and the active cells for
SynxFlow and GeoSWE.

The projections assume that memory grows linearly with the number of cells, and we give no error
bars for them. Two checks are available: the scaling runs give a
rate per cell for the flat layout within 11\,\% of the benchmark fit, and the fit
reproduces the memory measured in the Florida and CONUS runs to within 2\,\%.
The size of the rainfall data increases with the area of the domain. We did not measure this growth
for the comparison codes, so their projections may be too low.

On four GPUs, the Florida rectangle requires 1.44~billion cells per GPU, above the
limit of the TRITON version we tested. TRITON has simulated larger domains on supercomputers
\citep{kao2023scaling}. SynxFlow would store the Florida active set in an estimated 77\,\% of
the memory of four H100 GPUs. For CONUS on eight GPUs, however, its projected memory and
cell count per GPU both exceed the available capacity. SERGHEI can distribute the domain
across many nodes, but its projected memory exceeds the four-GPU allocation for Florida and
the eight-GPU allocation for CONUS (Appendix~\ref{app:capacity}).

The Florida and CONUS runs also require prescribed water levels that
vary in time along an irregular coastline inside the grid. The released versions of TRITON, SERGHEI,
and SynxFlow apply water levels at the edges or outlines of the domain and have no built-in equivalent
of the coastal ring (Appendix~\ref{app:functionality}).

\section{Applications to Hurricane Helene}
\label{sec:apps}

We use the same flat-active solver for three independent 72\,\unit{h} simulations of Hurricane
Helene. Each domain has its own terrain, active set, and gauge-driven coastal ring. The smaller
domains receive no boundary data from the larger ones. In Florida and CONUS, neighboring GPUs
exchange flow variables at every step. The cuts between GPUs therefore introduce no additional
physical boundary conditions.

The simulations measure the resources needed to advance these domains with radar rainfall
and observed coastal water levels. Their physical settings are uncalibrated, and
Table~\ref{tab:claims} states what each experiment in this paper shows and does not show. Pinellas runs on one H100 GPU, Florida on four NVIDIA
RTX~PRO~6000 Blackwell GPUs, and CONUS on eight, with 102.6\,\unit{GB} of memory per
Blackwell GPU. Including output, the three runs advance 8 to 20 times faster than real
time (Table~\ref{tab:apps}).

The runs treat land losses differently: Green--Ampt infiltration for Pinellas,
a karst depth cap and a uniform recession sink for Florida, and no losses for CONUS. We do not use the Pinellas
soil model for the larger domains. In much of Florida the water table is
shallow and the soil holds little more water. By our estimate, the soil in this model would be full on about
two thirds of the land before the end of the run and would then take in no more rain (Appendix~\ref{app:karst}). For CONUS we leave losses out; the stored
water can then be checked directly against the rainfall, but too much of it stays on land.
All three runs use the radar-only MRMS rain rate, which is too low in the mountains of
North Carolina: its 72\,\unit{h} total there is about 20\,\% below the gauge-corrected MRMS total.

\begin{table}[!htbp]
\centering
\caption{What each experiment shows and does not show. None of them is an independent validation of flood predictions.}
\label{tab:claims}
\setlength{\tabcolsep}{5pt}
\begin{tabular}{@{}>{\raggedright\arraybackslash}p{0.30\linewidth}
                  >{\raggedright\arraybackslash}p{0.36\linewidth}
                  >{\raggedright\arraybackslash}p{0.28\linewidth}@{}}
\tophline
Experiment & Shows & Does not show \\
\middlehline
Dense and flat-full (Sect.~\ref{sec:verify}) & that the flat layout gives the solution of the dense layout on the same cells & that any configuration is physically correct \\
Cross-code benchmark (Sect.~\ref{sec:benchmark}) & the measured cost on one type of node, and the agreement of the flood fields, in single precision (TRITON in double in the rain-driven case) & a general ranking of the codes; their behavior at their default settings \\
Sheet-flow test (Sect.~\ref{sec:kinematic}) & the accuracy of sheet flow against a high-accuracy steady reference, at the stated depth floors & convergence of wetting and drying \\
Wider active sets (Sect.~\ref{sec:maskbias}) & that a wider active set lowers the error in maximum depth, in two cases on one domain & a general bound on this error \\
Synthetic scaling (Sect.~\ref{sec:scaling}) & the weak-scaling efficiency of the flat layout: about 99\,\% on 32 NVIDIA GPUs, 97\,\% on 128 nodes of Frontier (512 AMD GPUs) & scaling on real terrain beyond one node \\
Pinellas event run (Sect.~\ref{sec:pinellas-event}) & a complete simulation of the storm with gauge forcing, on one GPU & a validated hindcast \\
Florida run (Sect.~\ref{sec:florida}) & a 72\,\unit{h} run at the scale of a state, with simple, uncalibrated land losses & calibrated hydrology of Florida \\
CONUS run (Sect.~\ref{sec:conus}) & that one node can hold a continental domain with gauge-driven coasts and run it for 72\,\unit{h} & flood depths or extent; coastal levels in one common datum \\
\bottomhline
\end{tabular}
\end{table}

\begin{table}[!htbp]
\centering
\caption{The three application runs. Memory is in decimal GB; the value per GPU is that of the GPU with the highest use.
For Pinellas we convert the driver's 13.7\,\unit{GiB} to GB. Wall time covers stepping and
output from prepared inputs, with depth fields written every 15\,\unit{min} for Pinellas and
hourly for Florida and CONUS. The factor by which a run is faster than real time is 72\,\unit{h}
divided by this wall time.}
\label{tab:apps}
\setlength{\tabcolsep}{6pt}
\begin{tabular}{@{}l r r r@{}}
\tophline
Quantity & Pinellas 3\,\unit{m} & Florida 10\,\unit{m} & CONUS 30\,\unit{m} \\
\middlehline
Cells in the rectangle  & 214.4~million & 5.77~billion  & 15.00~billion \\
Active cells            & 125.6~million (59\,\%) & 1.78~billion (31\,\%) & 8.88~billion (59\,\%) \\
GPUs                    & 1 H100     & 4 RTX~PRO~6000       & 8 RTX~PRO~6000 \\
Active cells per GPU    & 125.6~million & 444~million & 1,110~million \\
Memory per GPU          & 14.7\,\unit{GB} & 22.4\,\unit{GB} & 55.9\,\unit{GB} \\
Memory on all GPUs      & 14.7\,\unit{GB} & 90\,\unit{GB} & 442\,\unit{GB} \\
Coastal gauges          & 4          & 24                   & 185 \\
Time steps              & 942,776 & 666,790         & 382,557 \\
Wall time per step      & 13.7\,\unit{ms} & 36.9\,\unit{ms} & 84\,\unit{ms} \\
Wall time               & 3.6\,\unit{h} & 6.8\,\unit{h}         & 8.9\,\unit{h} \\
Times faster than real time & 20.1 & 10.5 & 8.1 \\
Cell updates per second & $9.2\times10^{9}$ & $4.8\times10^{10}$ & $1.1\times10^{11}$ \\
Land losses             & Green--Ampt & depth cap, 5\,\unit{mm\,h^{-1}} sink & none \\
\bottomhline
\end{tabular}
\end{table}

\subsection{Pinellas County at 3\,\unit{m} on one GPU}
\label{sec:pinellas-event}

\begin{figure}[!htbp]
  \centering
  \includegraphics[width=\linewidth]{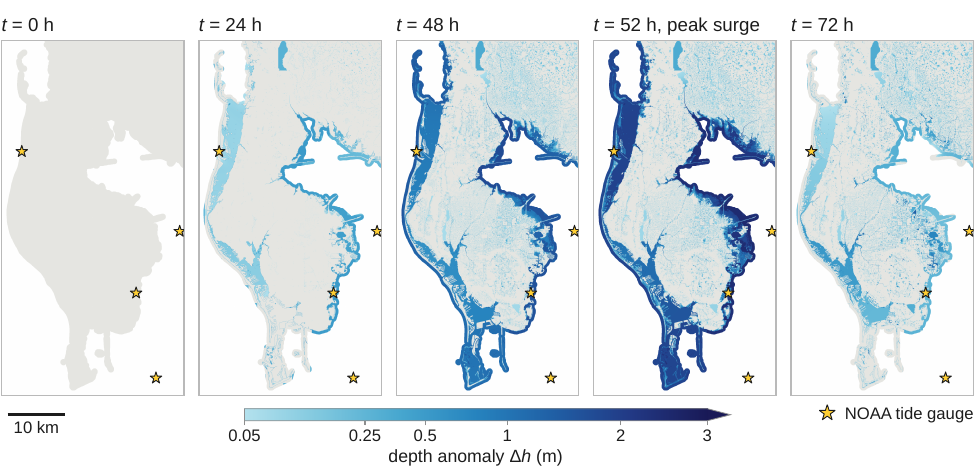}
  \caption{Pinellas County at 3\,\unit{m} during Hurricane Helene: depth
  anomaly $\Delta h=h(t)-h(t_0)$ inside the active set. The four NOAA CO-OPS tide gauges
  drive the coastal ring, the narrow band along the coast in which the water level is
  prescribed.}
  \label{fig:pin3m-event}
\end{figure}

On one H100 GPU, the 72\,\unit{h} simulation of Pinellas County at
3\,\unit{m} takes 3.6\,\unit{h}, 20.1 times faster than real time
(Table~\ref{tab:apps}). Figure~\ref{fig:pin3m-event} shows the depth anomaly.
The prescribed coastal water level peaks near $t=52\,\unit{h}$. By 72\,\unit{h} the surge has largely receded.
What remains is inland ponding and a smaller anomaly in the bays.

The run uses the 125.6~million active cells and the bed of the
cross-code benchmark. That bed has no bathymetry, so
depths over open water are not real water depths. Four NOAA CO-OPS gauges drive
the coastal ring, MRMS supplies the rainfall, and Green--Ampt infiltration takes
its parameters by soil map unit from the Soil Survey Geographic database (SSURGO) of the Natural
Resources Conservation Service (NRCS) \citep{nrcsssurgo}. The run starts from the observed pre-storm tide, and the intertidal zone
starts dry. It needs more memory and more time per step than the
benchmark on the same cells, because it also computes infiltration and time-varying forcing,
builds its mesh on the GPU, and uses the three-kernel step (Appendix~\ref{app:runconfig}).

To check the interpolated water levels, we withhold each gauge in turn and
reconstruct its record from the others. The median RMSE is
9.4\,\unit{cm} and the median absolute peak error 6.7\,\%. The
open-Gulf Clearwater gauge has the largest RMSE, 22.5\,\unit{cm}
(Appendix~\ref{app:loo}).

\subsection{Florida at 10\,\unit{m} on four GPUs}
\label{sec:florida}

\begin{figure}[!htbp]
  \centering
  \includegraphics[width=\linewidth]{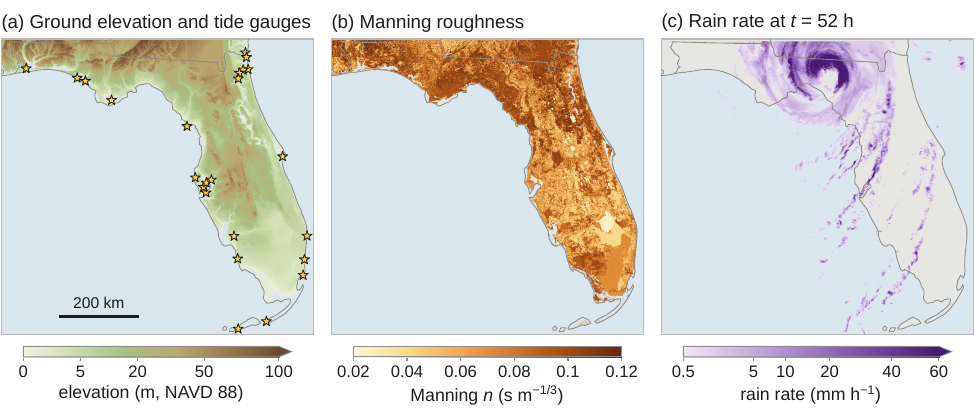}
  \caption{Prepared Florida 10\,\unit{m} inputs: (a)~ground elevation above the North American
  Vertical Datum of 1988 (NAVD~88), with the NOAA CO-OPS tide gauges that drive the coastal
  ring; (b)~Manning roughness from NLCD 2021 land cover; (c)~MRMS rain rate at $t=52\,\unit{h}$,
  1\,\unit{h} after landfall.}
  \label{fig:florida-inputs}
\end{figure}

\begin{figure}[!htbp]
  \centering
  \includegraphics[width=\linewidth]{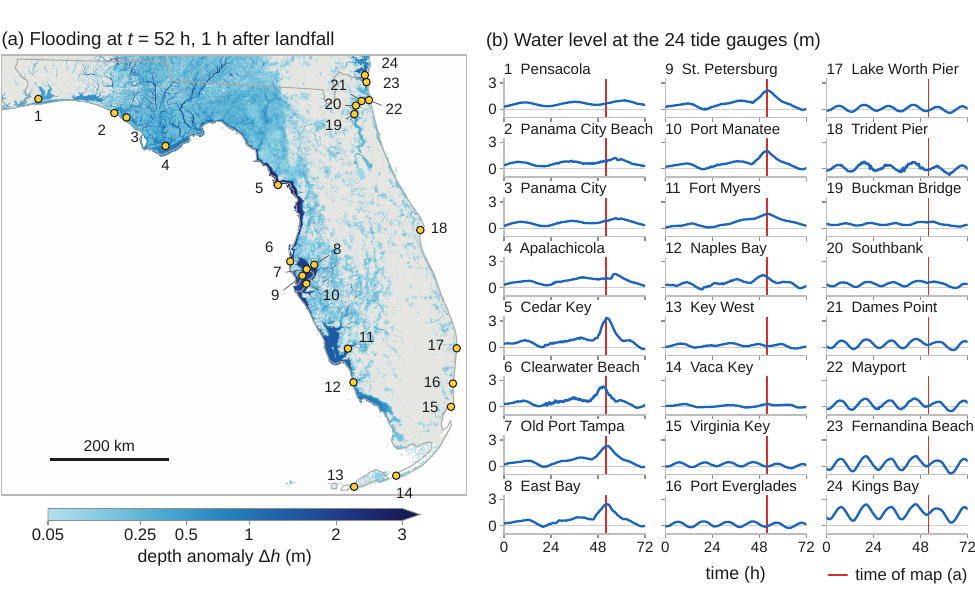}
  \caption{Florida at 10\,\unit{m}. (a)~Depth anomaly at $t=52\,\unit{h}$, 1\,\unit{h} after Helene's
  landfall, as maxima over blocks of $30\times30$ cells. Numbers mark the 24 NOAA CO-OPS gauges that
  drive the coastal ring. (b)~Water levels at these gauges over the 72\,\unit{h}, with the time of the map in
  panel~(a).}
  \label{fig:florida-result}
\end{figure}

The Florida domain occupies 31\,\% of its bounding rectangle at 10\,\unit{m} resolution
(Fig.~\ref{fig:florida-inputs}). Its 1.78~billion active cells take 90\,\unit{GB} of memory on the four GPUs together. The 72\,\unit{h} simulation takes 6.8\,\unit{h}, 10.5 times faster
than real time (Table~\ref{tab:apps}). Writing the hourly depth fields accounts
for 22\,\% of that time. Within a step, the combined kernel takes 75\,\% of the time and the exchange
between GPUs less than 1\,\%; the sinks, the sponge, the ring, and the wave speed take
the rest. Around the time of landfall, the largest modeled depth anomalies
occur along the Big Bend coast and in Tampa Bay
(Fig.~\ref{fig:florida-result}).

We condition the DEM by breaching and filling \citep{lindsay2016breaching}, so that water is not
trapped behind artificial dams. Two sinks represent land losses. One caps the depth in closed karst
basins, and the other, the recession sink, removes 5\,\unit{mm\,h^{-1}} from all
land. Both are simple and uncalibrated; Appendix~\ref{app:karst} compares three configurations. The run
uses no bathymetric data: the nearshore bed inside the ring
deepens with the distance from the shore.
Appendix~\ref{app:florida-summary} gives the run summary.

As for Pinellas, we check the coastal water levels by withholding one gauge at a time.
Over the 24 gauges, the median RMSE is 14.0\,\unit{cm} and the median
absolute peak error 9.6\,\%. The errors are largest where gauges are far apart or refer to different vertical
datums. At Cedar Key, the
gauge closest to landfall, the reconstruction underestimates the observed peak
by 32\,\%. The different datum of one gauge, Kings Bay, raises the prescribed level by more than
0.5\,\unit{m} on 1.5\,\% of the ring, near the Georgia border.

\subsection{CONUS at 30\,\unit{m} on eight GPUs}
\label{sec:conus}

\begin{figure}[!htbp]
  \centering
  \includegraphics[width=\linewidth]{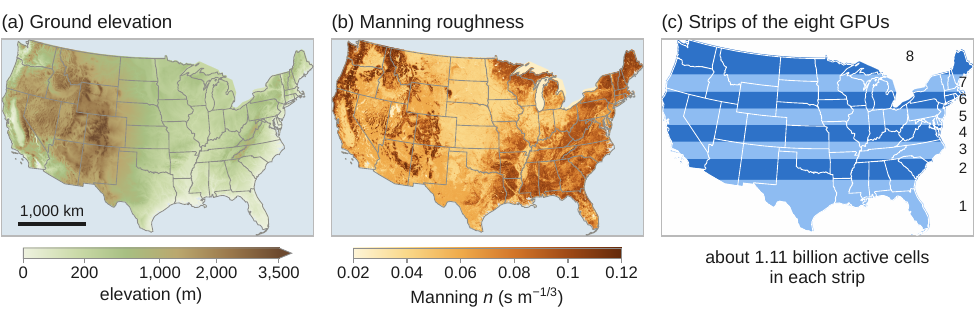}
  \caption{Prepared CONUS 30\,\unit{m} inputs: (a)~ground elevation, (b)~Manning roughness from
  NLCD 2021 land cover, and (c)~the strips of the eight GPUs. Each strip holds about
  1.11~billion active cells, so a strip is narrow where the west--east grid rows hold many active cells.}
  \label{fig:conus}
\end{figure}

At 30\,\unit{m} resolution, the CONUS domain contains 8.88~billion active cells,
equivalent to 59\,\% of the 15.00~billion cells in the rectangle defined by the land-cover
data (Fig.~\ref{fig:conus}). Each of the eight GPUs advances about 1.11~billion active
cells. The run takes 442\,\unit{GB} of GPU memory, at most 55.9\,\unit{GB} on one GPU. This corresponds
to about 50~bytes per active cell, close to the value for Florida despite the fivefold
increase in domain size. Stepping and hourly output take 8.9\,\unit{h} for the 72\,\unit{h}
scenario, 8.1 times faster than real time (Table~\ref{tab:apps}). Output accounts for
24\,\% of this time. Start-up takes another 2\,\unit{min}.

\begin{figure}[!htbp]
  \centering
  \includegraphics[width=\linewidth]{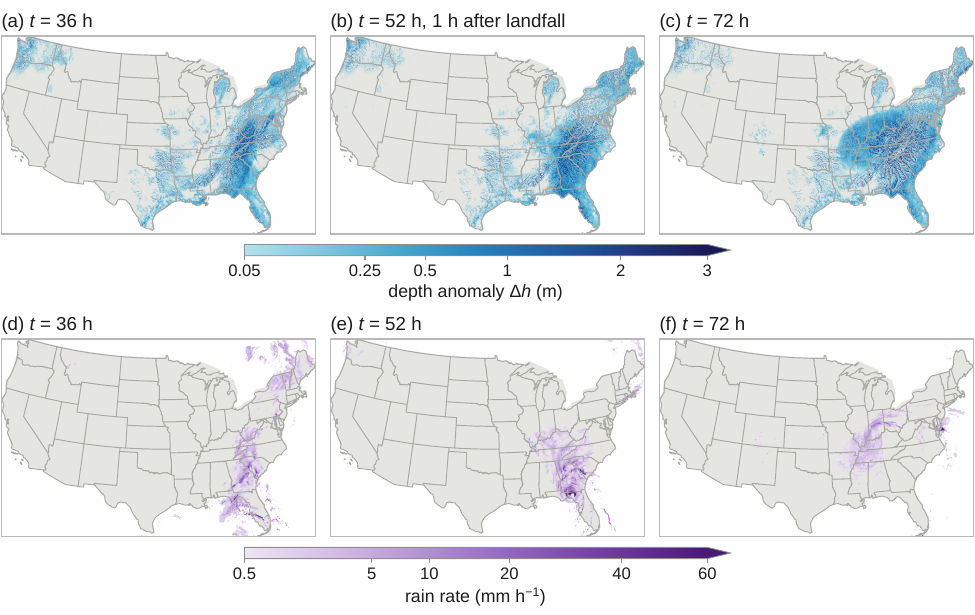}
  \caption{Hurricane Helene over CONUS at 30\,\unit{m}, without infiltration or
  drainage. (a--c)~Depth anomaly $\Delta h=h(t)-h(t_0)$ on land, where it exceeds
  0.05\,\unit{m}, at $t=36$, 52, and $72\,\unit{h}$. (d--f)~MRMS rain rate at the same times. The
  anomaly maps show the maxima of blocks of $30\times30$ cells (0.9\,\unit{km}), averaged over
  $4\times4$ blocks. The maxima keep narrow flow paths visible but
  exaggerate their area; Table~\ref{tab:conus-envelope} gives the area at the full
  resolution.}
  \label{fig:conus-flood}
\end{figure}

Runoff collects in the river networks, most visibly in the Appalachians and the
Piedmont (Fig.~\ref{fig:conus-flood}). Between 36 and 72\,\unit{h} the wet area grows
by a factor of 1.7, and every reported percentile of the depth anomaly rises
(Table~\ref{tab:conus-envelope}).
At 72\,\unit{h}, the anomaly exceeds 5\,\unit{m} on 1,880\,\unit{km^2}, 98\,\% of it in open
river valleys. The largest value, 36\,\unit{m}, stands in R.~D.~Bailey
Lake, a flood-control reservoir in West Virginia whose dam has no outlet in the
model.

\begin{table}[!htbp]
\centering
\caption{Depth anomaly $\Delta h=h(t)-h(t_0)$ of the CONUS run at the full
30\,\unit{m} resolution, on land; open water (NLCD class 11)
is left out. Left: area above each threshold. Right: percentiles over the wet
cells ($\Delta h>0.05\,\unit{m}$). The maximum stands in a reservoir without
an outlet in the model and is not a physical flood depth.}
\label{tab:conus-envelope}
\setlength{\tabcolsep}{5pt}
\begin{tabular}{l rr @{\qquad\qquad} l rr}
\tophline
Threshold & \multicolumn{2}{c}{Area above threshold (\unit{km^2})} &
Percentile & \multicolumn{2}{c}{$\Delta h$ of wet cells (\unit{m})} \\
 & $t=36\,\unit{h}$ & $t=72\,\unit{h}$ & & $t=36\,\unit{h}$ & $t=72\,\unit{h}$ \\
\middlehline
0.05\,\unit{m} & 97,485 & 160,923 & 50\,\%   & 0.17 & 0.21 \\
0.10\,\unit{m} & 67,263 & 120,045 & 90\,\%   & 0.82 & 1.39 \\
0.30\,\unit{m} & 31,262 & 62,670 & 99\,\%   & 3.22 & 5.33 \\
1.0\,\unit{m} & 7,377 & 22,287 & 99.9\,\% & 7.09 & 10.34 \\
5.0\,\unit{m} & 309 & 1,880 & max    & 20.6 & 35.8 \\
\bottomhline
\end{tabular}
\end{table}

The run has no infiltration and no inland drainage, so the rain stays on the surface until it flows
out at the edges of the domain. The depths are still not an upper bound on the real ones, because losses
also change where and when the water flows. We breach and fill the DEM as for Florida and also fill the smaller
closed pits that remain, so that water does not collect in them (Appendix~\ref{app:workflow}). As in Florida, the run uses no bathymetric data,
and the nearshore bed deepens with the distance from the shore. At the start, the sea is at rest,
$h=\max(0,-b)$, and inland areas below sea level are dry. The coastal
ring, 500\,\unit{m} offshore, uses records from 185 coastal NOAA CO-OPS
gauges. Of these, 34 refer to local mean sea level because no level in NAVD~88 is available there,
so the coastal levels do not share one datum.
Appendix~\ref{app:conus-details} gives the run summary, the gauge datums, and further checks.

We keep the full domain because runoff can leave the area where the rain fell and because one prepared
domain can serve every storm whose flooding stays inside it. Most of the computation in this run therefore goes to
cells that receive little or no water. Over the 72\,\unit{h}, 41\,\% of the active cells
receive some rain, and only 10\,\% receive 50\,\unit{mm} or more. At
72\,\unit{h}, land whose depth has risen by more than 5\,\unit{cm} covers
2.0\,\% of the active area.

As an early check on water storage, we consider cells that have received rain and lie
at least 30\,\unit{km} inland of the ring. After 2\,\unit{h}, the increase in storage on
these cells amounts to 99.7\,\% of the 2.1\,\unit{km^3} of rain delivered to them.
Water can cross the perimeter of this region, so the two quantities need not agree exactly.

Over 72\,\unit{h}, storage across the whole domain increases by 153.9\,\unit{km^3}, of which
121.1\,\unit{km^3} comes from rainfall. With no land losses, the difference of
32.8\,\unit{km^3} provides an estimate of net boundary inflow. It also includes any
numerical imbalance in the water budget (Appendix~\ref{app:conus-exchange}). The estimate
oscillates with the tide (Fig.~\ref{fig:conus-budget}), and 14.3\,\unit{km^3} accumulates
in the first hour as the nearshore water adjusts to the prescribed level.

\conclusions[Conclusions and outlook]
\label{sec:conclusions}

GeoSWE makes full shallow-water simulation of a continental domain possible on a single multi-GPU node.
On eight GPUs, 72\,\unit{h} of Hurricane Helene over CONUS at 30\,\unit{m} took 8.9\,\unit{h}, with 8.88~billion cells
in one coupled domain and coastal water levels from tide gauges. The run used 442\,\unit{GB} of GPU memory,
just over half of what the node holds, which leaves room for larger domains. By our projection from the Pinellas
benchmark, SynxFlow, TRITON, and SERGHEI would each need more memory than this node has. Beyond one node, GeoSWE
kept a weak-scaling efficiency of 97\,\% up to 1.02~trillion cells on 128 nodes of the Frontier supercomputer, in
a synthetic test.

GeoSWE reaches this scale without simplifying the equations. In the Pinellas standing-tide benchmark,
it advanced the same cells more than ten times as fast per step as SynxFlow, the solver we had used before, and more
than twice as fast as TRITON and SERGHEI, with less memory per GPU than any of them. Leaving out 41\,\% of the cells
made it more than three times as fast as TRITON and SERGHEI and changed maximum depths on land by about 1\,\unit{cm}
(root mean square). On one GPU, GeoSWE started in a few seconds with a saved mesh, compared with 13\,\unit{min} or
more for SynxFlow, even with the binary input that we had added to it.

In steady sheet flow, millimeters to centimeters deep, GeoSWE's mean absolute relative depth error on a 3\,\unit{m}
grid was below 1\,\%, while those of the other codes ranged from about 1\,\% for SynxFlow to
53\,\% for SERGHEI. All four codes agreed closely on flood extent in the Pinellas benchmark, so agreement on extent
does not reveal such differences in shallow runoff.

The three Helene simulations test computational capacity and are not validated flood predictions. Their settings
are uncalibrated, and the continental simulation includes no infiltration or other losses on land. The next step
toward prediction is calibration and validation against observed flood extent and depth, together with better
information on the nearshore bed, the coastal water levels, and the losses on land. For a new domain, we
recommend testing the extent of the active set first, by moving its boundary outward and measuring how much the
depths change in the area of interest.

Large simulations can now be repeated on a single node. At the measured run times, one node could complete more
than two 72\,\unit{h} simulations of CONUS per day, and eight GPUs, each with its own run, could complete 100 of
Pinellas County at 3\,\unit{m} in about two days. For a fixed domain, the same mesh can be reused with different
rainfall, coastal water levels, and roughness, and with local changes of the terrain, such as a new levee. This
makes GeoSWE useful for model calibration, what-if analysis, ensemble forecasting with predicted rainfall and
coastal levels, and the generation of training data for machine learning. CLDNet \citep{si2026cldnet} and
C-STRIDE \citep{tong2026cstride}, for example, learn to predict flood depths in the Des Plaines River basin from
about 100 simulated storms each. With GeoSWE, such training data can be generated for coupled inland and coastal
domains, where storm surge and rainfall act together.

\subsection*{Acknowledgments}

This material is based upon work supported by the National Science Foundation under Grant No.~2325631, by a
2025 IDEaS + Cloud Hub award at the Georgia Institute of Technology, and by the U.S.
Department of Energy (DOE) under Contract No.~DE-AC05-00OR22725 through the Genesis Mission project. This research was supported in part through research cyberinfrastructure resources and services provided by the
Partnership for an Advanced Computing Environment (PACE) at the Georgia Institute of Technology.
We thank the Nexus team for early access to Nexus, which is supported by the
National Science Foundation under award No.~2505662. This research also used resources of the Oak Ridge
Leadership Computing Facility, a DOE Office of Science User Facility supported under Contract No.~DE-AC05-00OR22725.
Claude Code (Anthropic) and Codex (OpenAI) were used to assist code development and manuscript editing; the
author reviewed and verified all generated content and takes full responsibility for it.

\subsection*{Code and data availability}

The current version of GeoSWE is available at \url{https://github.com/GeoSWE/geoswe} under the BSD 3-Clause
License. The version described here, v1.1.1 (commit \texttt{c3a2a29}), is archived on Zenodo
\citep{chen2026geoswe} and can be installed with \texttt{pip install geoswe==1.1.1}. The user guide is at
\url{https://geoswe.readthedocs.io}.
The repository includes a quick start, which needs only a CPU, and the sheet-flow test of
Sect.~\ref{sec:kinematic}.

Two more archives hold the data. The records archive \citep{chen2026records} contains the benchmark (prepared
inputs, run scripts, logs, depth fields, scoring scripts, the GeoSWE source code used, and our changes to
SERGHEI and SynxFlow), the scripts and settings of the Florida and CONUS runs, and the scripts and data of the figures.
The terrain archive \citep{chen2026terrain} contains the inputs of the Florida and CONUS runs.

All raw inputs are public federal data: USGS 3DEP \citep{usgs3dep} and NOAA CUDEM \citep{cudem} elevation, NLCD
2021 land cover \citep{dewitz2023nlcd}, NRCS SSURGO soils \citep{nrcsssurgo}, MRMS rainfall
\citep{zhang2016mrms} from the Iowa Environmental Mesonet archive \citep{iemarchive}, and NOAA CO-OPS water
levels \citep{noaacoops}. Appendix~\ref{app:repro} gives the versions and settings of all four codes.

\appendix
\renewcommand{\thetable}{A\arabic{table}}
\renewcommand{\thefigure}{A\arabic{figure}}
\setcounter{table}{0}
\setcounter{figure}{0}

\section{Numerical-method details}
\label{app:verify}

This appendix gives the Green--Ampt update, further solver
settings, the effect of the depth floors, tests of the coastal-ring interpolation, and a
convergence check of the higher-order options.

\subsection{Green--Ampt infiltration update}
\label{app:ga}

Infiltration is a separate stage after the flow update. Its capacity follows the
Green--Ampt law,
\begin{equation}
\label{eq:ga}
f(F) = K_{\mathrm{s}}\left(1 + \frac{(\psi + h)\,\Delta\theta}{F}\right),
\end{equation}
with ponded depth $h$, cumulative infiltrated depth $F$, saturated hydraulic conductivity
$K_{\mathrm{s}}$, wetting-front suction $\psi$, and moisture deficit $\Delta\theta$. The capacity is
singular as $F\to0$, so we integrate it implicitly, holding $h$ at its value before the
sink. The backward-Euler trial value is
\begin{equation}
\label{eq:gaupdate}
F^{\mathrm{trial}} = \tfrac12\left(a +
\sqrt{a^2 + 4K_{\mathrm{s}}\,\Delta t\,(\psi+h)\,\Delta\theta}\right),
\qquad a = F^{n} + K_{\mathrm{s}}\,\Delta t .
\end{equation}
The accepted increment is limited by available water and remaining storage:
\begin{equation}
\label{eq:gaaccept}
\Delta F=\min\big(\max(F^{\mathrm{trial}}-F^{n},0),\;h,\;F_{\max}-F^{n}\big),
\qquad F^{n+1}=F^n+\Delta F.
\end{equation}
For $h>0$, the update sets $h\mapsto h-\Delta F$ and
$(hu,hv)\mapsto(1-\Delta F/h)(hu,hv)$, which preserves velocity. Dry cells and cells
with $K_{\mathrm{s}}=0$ are skipped. The parameters $K_{\mathrm{s}}$, $\psi$, and $\Delta\theta$ and the
storage cap $F_{\max}$ are supplied per cell.

\subsection{Solver settings}
\label{app:runconfig}

Table~\ref{tab:runconfig} lists the main settings of the benchmark and the applications. The scaling runs use the same CFL number
and a new time step after every update. Their CFL floor is zero, which has no effect on an everywhere-wet domain.

\begin{table}[!htbp]
\centering
\caption{Solver settings of the Pinellas 3\,\unit{m} benchmark and of the three applications. Dashes mark terms that are switched off. The
benchmark uses a common initial water level instead of the coastal ring. SSURGO is the Soil Survey
Geographic database.}
\label{tab:runconfig}
\setlength{\tabcolsep}{4pt}
\begin{tabular}{>{\raggedright\arraybackslash}p{3.0cm}
                >{\raggedright\arraybackslash}p{2.5cm}
                >{\raggedright\arraybackslash}p{2.5cm}
                >{\raggedright\arraybackslash}p{2.3cm}
                >{\raggedright\arraybackslash}p{2.3cm}}
\tophline
Setting & Benchmark & Pinellas & Florida & CONUS \\
\middlehline
Resolution & 3\,\unit{m} & 3\,\unit{m} & 10\,\unit{m} & 30\,\unit{m} \\
CFL number & 0.5 & 0.5 & 0.5 & 0.5 \\
Velocity norm $V$ & $\max(|u|,|v|)$ & $\sqrt{u^2+v^2}$ & $\sqrt{u^2+v^2}$ & $\sqrt{u^2+v^2}$ \\
Depth floor $h_{\min}$ & $10^{-6}\,\unit{m}$ & $10^{-6}\,\unit{m}$ & $10^{-6}\,\unit{m}$ & $10^{-6}\,\unit{m}$ \\
CFL floor & $=h_{\min}$ & $=h_{\min}$ & $=h_{\min}$ & $=h_{\min}$ \\
Velocity cap & 15\,\unit{m\,s^{-1}} & 15\,\unit{m\,s^{-1}} & 15\,\unit{m\,s^{-1}} & 15\,\unit{m\,s^{-1}} \\
Bed gradient & \multicolumn{4}{l}{central difference, without a limiter} \\
Friction update & \multicolumn{4}{l}{closed form} \\
Kernels of a step (Sect.~\ref{sec:kernels}) & combined & three & combined & combined \\
Rainfall & MRMS & MRMS & MRMS & MRMS \\
Infiltration & -- & Green--Ampt, SSURGO map units & -- & -- \\
Recession sink & -- & -- & uniform 5\,\unit{mm\,h^{-1}}, 0 over open water & -- \\
Karst depth cap & -- & -- & 0.5\,\unit{m} in closed basins & -- \\
Outer boundaries & configuration-dependent (Table~\ref{tab:bcimpl}) & \multicolumn{3}{l}{open-boundary sponge with the gauge-driven coastal ring} \\
Sponge band, $\lambda_{\max}$ & -- & \multicolumn{3}{l}{75 cells, $\lambda_{\max}=0.08$} \\
Coastal ring gauges & -- & 4 & 24 & 185 \\
\bottomhline
\end{tabular}
\end{table}

In the Pinellas runs where we counted it, the velocity cap acted rarely. We counted its use in separate, untimed runs:
482 times in the standing-tide hour and 50 times in the rain-driven hour, on at most
two of the 125.6 million active cells at once. In the first 6\,\unit{h} of the Pinellas event
run, before the surge, it acted 3,120 times, on at most 468 cells at once.

The Pinellas event run uses 13.7\,\unit{GiB} of GPU memory, against 6.6\,\unit{GiB} for the
benchmark on the same active cells. It also holds the infiltration data of
91.9~million pervious cells, the coastal ring, and part of the rainfall table, and it
builds its mesh on the GPU, so that 11.2\,\unit{GiB} are already in use before the first step.

\subsection{Effect of the depth floors}
\label{app:hmin}

A larger depth floor changes the two benchmark cases by at most 1\,\unit{cm} RMSE in the maximum depth
(Table~\ref{tab:hmin}). Raising the floor $h_{\min}$ to 1\,\unit{mm} removes the momentum of shallower water but keeps the
water itself, so depressions still fill. The largest depth of the rain-driven case,
9.10\,\unit{m}, stays the same.

\begin{table}[!htbp]
\centering
\caption{Effect of the depth floor $h_{\min}$ on the two Pinellas 3\,\unit{m} benchmark cases, with all
other settings fixed. CSI and RMSE compare the maximum depth between the two floors at a threshold
of 0.1\,\unit{m}, over the full rectangle less the 60-cell margin.}
\label{tab:hmin}
\setlength{\tabcolsep}{8pt}
\begin{tabular}{l rr rr}
\tophline
Case & \multicolumn{2}{c}{Time steps} & CSI & RMSE \\
 & $h_{\min}=10^{-6}\,\unit{m}$ (used) & $h_{\min}=10^{-3}\,\unit{m}$ & & (\unit{cm}) \\
\middlehline
Standing tide & 16,051 & 16,681 & 0.999 & 1.0 \\
Rain-driven   & 18,822 & 18,817 & 1.000 & 0.01 \\
\bottomhline
\end{tabular}
\end{table}

Raising only the CFL floor, to $10^{-3}\,\unit{m}$, changed neither the time steps nor the fields in any
of the three runs we made, so that floor never limited the step. The other codes use other floors
in both cases: $10^{-10}\,\unit{m}$ in SynxFlow, fixed in its source code; 1\,\unit{mm} in TRITON
(its setting \texttt{hextra}, at the default value); and 5\,\unit{mm} in SERGHEI (its setting
\texttt{dryDepth}). Appendices~\ref{app:triton}
and~\ref{app:serghei-floor} report runs of TRITON and SERGHEI with other floors.

\subsection{Tests of the coastal-ring interpolation}
\label{app:loo}

These tests assess the interpolation between gauges behind the coastal ring for
Hurricane Helene. We withhold each gauge in turn and reconstruct its record from the others
with the rule used in the runs, the $K=4$ nearest gauges weighted by $1/d^{2}$
(Table~\ref{tab:loo}); for Pinellas, which has four gauges, three remain. The largest errors occur
where gauges are far apart or refer to different vertical datums. At Cedar Key, 130\,\unit{km} from
its nearest neighbor, the reconstruction falls 32\,\% short of the 3.31\,\unit{m} peak.
At Trident Pier, 188\,\unit{km} from its nearest neighbor, it bears no relation to the record
($r\approx0$).

Kings Bay and Fernandina are only 12\,\unit{km} apart, and their records have nearly the same shape
($r=0.998$). But CO-OPS publishes no NAVD~88 level for Kings Bay, so its record refers to mean
lower low water and lies about 1.2\,\unit{m} too high. The offset gives both gauges a large
error (121.7\,\unit{cm} and 91.6\,\unit{cm} RMSE). With the record in mean sea
level, as in the CONUS run, the errors are 17.3\,\unit{cm} and
14.8\,\unit{cm}, and the median over all gauges does not change. In the Florida run,
the offset raises the prescribed level by more than 0.5\,\unit{m} on 1.5\,\% of the ring
cells, all near the Georgia border.

Table~\ref{tab:loo-sweep} varies the number of gauges $K$ and the power $p$ in the weights
$1/d^{p}$ on the Florida ring. With the rule used in the runs, the median RMSE is
14.0\,\unit{cm}, within 1.3\,\unit{cm} of the best of the
twelve variants. No variant repairs Kings Bay (118--123\,\unit{cm}), because distance
weighting cannot remove a constant offset between datums. Cedar Key improves as the
rule uses fewer gauges, from a peak error of $-60\,\%$ with all of them to $-32\,\%$ with $K=4$.

\begin{table}[!htbp]
\centering
\caption{Leave-one-out test of twelve interpolation rules on the 24 Florida gauges: the $K$
nearest gauges, weighted by $1/d^{p}$. RMSE is in cm over the time window that all records share,
and peak errors are relative to the observed peak. The runs use the rule in bold.}
\label{tab:loo-sweep}
\begin{tabular}{cc r r r r r}
\tophline
$K$ & $p$ & \multicolumn{3}{c}{RMSE (\unit{cm})} & \multicolumn{2}{c}{Peak error (\unit{\%})} \\
 & & median & 90th percentile & worst (Kings Bay) & median, absolute & Cedar Key \\
\middlehline
2 & 1 & 13.9 & 62.5 & 122.7 & 9.9 & $-30.6$ \\
2 & 2 & 13.1 & 62.8 & 122.8 & 8.9 & $-30.6$ \\
2 & 3 & 13.1 & 63.0 & 122.9 & 9.7 & $-30.5$ \\
4 & 1 & 16.2 & 49.1 & 120.0 & 13.2 & $-32.3$ \\
\textbf{4} & \textbf{2} & \textbf{14.0} & \textbf{48.3} & \textbf{121.7} & \textbf{9.6} & $\mathbf{-32.3}$ \\
4 & 3 & 12.8 & 48.9 & 122.5 & 8.6 & $-32.3$ \\
8 & 1 & 17.4 & 53.2 & 118.5 & 11.7 & $-50.3$ \\
8 & 2 & 15.0 & 53.0 & 121.2 & 8.6 & $-47.7$ \\
8 & 3 & 12.7 & 52.7 & 122.4 & 8.8 & $-45.3$ \\
All & 1 & 22.7 & 49.3 & 117.6 & 24.8 & $-66.4$ \\
All & 2 & 17.1 & 48.2 & 121.1 & 10.4 & $-60.1$ \\
All & 3 & 12.9 & 47.7 & 122.4 & 8.5 & $-54.5$ \\
\bottomhline
\end{tabular}
\end{table}

\begin{table}[!htbp]
\centering
\caption{Leave-one-out test of the coastal-ring interpolation (Helene). Top: each of the four
Pinellas gauges. Bottom: summary of the 24 Florida gauges. The peak error is the reconstructed
minus the observed peak, relative to the observed one. The second column gives the distance to the
closest of the other gauges, and $r$ is the correlation coefficient.}
\label{tab:loo}
\begin{tabular}{l r r r r}
\tophline
Withheld gauge & Nearest (\unit{km}) & RMSE (\unit{cm}) & Peak error (\unit{\%}) & $r$ \\
\middlehline
\multicolumn{5}{l}{\textit{Pinellas ring (four gauges, 120\,\unit{h} record)}} \\
Clearwater (open Gulf) & 30.6 & 22.5 & $-5.7$ & 0.888 \\
Old Port Tampa (bay)   & 13.0 & 9.2  & $-9.2$ & 0.988 \\
Port Manatee (bay)     & 15.1 & 9.7  & $+7.7$ & 0.993 \\
St.\ Petersburg (bay)  & 13.0 & 4.5  & $-0.4$ & 0.998 \\
Median                 &          & 9.4  & 6.7 (absolute) & 0.990 \\[1.5mm]
\multicolumn{5}{l}{\textit{Florida ring (24 gauges, 168\,\unit{h} record)}} \\
Best (St.\ Petersburg) & 13.0 & 3.8 & $+1.1$ & 0.999 \\
Worst RMSE (Kings Bay) & 12.1 & 121.7 & $-54.5$ & 0.998 \\
Worst at landfall (Cedar Key)   & 129.7 & 24.4 & $-32.3$ & 0.955 \\
Median (24 gauges)     & 26.2 & 14.0 & 9.6 (absolute) & 0.941 \\
\bottomhline
\end{tabular}
\end{table}

\subsection{Higher-order reconstruction check}
\label{app:highorder}
We check the optional higher-order schemes, which no simulation in this paper uses, on a smooth periodic one-dimensional problem included in the repository. The
test starts from $h=1+0.05\sin 2\pi x$, set as exact cell averages, and $u=0.25$ over a
flat bed, and runs HLLC with the third-order strong-stability-preserving Runge--Kutta method
\citep{gottlieb2001ssp} to $t=0.05$. We measure the $L_1$ error
of $h$ against a run with $N=4{,}096$ cells, with $\Delta t\propto\Delta x$ for the first- and
second-order schemes and $\Delta t\propto\Delta x^{5/3}$ for the fifth-order schemes, so that the
error of the time stepping stays small. The measured orders are 1.11 for the first-order scheme, 1.99 for the second-order monotonic
upstream-centered scheme for conservation laws (MUSCL), and, at fifth order, 5.00 for the linear and 5.10
for the weighted essentially non-oscillatory (WENO) reconstruction.

\section{Preprocessing, memory, and scaling details}
\label{app:implementation}

This appendix gives the cost of preparing the terrain and the mesh, describes
the rainfall table in CPU memory, and adds further scaling runs.

\subsection{Cost of preparing the terrain and the mesh}
\label{app:workflow}

Table~\ref{tab:workflow} lists the cost of preparing the mesh files, which serve every run on the same domain: about 4\,\unit{h} in total for CONUS and
97\,\unit{s} for Pinellas. For
CONUS, the last step on the terrain fills closed pits that are smaller than 1\,\unit{km^2} and at least 4\,\unit{m} deep (10.6~million cells). It fills them to the level at which they overflow or reach that
area; larger basins stay as they are.

\begin{table}[!htbp]
\centering
\caption{Measured cost of preparing the terrain and the mesh, without downloading and merging the
raw data. The stages run one after the other, so their times add up approximately. CPU memory is the
largest amount in use, where we measured it. The last row is for the start of a run; for the two
large runs, it includes reading the mesh files from the file system.}
\label{tab:workflow}
\setlength{\tabcolsep}{3.5pt}
\begin{tabular}{@{}>{\raggedright\arraybackslash}p{0.25\linewidth}
  >{\raggedright\arraybackslash}p{0.215\linewidth} >{\raggedright\arraybackslash}p{0.235\linewidth}
  >{\raggedright\arraybackslash}p{0.225\linewidth}@{}}
\tophline
Stage & Pinellas 3\,\unit{m} & Florida 10\,\unit{m} & CONUS 30\,\unit{m} \\
\middlehline
Cells in the rectangle; active cells & 214.4~million; 125.6~million & 5.77~billion; 1.78~billion & 15.00~billion; 8.88~billion \\
Breaching and filling of the DEM & none & 39\,\unit{min}; about 250\,\unit{GB} of CPU memory & 2.05\,\unit{h} (in strips) \\
Filling of closed pits & none & none & 3\,\unit{min} (44 CPU processes) \\
Active set and coastal ring & included below & not timed separately & 1.5\,\unit{h} \\
Nearshore bed & none & included below & 12\,\unit{min} (GPU); 82\,\unit{GB} file \\
Building and writing the mesh files & 97\,\unit{s}; 34\,\unit{GiB} of CPU memory & 54--58\,\unit{min}, mostly writing & about 15\,\unit{min} (eight processes, two H100 GPUs) \\
Size of the mesh files & 6.8\,\unit{GB} (rectangle); 4.1\,\unit{GB} (active set) & 62\,\unit{GB} & 550\,\unit{GB} (eight sets of 69\,\unit{GB}) \\
Loading the mesh files & 2--4\,\unit{s} (one GPU) & 18\,\unit{s} & 66\,\unit{s} \\
\bottomhline
\end{tabular}
\end{table}

\subsection{Rainfall table in CPU memory}
\label{app:rainwindow}

The rainfall table stays in CPU memory, and each GPU holds two of its time
slices: the current one and the next, which is loaded ahead of time. The two slices take
0.004\,\unit{GB} per GPU on Florida and 0.117\,\unit{GB} on CONUS, where the full table
would take 0.30\,\unit{GB} and 8.52\,\unit{GB} on every GPU. In the CONUS
run, a new slice is needed about once every 2,700 steps, which adds 0.003\,\unit{ms} per
step. The rain applied is exactly the same as with the full table on the GPU; we checked this on the
Pinellas 3\,\unit{m} benchmark with one, two, and four GPUs, on Florida with four, and on CONUS with eight.

\subsection{Further scaling runs}
\label{app:scaling}

\begin{figure}[!htbp]
  \centering
  \includegraphics[width=\linewidth]{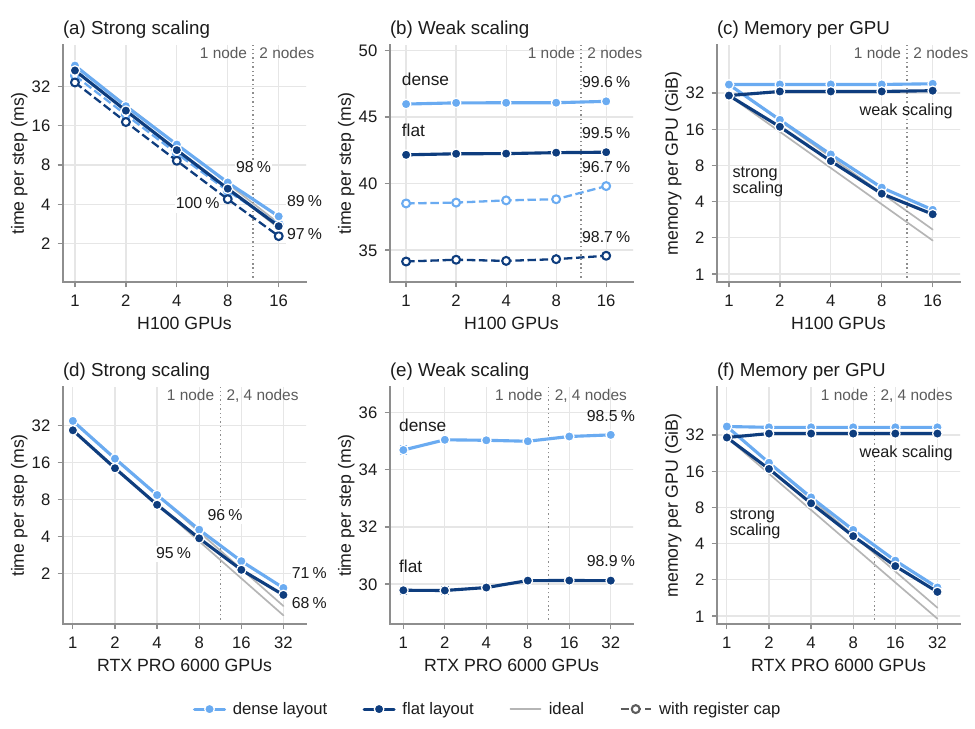}
  \caption{Scaling of the dense and flat layouts on the everywhere-wet synthetic domain, with a new
  common time step at every step. (a--c)~H100 GPUs, without the register cap as in
  Fig.~\ref{fig:scaling} and with it.
  (d--f)~RTX~PRO~6000 GPUs, eight per node, without the cap. Weak scaling keeps
  640~million cells per GPU and reaches 20.48~billion cells. The ideal lines in (a) and
  (d) are those of strong scaling. (c) and (f) show the memory per GPU, with ideal lines that fall as
  $1/N$. Points are means of three timed intervals, or of six where we ran a point
  twice; error bars show their standard deviation.}
  \label{fig:scaling-full}
\end{figure}

Figure~\ref{fig:scaling-full} extends the measurements of Sect.~\ref{sec:scaling} in two ways: it
adds runs with the register cap on H100 GPUs, and it repeats the
runs without the cap on up to 32 RTX~PRO~6000 GPUs. Apart from the register cap and the halo exchange of the dense layout, the H100
runs use the settings of Table~\ref{tab:settings}. In all runs, every step uses a new common time step, as in the applications.

\emph{Register cap on H100 GPUs.} With the cap, the GPU runs 75\,\% instead of 50\,\% of its possible
threads at once. A step is then 16--19\,\% shorter with the flat layout and 13--16\,\% shorter with
the dense layout, and the results are the same. The faster step scales slightly less well, mainly at
16 GPUs. There, weak-scaling efficiency is 99.5\,\% (flat) and 99.6\,\% (dense) without the
cap and 98.7\,\% and 96.7\,\% with it; strong-scaling efficiency falls from 96.8\,\% and 88.8\,\% to
93.3\,\% and 85.8\,\%.

We left one node out of the runs with the cap. Under this load, one of its GPUs heats up to 86\,\unit{^\circ C}
and lowers its clock rate, and all others wait for it. The one-, two-, and four-GPU points without the cap were measured on it; on
eight GPUs, its step times without the cap agree with those of another node within 0.1\,\%.

\emph{RTX~PRO~6000 GPUs.} These runs pass the halos through CPU memory. On 32 GPUs of four nodes, weak-scaling efficiency is 98.9\,\%
(flat) and 98.5\,\% (dense). Strong-scaling efficiency is 95\,\% (flat) and 96\,\% (dense) on the eight
GPUs of one node. On 32 GPUs, where each holds only 20~million cells and a step takes
1.3--1.5\,\unit{ms}, it is 68\,\% and 71\,\%. At equal work per GPU, the flat layout is
17\,\% faster than the dense layout.

\emph{MI250X GPUs.} We ran the series of Fig.~\ref{fig:scaling}c on Frontier, whose nodes have
four MI250X GPUs with two graphics compute dies (GCDs) each; every GCD has 64\,\unit{GB} of memory. Every GCD
computes a strip of $31{,}250\times32{,}000$ cells and passes its halos through CPU memory. Each
point is one timed interval of 492 steps, about 78\,\unit{s}, read to 0.1\,\unit{s}. A step
takes 157.1\,\unit{ms} on one GCD, 158.7\,\unit{ms} on one node, and
161.8\,\unit{ms} on 128 nodes, which is 6.3 trillion cell updates per second.

\section{Cross-code benchmark details}
\label{app:benchmarkdetails}

This appendix gives the boundary conditions, all measurements, the repeated runs, and further
results of the rain-driven case behind Sect.~\ref{sec:benchmark}. Section~\ref{sec:benchsetup} defines
the measures of time and accuracy.

\subsection{Boundary conditions of the two cases}
\label{app:bcimpl}

Table~\ref{tab:bcimpl} lists the outer boundary each code uses in the two cases. In the hybrid condition of flat-active, 74,810 of the 104,860
ghost cells that border the active set hold the still-water level. The other 30,050 have a
zero gradient: about half lie on the edge of the rectangle, and nearly all the rest are
open water whose bed is stored at 0\,\unit{m} or slightly above.

\begin{table}[!htbp]
\centering
\caption{Outer boundary of each code in the two Pinellas cases. These are the closest conditions
that the codes offer, not one shared condition, so comparisons of depth fields leave
out a 60-cell margin. The masked configurations also need a condition at the edge of the
active set. GeoSWE flat-active uses the hybrid condition. SynxFlow masked
prescribes the depth along the water part of this edge, in 151 segments that hold $h=\eta-\overline{b}$ with
the mean bed $\overline{b}$ of the segment and zero momentum, and has rigid walls along the land part. In
both codes, a plain open edge became unstable under the raised still water.}
\label{tab:bcimpl}
\setlength{\tabcolsep}{5pt}
\begin{tabular}{@{}l >{\raggedright\arraybackslash}p{0.37\linewidth} >{\raggedright\arraybackslash}p{0.37\linewidth}@{}}
\tophline
Code & Standing tide (10 times the rain of Helene) & Rain-driven (10 times the rain of Milton) \\
\middlehline
GeoSWE dense      & zero gradient & zero gradient \\
GeoSWE flat-full  & zero gradient (ghost cells) & zero gradient (ghost cells) \\
GeoSWE flat-active & hybrid condition (see above) & hybrid condition, with the water at 0\,\unit{m} \\
TRITON            & its own open boundary & its own open boundary \\
SynxFlow          & full: open edge; masked: prescribed depth (see above) & open edge (zero gradient) \\
SERGHEI           & transmissive edge & transmissive edge \\
\bottomhline
\end{tabular}
\end{table}

\subsection{Start-up cost}
\label{app:startup}

The step times leave out the start-up. On one GPU, GeoSWE loads its
prepared mesh files in 2 to
4\,\unit{s}. TRITON starts in 21\,\unit{s} and SERGHEI in 158\,\unit{s}, and
SynxFlow in 13 (masked) to 20 (full) minutes, of which it spends 9 and 16 minutes reading its ten input fields
(Fig.~\ref{fig:bench3m}d). It reads them from binary files, an option that we added to shorten this step
(Appendix~\ref{app:repro}). These times leave out work done once per grid: GeoSWE's
construction of the mesh, 97\,\unit{s}, and TRITON's preparation of
its grid.

\subsection{All measurements of the standing-tide case}
\label{app:master}

Table~\ref{tab:master} lists the measurements behind Sect.~\ref{sec:bench-results}. In the GeoSWE and
SERGHEI rows, the time per step and the stepping time are means of three runs, the start-up time is the median, and GeoSWE's totals include the
mean time of the final output. The TRITON and SynxFlow rows are single runs.
Start-up and output go through a shared file system, which makes the totals vary by a few percent.

We compare wall times because the codes time their GPU work differently. Where a code also reports its own GPU or
compute time, the wall time is at most 14\,\% longer, less than the differences in step time between the codes.

We read GeoSWE's GPU memory from the driver after the time stepping (for dense, also every
500 steps). For TRITON and SERGHEI we read it every 2\,\unit{s} in separate runs with the same
settings, and for SynxFlow about 10 times a second, less the amount in use before the run.
TRITON's CPU memory comes from the same separate runs, SERGHEI's from its timed runs.

\begin{table}[!htbp]
\centering
\caption{All measurements of the 1\,\unit{h} Pinellas 3\,\unit{m} standing-tide case on one node with four
NVIDIA H100 GPUs. The time per step is wall time and includes communication and waiting.
The stepping time is this time multiplied by the number of steps, and the total time is start-up,
stepping, and final output, except that TRITON's total is the one it reports and SERGHEI
writes its output between steps. GPU memory is the largest
reading on one GPU, and CPU memory the peak of one process. Bytes per cell refer to the
214.4~million cells of the grid, or to the 125.6~million active cells for the
masked configurations.}
\label{tab:master}
\setlength{\tabcolsep}{4pt}
\begin{tabular}{l c r r r r r r r r}
\tophline
Configuration & GPUs & Steps & \multicolumn{4}{c}{Wall time} & \multicolumn{3}{c}{Memory} \\
 & & & step & stepping & start-up & total & GPU & CPU & per cell \\
 & & & (\unit{ms}) & (\unit{s}) & (\unit{s}) & (\unit{s}) & (\unit{MiB}) & (\unit{MiB}) & (\unit{B}) \\
\middlehline
GeoSWE dense        & 1 & 16,051 & 17.61 & 282.7 & 5.3 & 293 & 14,701 & 7,031 & 72 \\
GeoSWE dense        & 2 & 16,051 & 9.22 & 148.0 & 4.5 & 156 & 7,695 & 4,656 & 75 \\
GeoSWE dense        & 4 & 16,051 & 4.99 & 80.0 & 4.1 & 86 & 4,161 & 3,467 & 81 \\
GeoSWE flat-full     & 1 & 16,051 & 11.73 & 188.2 & 3.6 & 219 & 10,793 & 11,374 & 53 \\
GeoSWE flat-full     & 2 & 16,051 & 6.21 & 99.7 & 1.9 & 132 & 6,153 & 9,282 & 60 \\
GeoSWE flat-full     & 4 & 16,051 & 3.25 & 52.1 & 0.9 & 72 & 3,387 & 7,031 & 66 \\
GeoSWE flat-active   & 1 & 16,051 & 7.60 & 122.1 & 2.1 & 142 & 6,807 & 8,371 & 57 \\
GeoSWE flat-active   & 2 & 16,051 & 4.07 & 65.3 & 1.1 & 92 & 4,121 & 7,876 & 69 \\
GeoSWE flat-active   & 4 & 16,051 & 2.25 & 36.1 & 0.6 & 51 & 2,379 & 6,492 & 79 \\
TRITON               & 1 & 14,318 & 30.76 & 440.4 & 21.3 & 483 & 12,833 & 16,499 & 63 \\
TRITON               & 2 & 14,318 & 15.36 & 219.9 & 16.9 & 244 & 6,685  & 9,955 & 65 \\
TRITON               & 4 & 14,318 & 7.95  & 113.9 & 10.4 & 128 & 3,625  & 6,682 & 71 \\
SERGHEI$^{\mathrm{a}}$ & 1 & 16,219 & 35.60 & 577.4 & 158 & 735 & 18,839 & 1,902 & 92 \\
SERGHEI$^{\mathrm{a}}$ & 2 & 16,219 & 20.67 & 335.3 & 157 & 492 & 10,903 & 2,376 & 107 \\
SERGHEI$^{\mathrm{a}}$ & 4 & 16,219 & 10.81 & 175.4 & 158 & 333 & 7,515  & 2,616 & 147 \\
SynxFlow full        & 1 & 33,945 & 126.81 & 4,304.6 & 1,204.2 & 5,574 & 30,807 & 90,914 & 151 \\
SynxFlow full        & 2 & 33,896 & 71.55  & 2,425.2 & 654.2  & 3,113 & 16,525 & 92,656 & 162 \\
SynxFlow full        & 4 & 33,895 & 38.94  & 1,320.0 & 325.5  & 1,647 & 9,107  & 92,884 & 178 \\
SynxFlow masked      & 1 & 15,370 & 79.42 & 1,220.6 & 784.7 & 2,067 & 18,307 & 53,528 & 153 \\
SynxFlow masked      & 2 & 15,371 & 51.71 & 794.9  & 417.6 & 1,213 & 9,905  & 55,076 & 165 \\
SynxFlow masked      & 4 & 15,370 & 29.81 & 458.1  & 222.3 & 701  & 5,223  & 55,287 & 174 \\
\bottomhline
\end{tabular}
\belowtable{$^{\mathrm{a}}$ SERGHEI times only its start-up separately, so its stepping time is the elapsed time less the
start-up.}
\end{table}

\subsection{Repeated runs}
\label{app:repeat}

The values below, which support Fig.~\ref{fig:bench3m}a, are the
mean and the sample standard deviation of three runs, in ms of wall time per step. For
TRITON and SynxFlow, these are the run of Table~\ref{tab:master} and two repeats with the same
commands on a node of the same type. Every run took the number of steps in
Table~\ref{tab:master}, so the spread comes from the timing alone.

\begin{center}
\begin{tabular}{@{}lccc@{}}
\tophline
Configuration & 1 GPU & 2 GPUs & 4 GPUs \\
\middlehline
GeoSWE dense       & $17.61\pm0.00$ & $9.22\pm0.00$ & $4.99\pm0.02$ \\
GeoSWE flat-full   & $11.73\pm0.01$ & $6.21\pm0.02$ & $3.25\pm0.00$ \\
GeoSWE flat-active & $7.60\pm0.02$ & $4.07\pm0.02$  & $2.25\pm0.02$ \\
TRITON             & $29.6\pm1.0$   & $15.33\pm0.03$ & $7.93\pm0.02$ \\
SERGHEI            & $35.60\pm0.01$ & $20.67\pm0.03$ & $10.81\pm0.00$ \\
SynxFlow full      & $126.85\pm0.04$ & $72.6\pm1.0$  & $39.5\pm0.5$ \\
SynxFlow masked    & $79.5\pm0.1$   & $52.7\pm0.8$   & $28.7\pm0.9$ \\
\bottomhline
\end{tabular}
\end{center}

\noindent The largest spreads are those of TRITON on one GPU, where one run is 6\,\% longer than the
other two, and of masked SynxFlow on several GPUs. Further runs of TRITON and masked SynxFlow
on a second H100 node, which are not in the means, agree with the first node within
1\,\% and 2\,\%. The flat means of GeoSWE combine runs on two nodes, which agree within 1.7\,\%.
No repeat changes the order of the codes.

\subsection{What each change contributes to the speedup}
\label{app:ablation}

Table~\ref{tab:ablation} separates the effects of changing the storage layout, combining
kernel stages, and restricting the domain. Reading down the last timing column gives the
comparison of optimized implementations in Sect.~\ref{sec:bench-results}: the step time
falls from 17.61 to 11.73\,\unit{ms} on the same cells and to 7.60\,\unit{ms} on the
smaller domain. With a separate kernel for each stage, the corresponding speedups are
1.30 and 1.72. The effect of restricting the domain thus depends on how the step is
implemented.

\begin{table}[!htbp]
\centering
\caption{Time per step on one GPU in the standing-tide case (ms, means of three runs), with the
stages of a step in separate kernels, in three kernels, and combined. The last column gives the
factors: layout (dense against flat-full, separate kernels), kernels (separate against combined), and
domain (flat-full against flat-active, combined).}
\label{tab:ablation}
\begin{tabular}{l r r r l}
\tophline
Configuration & Separate & Three & Combined & Factors \\
\middlehline
GeoSWE dense      & 29.24 & 22.71 & 17.61 & kernels 1.66 \\
GeoSWE flat-full  & 22.54 & 19.31 & 11.73 & layout 1.30, kernels 1.92 \\
GeoSWE flat-active & 13.11 & 11.22 & 7.60 & kernels 1.72, domain 1.54 \\
\multicolumn{5}{l}{Dense, separate, against flat-active, combined: $3.85=1.30\times1.92\times1.54$} \\
\bottomhline
\end{tabular}
\end{table}

\subsection{Rain-driven case: water volumes and TRITON in single precision}
\label{app:triton}
The water that the active set gains in the rain-driven case depends on the condition at
its edge (Table~\ref{tab:ringvol}). In the full-domain runs, it gains $361\times10^{6}\,\unit{m^3}$ of water during the
hour. A masked run gains more when its edge holds the runoff back (zero gradient)
and less when its edge drains it (dry ghost cells). Ghost cells at sea level come closer, and so does
a wider active set, because its edge lies farther from the runoff. Letting the
water leave with the velocity of the interior makes the masked run lose slightly more, so the zero
velocity at the edge is not the cause of the difference.

\begin{table}[!htbp]
\centering
\caption{Rain-driven case: water gained by the active set during the hour for each condition at its
edge, against $361\times10^{6}\,\unit{m^3}$ in the full-domain runs. All rows
count the same cells. The ghost cells are those of the two-cell halo at the edge of the active set, not the coastal ring of
Fig.~\ref{fig:ring-idw}.}
\label{tab:ringvol}
\begin{tabular}{l c l}
\tophline
Condition at the edge & Water gained ($10^{6}\,\unit{m^3}$) & Remark \\
\middlehline
Zero gradient, SynxFlow & 385 & nearshore water 0.1\,\unit{m} deeper, 9\,\unit{km^2} more wet land \\
Zero gradient, GeoSWE   & 385 & within 0.1\,\% of SynxFlow \\
Dry ghost cells, GeoSWE          & 317 & drains; 72\,\% of the 322\,\unit{km} edge is under water \\
Ghost cells at sea level, GeoSWE  & 343 & drains less \\
Hybrid condition, GeoSWE    & 345 & used for the flat-active results \\
The same, 250\,\unit{m} wider & 350 & the wider active sets of Table~\ref{tab:maskbias} \\
The same, 1\,\unit{km} wider & 359 & as above \\
\bottomhline
\end{tabular}
\end{table}

\begin{table}[!htbp]
\centering
\caption{Rain-driven case: water found in the output files, against the
$393.4\times10^{6}\,\unit{m^3}$ of rain supplied to every code. The volumes come from the saved fields, not
from the state inside the solvers. TRITON's rows use its map of the maximum depth, because its
single-precision run has no valid final field; they are neither its final volume nor a bound on it.}
\label{tab:massbal}
\begin{tabular}{l l r r}
\tophline
Code & Computed from & Water ($10^{6}\,\unit{m^3}$) & Share of the rain (\unit{\%}) \\
\middlehline
GeoSWE dense  & gain in stored water & 392.6 & 99.8 \\
SynxFlow full & gain in stored water & 392.5 & 99.8 \\
SERGHEI, floor 5\,\unit{mm} & gain in stored water & 393.9 & 100.1 \\
TRITON, floor 1\,\unit{mm}  & map of maximum depth & about 330 & about 84 \\
TRITON, floor 10\,\unit{mm} & map of maximum depth & about 345 & about 88 \\
\bottomhline
\end{tabular}
\end{table}

The final fields of GeoSWE, SynxFlow, and SERGHEI hold 99.8 to 100.1\,\% of
the rain supplied (Table~\ref{tab:massbal}). TRITON's single-precision run has no valid final field, so
its rows use the map of the maximum depth, which holds 84\,\% of the rain, or 88\,\% with a depth floor of 10
instead of 1\,\unit{mm}. These values do not measure TRITON's accuracy or its conservation of mass.

Table~\ref{tab:nanloss} follows this run through the hour. Until $t=1{,}500\,\unit{s}$, the stored volume grows by the
rain supplied. From $t\approx1{,}800\,\unit{s}$ on, invalid values (NaN) spread to 45\,\% of the rectangle, and the
volume of the valid cells falls to $154\times10^{6}\,\unit{m^3}$, against the expected
$575\times10^{6}\,\unit{m^3}$, the initial sea plus the rain. The run still ends normally.

\begin{table}[!htbp]
\centering
\caption{TRITON in single precision on the rain-driven case, on one GPU: share of the
214.4~million cells that are NaN, share that hold water, and volume of the valid
cells. The expected final volume is $575\times10^{6}\,\unit{m^3}$.}
\label{tab:nanloss}
\begin{tabular}{r r r r}
\tophline
$t$ (\unit{s}) & NaN (\unit{\%}) & With water (\unit{\%}) & Volume of valid cells ($10^{6}\,\unit{m^3}$) \\
\middlehline
 300 &  0.09 & 66.7 & 214 \\
 900 &  0.09 & 67.1 & 280 \\
1,500 &  0.09 & 67.7 & 345 \\
1,800 &  0.82 & 67.3 & 369 \\
2,100 &  4.10 & 64.3 & 369 \\
2,400 &  9.39 & 59.3 & 361 \\
3,000 & 27.23 & 41.9 & 289 \\
3,600 & 45.01 & 24.4 & 154 \\
\bottomhline
\end{tabular}
\end{table}

In our runs, the failure occurs only in single precision. In double precision, its default, TRITON completes the
hour from the same input with no NaN in any
of twelve saved fields, and its stored volume rises to the expected $575\times10^{6}\,\unit{m^3}$. In single
precision, it completes the standing-tide case with no NaN in its final field. In the rain-driven case, NaN values also
spread on two and four GPUs, with half the CFL number, and, later and on fewer cells, without the multiplication
of the rain by 10.

\subsection{Boundary errors in the SynxFlow runs}
\label{app:synxflow}

Two local errors occur in the SynxFlow runs. In the standing-tide case, water enters through the zero-gradient edge
near the southeast corner of the rectangle, and about
0.5 million cells fill to a level near 8.7\,\unit{m}. TRITON and SERGHEI remain
at the still-water level there. These cells lie outside the active set, so they enter none of the
reported scores. In the masked rain-driven case, the solver for one GPU (\texttt{run}) develops a false
peak of 18.3\,\unit{m} over about $0.7\,\unit{km^2}$ at the eastern edge of the active set. The
multi-GPU solver (\texttt{run\_mgpus}) on two GPUs is stable with the same input, with no depth above
9.17\,\unit{m}, so we use it for the masked results.

\subsection{SERGHEI's depth floor and time step}
\label{app:serghei-floor}

SERGHEI uses a depth floor of 5\,\unit{mm} in the benchmark because, at $\mathrm{CFL}=0.5$, its time
step collapses with the smaller floors we tested. In the
rain-driven case, with rain over the full rectangle, this happens at $t\approx166\,\unit{s}$ with a floor of
$10^{-6}\,\unit{m}$ and at $t\approx1{,}392\,\unit{s}$ with 1\,\unit{mm}; in the standing-tide case, it happens
at $t\approx1{,}066\,\unit{s}$ with 1\,\unit{mm}. Floors of 5 and 10\,\unit{mm} complete both cases. With
5\,\unit{mm}, the standing-tide case takes 16,219 steps, and the rain-driven case, with rain on the active set only as in
Sect.~\ref{sec:milton}, 43,169 steps.

The collapse does not come only from single precision or from our changes: the original code in
double precision (commit \texttt{39a10f2}) also collapses in the rain-driven case with a floor of $10^{-6}\,\unit{m}$. At
1\,\unit{mm}, small differences decide the outcome. The standing-tide case completes with this floor at
$\mathrm{CFL}=0.25$, in 50,721 steps, and it also did at $\mathrm{CFL}=0.5$ with a slightly different version of the
rainfall file.

The floor changes the solution very little. We compare the maximum depth of the standing-tide case with
the dense GeoSWE field at a threshold of 0.1\,\unit{m}, over the full rectangle less the margin. At
$\mathrm{CFL}=0.5$, floors of 5 and 10\,\unit{mm} both give a CSI of 0.997 and an RMSE of 1.3\,\unit{cm}. At
$\mathrm{CFL}=0.25$, floors of 1 and 5\,\unit{mm} both give 0.992 and 1.8\,\unit{cm}.

\section{Memory projections for the comparison codes}
\label{app:scalelimits}

\subsection{Memory per cell}
\label{app:memrates}

The projections of Fig.~\ref{fig:memfit} rest on a rate per cell and a fixed
amount per GPU. For each code we fit a straight line, $M_N=a\,C/N+b$, to the
benchmark runs on $N=1$, 2, and 4 GPUs, where $M_N$ is the memory per GPU and $C$ the number of
stored cells. The slope $a$ is the memory that each further cell needs, and $b$ is the fixed amount.
The largest deviation from a line is 0.26\,\unit{GB}, for SERGHEI.

\begin{center}
\begin{tabular}{@{}lccc@{}}
\tophline
Code & Rate $a$ (\unit{B} per cell) & Fixed amount $b$ (\unit{GB} per GPU) & Memory over cells (\unit{B}), $N=1$ to 4 \\
\middlehline
TRITON            & 60  & 0.6 & 63 to 71 \\
SynxFlow (masked) & 145 & 1.1 & 153 to 174 \\
SERGHEI           & 74  & 3.7 & 92 to 147 \\
GeoSWE flat-active& 49  & 1.1 & 57 to 79 \\
\bottomhline
\end{tabular}
\end{center}

\noindent The projections use the unrounded coefficients. The bytes per cell in
Table~\ref{tab:master} include the fixed amount and so rise with the number of GPUs; for billions of
cells they would overstate every projection, most for SERGHEI. Both GeoSWE measurements in
Fig.~\ref{fig:memfit} keep the rainfall table in CPU memory.
On the GPU, the CONUS table alone would add 8.5\,\unit{GB} to every GPU, and the
fit would then be about 14\,\% too low.

\subsection{Projections for each code}
\label{app:capacity}

The projections follow for each code, with the rates above. We compare them with the memory of the H100 of the benchmark
(85.5\,\unit{GB}) and of the RTX~PRO~6000 of our Florida and CONUS runs
(102.6\,\unit{GB}).

\begin{itemize}
\item \textbf{TRITON} stores the size of each array, in bytes, as a signed 32-bit integer. In single
      precision, this allows 537~million ($2^{29}$) cells per GPU. In our test on one GPU, a run with 536~million
      cells completed, and one with 538~million stopped when it reserved its memory. The rectangle of Florida has 1.44~billion
      cells per GPU on four GPUs, and that of CONUS 1.88~billion on eight, so both need more GPUs.
      The projected memory for Florida is about 349\,\unit{GB}, or 87\,\unit{GB} per GPU on four: about
      2\,\% more than an H100 holds and 85\,\% of an RTX~PRO~6000. CONUS would need about
      906\,\unit{GB}, or 113\,\unit{GB} per GPU on eight, more than either GPU holds.
      On supercomputers, TRITON has run 3.3 and 33 billion cells over the Missouri River
      Basin at 30 and 10\,\unit{m} \citep{kao2023scaling}.
\item \textbf{SynxFlow} stores only the cells with data, so for Florida we count the
      1.78~billion active cells: about 262\,\unit{GB}, or
      66\,\unit{GB} per GPU on four GPUs, 77\,\% of the memory of an H100. At the rates measured on the benchmark, it
      would also need about 0.8\,\unit{TB} of CPU memory and about 1\,\unit{h} for every start.
      It numbers the cells of each GPU with 29 bits, which allows 537~million cells per GPU. Florida has
      444~million on four GPUs, so it is probably possible for SynxFlow, but not shown. CONUS is not possible on
      eight GPUs: its active cells are 1.11~billion per GPU, and it would need about
      1.30\,\unit{TB} of GPU memory, or 162\,\unit{GB} per GPU.
\item \textbf{SERGHEI} stores the full rectangle. Florida would need about 444\,\unit{GB}, or 111\,\unit{GB} per GPU on four
      GPUs, and CONUS about 1.15\,\unit{TB}, or 143\,\unit{GB} per GPU on eight, more than either GPU holds.
      SERGHEI can use more GPUs on several nodes, but we did not test whether it handles domains of this size.
\item \textbf{GeoSWE} is the only code for which we can check the projections at this scale.
      The fit predicts a total GPU memory of 91\,\unit{GB} for Florida and 441\,\unit{GB} for CONUS. The runs took 90 and
      442\,\unit{GB}, the sum over all GPUs recorded by the job scheduler. The projections for the other
      codes use the same method but have no such check, so they are estimates, not bounds.
\end{itemize}

\section{Features, versions, and settings of the compared codes}
\label{app:comparators}

This appendix compares the features of the four codes and lists the versions, software, and settings
behind our results.

\subsection{Features}
\label{app:functionality}

Table~\ref{tab:functionality} compares the features of the four codes; Table~\ref{tab:bcimpl} lists the boundary conditions we ran.

\begin{table}[!htbp]
\centering
\caption{Features of the four codes in the versions we ran, from their documentation, source code,
and input files. The entries describe what each code did in this benchmark or documents publicly,
not what its developers could add. A dash means that we found no such feature.}
\label{tab:functionality}
\setlength{\tabcolsep}{3pt}
\begin{tabular}{@{}>{\raggedright\arraybackslash}p{0.135\linewidth}
                >{\raggedright\arraybackslash}p{0.215\linewidth}
                >{\raggedright\arraybackslash}p{0.195\linewidth}
                >{\raggedright\arraybackslash}p{0.200\linewidth}
                >{\raggedright\arraybackslash}p{0.195\linewidth}@{}}
\tophline
Feature & GeoSWE & TRITON & SERGHEI & SynxFlow \\
\middlehline
Numerical scheme &
well-balanced SRM--HLLC finite volumes; first-order forward Euler; point-implicit Manning friction &
first-order augmented-Roe finite volumes; local implicit friction &
first-order augmented-Roe finite volumes with entropy fix; forward Euler &
Godunov-type HLLC finite volumes, from HiPIMS; explicit \\
Grid and storage &
full rectangle or compressed active-cell mesh &
full rectangle &
full rectangle &
raster cells stored as a general mesh, without the cells that have no data \\
Precision &
single or double, chosen at run time &
single or double, chosen when compiling; double by default &
double by default; single required changes to the source code &
single only \\
Parallel runs &
several GPUs and nodes with MPI; computes during the halo transfer &
several GPUs and nodes with MPI; Kokkos (CUDA, HIP, SYCL, OpenMP) &
several GPUs and nodes with MPI; Kokkos (CUDA, HIP, SYCL) &
several GPUs of one node \\
Rainfall &
grids that vary in time &
precomputed runoff maps; streamflow hydrographs &
grids that vary in time; zones; NetCDF &
map of zones with a rate curve for each \\
Infiltration and drainage &
Green--Ampt or constant rate; storage below the grid scale; drains &
-- (takes runoff as input) &
Horton; groundwater in other parts of the platform &
Green--Ampt; sewer sink \\
Momentum when rain or losses change the depth &
losses keep the velocity; rain adds water without momentum &
only the depth changes; no momentum below the depth floor &
only the depth changes; no momentum below a small depth &
losses keep the velocity; rain adds water without momentum \\
\bottomhline
\end{tabular}
\end{table}

\begin{table}[!htbp]
\ContinuedFloat
\centering
\caption{Continued: boundaries, other physics, running, and interface.}
\setlength{\tabcolsep}{3pt}
\begin{tabular}{@{}>{\raggedright\arraybackslash}p{0.135\linewidth}
                >{\raggedright\arraybackslash}p{0.215\linewidth}
                >{\raggedright\arraybackslash}p{0.195\linewidth}
                >{\raggedright\arraybackslash}p{0.200\linewidth}
                >{\raggedright\arraybackslash}p{0.195\linewidth}@{}}
\tophline
Feature & GeoSWE & TRITON & SERGHEI & SynxFlow \\
\middlehline
Boundary conditions &
gauge-driven coastal ring; discharge inlet; wall, zero gradient, outflow only; sponge &
level series, normal slope, Froude number, or free outflow along lines; discharge at points &
series along the edge or an outline; reflective or transmissive edge &
depth or momentum series on parts of the edge \\
Other physics &
-- (flood only) &
-- (flood only) &
sediment and scalar transport &
landslide runout; debris flow \\
Resuming a run &
from a checkpoint, with the same result as an uninterrupted run &
from a saved state &
-- &
from a saved state \\
Output &
depth fields (GeoTIFF) and series; gauges and cross-sections &
depth and maximum-depth fields; observation points &
fields (NetCDF or VTK); gauges and lines &
fields; gauges; saved states \\
Start-up from prepared input, Pinellas 3\,\unit{m}, one to four GPUs (Table~\ref{tab:master}) &
0.6--3.6\,\unit{s} (flat layout, prepared mesh files) &
10--21\,\unit{s} (binary files) &
157--158\,\unit{s} (every process reads text files) &
222--1,204\,\unit{s} (binary files, added by us; builds its mesh) \\
Interface &
Python library &
C++ program with a text configuration file &
C++ program with text input files &
Python library \\
\bottomhline
\end{tabular}
\end{table}

\subsection{Versions, software, and settings}
\label{app:repro}

Table~\ref{tab:repro} lists the versions of the four codes. Their input files all come from the
same bed, Manning, initial-condition, and rainfall fields. The records archive (Code and data
availability) holds the prepared inputs, the conversion scripts, the commands, the logs, and the
scripts that compute the scores. The shared bed also
carries manual edits: 2,645 cells of the northeastern block (Sect.~\ref{sec:benchsetup}) lie where
its 10\,\unit{m} source had been edited around five canal gauges.

The four codes share one roughness field, with one Manning value for each NLCD 2021 class: open water
0.025; developed land 0.060 (open space), 0.100 (low intensity), 0.120 (medium), and 0.150 (high); barren
land 0.022; deciduous, evergreen, and mixed forest 0.120, 0.140, and 0.130; shrub 0.080; grassland and
cultivated crops 0.040; pasture 0.035; woody and emergent wetlands 0.110 and 0.080; and the
default of 0.035 where NLCD has no data (4.3\,\% of the rectangle). The values lie within
the ranges of the HEC-RAS 2D User's Manual \citep{usace2024ras2d}, except for two classes
just outside them (developed open space 0.060 against 0.03--0.05; barren land 0.022 against
0.023--0.030). On 0.24\,\% of the cells, along two thin lines, the field has values of 0.045 and
0.150 instead, taken over from the 10\,\unit{m} case that the 3\,\unit{m} grid refines. The
Florida and CONUS runs use lower values for the same classes (0.030, 0.050,
0.080, and 0.120 for the four developed classes).

SERGHEI needed four changes to its source code, which the records archive contains. Three let it
compile in single precision with NetCDF input (in \texttt{netcdfIO.h}), and one makes every process look
up the rainfall at the position of a cell in the whole domain, not in its own part (in
\texttt{ComputeRain}). It uses Kokkos \citep{trott2022kokkos} and reads the rainfall as
full-resolution grids that vary in time. Each of its processes must be assigned its own GPU; otherwise
all of them run on the same one. On our cluster, its exchange between GPUs works only with the UCX
communication library \citep{shamis2015ucx}, not with the transport built into
Open~MPI \citep{gabriel2004openmpi}.

We added binary input and output to SynxFlow to reduce the time spent reading and writing large grids.
The benchmark uses binary files for the mesh, input fields, and final state in place of the text files
used by the release. We also added timers and a fallback that transfers data through CPU memory when
GPUs cannot copy directly between devices.

In the multi-GPU solver, we added a safeguard that replaces a nonfinite local time step or one below
0.01\,\unit{s} with 0.01\,\unit{s} after the CFL calculation. Neither the safeguard nor the fallback
was used in the standing-tide runs or in the masked rain-driven run. The remaining changes allow SynxFlow to compile and run with current
libraries. The underlying spatial discretization is unchanged. The records archive contains all changes.

Table~\ref{tab:versions} lists the GPU and the software behind each group of GeoSWE results, and
Table~\ref{tab:settings} gives GeoSWE's settings in the benchmark. The runs on H100 GPUs used
GeoSWE's source code of August 2026; the records archive contains the state of 29 August.

\begin{table}[!htbp]
\centering
\caption{GPU and software behind each group of GeoSWE results.}
\label{tab:versions}
\setlength{\tabcolsep}{4pt}
\begin{tabular}{@{}>{\raggedright\arraybackslash}p{0.44\linewidth}
                  >{\raggedright\arraybackslash}p{0.23\linewidth}
                  >{\raggedright\arraybackslash}p{0.27\linewidth}@{}}
\tophline
Results & GPU & Software \\
\middlehline
Benchmark and tests of Sect.~\ref{sec:benchmark}, except the next row; H100 scaling runs; Pinellas event run & H100 & CuPy 14.1.0 for CUDA~13 \\
Rain-driven case with wider active sets and with the CUDEM sea floor & L40S & CuPy 13.6.0, CUDA 12.9 \\
Florida and CONUS runs; RTX~PRO~6000 scaling runs & RTX~PRO~6000 Blackwell Server Edition (Nexus) & CuPy 14.2.0, CUDA 12.9, Open~MPI 5.0.8 \\
AMD weak-scaling runs & MI250X (Frontier) & AMD's build of CuPy 13.5.1, ROCm 7.2.0, Cray~MPICH 9.1.0 \\
\bottomhline
\end{tabular}
\end{table}

Nexus is a GPU cluster at the Georgia Institute of Technology, and Frontier is a supercomputer at the
Oak Ridge Leadership Computing Facility. The Open~MPI library on Nexus cannot pass data directly
between GPUs, so the halos go through CPU memory there. We set no register cap on the RTX~PRO~6000,
because with a cap its results are no longer exactly the same.

In the two runs with the CUDEM sea floor, the outer edge of the full rectangle also holds the
sea at its initial level. The flat-active maximum depths of the rain-driven case are the same on the
L40S and on the H100.

In the benchmark runs on several GPUs, the flat configurations compute the interior cells during the
halo exchange, and the dense configuration waits for the exchange to finish. The scaling runs compute
during the exchange in both layouts. In the benchmark, the MPI library
chooses the path of the direct transfer between GPUs. When we fixed this path in the two- and four-GPU runs
of all three configurations, no time per step changed
by more than 1.5\,\%, and the final fields were the same.

\begin{table}[!htbp]
\centering
\caption{GeoSWE's settings in the benchmark. The run scripts in the records archive give the names of
the options.}
\label{tab:settings}
\setlength{\tabcolsep}{4pt}
\begin{tabular}{@{}>{\raggedright\arraybackslash}p{0.25\linewidth}
                  >{\raggedright\arraybackslash}p{0.70\linewidth}@{}}
\tophline
Item & Setting \\
\middlehline
Time step & new after every update, with the velocity norm $V=\max(|u|,|v|)$ \\
Kernels & combined step for the dense and the flat layout \\
Register cap & 40 registers per thread; none in the runs of Fig.~\ref{fig:scaling} \\
Edge, dense and flat-full & zero gradient \\
Edge, flat-active & hybrid condition: the still-water level (2.114\,\unit{m}; 0\,\unit{m} in the rain-driven case) on ghost cells with a bed below 0\,\unit{m}, and a zero gradient on the others \\
Halo exchange & directly between GPUs; the flat layout computes the interior cells meanwhile, and the dense layout waits \\
\bottomhline
\end{tabular}
\end{table}

\begin{table}[!htbp]
\centering
\caption{Versions of the four codes in the benchmark. Table~\ref{tab:settings} gives GeoSWE's
settings.}
\label{tab:repro}
\setlength{\tabcolsep}{3.4pt}
\begin{tabular}{@{}>{\raggedright\arraybackslash}p{0.135\linewidth}
                >{\raggedright\arraybackslash}p{0.215\linewidth}
                >{\raggedright\arraybackslash}p{0.195\linewidth}
                >{\raggedright\arraybackslash}p{0.200\linewidth}
                >{\raggedright\arraybackslash}p{0.195\linewidth}@{}}
\tophline
Item & GeoSWE & TRITON & SERGHEI & SynxFlow \\
\middlehline
Version &
source code of 29 August 2026 (in the records archive) &
commit \texttt{ec35bc4} (11 November 2025), \url{code.ornl.gov/hydro/triton} &
commit \texttt{39a10f2}, \url{gitlab.com/serghei-model/serghei}, with our four changes (see text) &
version 1.0.2 (commit \texttt{738d231}), \url{github.com/SynxFlow/SynxFlow}, with our changes (see text) \\
Languages and libraries &
Python; CuPy 14.1.0 for CUDA~13; mpi4py &
C++; Kokkos, CUDA, MPI &
C++; Kokkos, CUDA, MPI, PnetCDF 1.12.3 &
C++ and CUDA; Python interface \\
Precision in the benchmark &
single &
single (option \texttt{USE\_SINGLE\_} \texttt{PRECISION}); double, its default, in the rain-driven case &
single (option \texttt{SERGHEI\_} \texttt{FP32}; its default is double) &
single (the only choice) \\
How it is run &
Python scripts (in the records archive) &
program \texttt{triton} with a text configuration file &
program \texttt{serghei} with a folder of input files; domain divided along $y$ &
Python functions \texttt{run} (one GPU) and \texttt{run\_mgpus} (several) \\
\bottomhline
\end{tabular}
\end{table}

\section{Florida application details}
\label{app:florida-details}

\subsection{The two sinks for land losses}
\label{app:florida-losses}

The two sinks of the Florida run represent drainage into the ground, which the model does not compute, and both act after the flow
update. The recession sink removes water at a constant rate from each land cell and none from
open water,
\begin{equation}
\label{eq:sink}
h_{\mathrm{new}} = \max(h_{\mathrm{old}} - f\,\Delta t,\,0), \qquad (hu,hv)\leftarrow \frac{h_{\mathrm{new}}}{h_{\mathrm{old}}}\,(hu,hv), \qquad f=5\,\unit{mm\,h^{-1}},
\end{equation}
where $h_{\mathrm{old}}\ge h_{\min}$; shallower cells are left unchanged. The depth cap acts on
7.67~million cells in closed karst basins (767\,\unit{km^2}, 0.4\,\% of the active cells): those
that lie, after the breaching, at least 4\,\unit{m} below the level at which their basin overflows,
outside open water. It lowers any deeper water there to $h_{\mathrm{t}}=0.5\,\unit{m}$,
\begin{equation}
\label{eq:cap}
h_{\mathrm{old}}>h_{\mathrm{t}}:\quad h_{\mathrm{new}}=h_{\mathrm{t}}, \qquad (hu,hv)\leftarrow \frac{h_{\mathrm{t}}}{h_{\mathrm{old}}}\,(hu,hv),
\end{equation}
and removes the excess from the model.

\subsection{Effect of the terrain conditioning and the losses}
\label{app:karst}

Table~\ref{tab:karst} compares the Florida run with two runs that leave out the sinks or the terrain
conditioning, which means the breaching and filling of the DEM. More than one
setting changes between rows, so the table does not isolate the effect of any single one. In the
first two rows, and in the comparisons of the last column, ground above 60\,\unit{m} is lowered to
60\,\unit{m}.

The Florida run does not use the soil model of the Pinellas event run. We estimated what that model would do at 2,566 random
land cells, from the soil survey (SSURGO) and the rain of the run, without flow between cells. On 28\,\% of
the land the survey puts the water table at the surface, so the model has no room for rain. By the end of the 72\,\unit{h},
the soil would be full on 65\,\% of the land, and 58\,\% of the rain would stay on the surface.

\begin{table}[!htbp]
\centering
\caption{Florida runs with different terrain conditioning and losses, on the same active cells. The
largest depth is that of the deepest water anywhere at the stated time.}
\label{tab:karst}
\begin{tabular}{@{}>{\raggedright\arraybackslash}p{0.27\linewidth} >{\raggedright\arraybackslash}p{0.27\linewidth} >{\raggedright\arraybackslash}p{0.38\linewidth}@{}}
\tophline
Run & Largest depth & Behavior \\
\middlehline
No conditioning, no sinks & 15.1\,\unit{m} ($t=27\,\unit{h}$) & water in closed basins keeps rising, because it has no outlet; we stopped the run at 27\,\unit{h} \\
Conditioning and depth cap & falls from 15\,\unit{m} to about 9\,\unit{m} by $t=35\,\unit{h}$, then rises to 20.5\,\unit{m} ($t=72\,\unit{h}$) & the cap holds in the karst basins, but water keeps rising in other closed depressions; at 72\,\unit{h} the wet area is about 2.4 times that of the run below \\
Conditioning, depth cap, and recession sink (the Florida run) & 6.85\,\unit{m} ($t=58\,\unit{h}$); 7.08\,\unit{m} ($t=72\,\unit{h}$) & the flood recedes after the storm, while the Chipola River still rises at 72\,\unit{h}; the flood volume is 25\,\% (58\,\unit{h}) and 40\,\% (72\,\unit{h}) lower than with the cap only \\
\bottomhline
\end{tabular}
\end{table}

\ifdefined\FloatBarrier\FloatBarrier\fi
\subsection{Summary of the Florida run}
\label{app:florida-summary}

Table~\ref{tab:florida-summary} summarizes the Florida run. The wall time covers the time stepping, including the depth fields written
during it; Appendix~\ref{app:workflow} gives the cost of the preparation.

\begin{table}[!htbp]
\centering
\caption{Summary of the Florida run at 10\,\unit{m}. The mesh files are built from the input data
on the full rectangle.}
\label{tab:florida-summary}
\setlength{\tabcolsep}{4pt}
\begin{tabular}{@{}>{\raggedright\arraybackslash}p{0.235\linewidth}
                  >{\raggedright\arraybackslash}p{0.725\linewidth}@{}}
\tophline
Quantity & Value \\
\middlehline
\multicolumn{2}{@{}l}{\textit{Domain}} \\
Resolution, projection & 10\,\unit{m}, EPSG:3086 (Florida GDL Albers)\\
Rectangle              & $78{,}064\times73{,}896 = 5.77$~billion cells\\
Active cells           & 1.78~billion (31\,\% of the rectangle; land and nearshore water)\\
Initial state          & water at rest up to 0.20\,\unit{m}, dry land above\\
Simulated time         & 72\,\unit{h} of Hurricane Helene from 25 September 2024, 00:00\,UTC (landfall in the Big Bend at about $t=51\,\unit{h}$) \\[1.5mm]
\multicolumn{2}{@{}l}{\textit{GPUs and memory}} \\
GPUs                 & 4 NVIDIA RTX~PRO~6000 Blackwell Server Edition (1 node)\\
Division             & four strips with equal numbers of active cells (differences up to 0.02\,\%)\\
Cells per GPU        & 444~million active, 444.3~million stored with the halo\\
Memory on first GPU       & 15.8\,\unit{GB} after loading, 22.4\,\unit{GB} during the run\\
Memory on all GPUs   & 90\,\unit{GB} during the run, recorded by the job scheduler \\[1.5mm]
\multicolumn{2}{@{}l}{\textit{Time stepping}} \\
Steps                & 666,790\\
Wall time per step   & 36.9\,\unit{ms} on average, 26 to 43\,\unit{ms} from hour to hour; 28.7\,\unit{ms} without the output\\
$\Delta t$ at rest   & 0.82\,\unit{s}\\
$\Delta t$ during the flood & 0.24 to 0.35\,\unit{s} (hourly means from hour 36, limited by the flow velocity)\\
Wall time            & 24,608\,\unit{s} $=$ 6.8\,\unit{h} (10.5 times faster than real time), of which 5,490\,\unit{s} for 73 depth fields\\
Largest depth        & 3.8\,\unit{m} at the start, 6.85\,\unit{m} at $t=58\,\unit{h}$, 7.08\,\unit{m} at $t=72\,\unit{h}$ (Chipola River, still rising) \\[1.5mm]
\multicolumn{2}{@{}l}{\textit{Land losses}} \\
Recession sink     & 5\,\unit{mm\,h^{-1}} on land, none over open water (Eq.~(\ref{eq:sink}))\\
Depth cap          & $h_{\mathrm{t}}=0.5\,\unit{m}$ on 7.67~million cells in closed karst basins (Eq.~(\ref{eq:cap}))\\
\bottomhline
\end{tabular}
\end{table}

\begin{table}[!htbp]
\ContinuedFloat
\centering
\caption{Continued: checkpoints, start-up, and input data of the Florida run.}
\setlength{\tabcolsep}{4pt}
\begin{tabular}{@{}>{\raggedright\arraybackslash}p{0.235\linewidth}
                  >{\raggedright\arraybackslash}p{0.725\linewidth}@{}}
\tophline
Quantity & Value \\
\middlehline
\multicolumn{2}{@{}l}{\textit{Checkpoints and start-up}} \\
Checkpoints         & every 6\,\unit{h} of simulated time, $4\times5.3\,\unit{GB}=21\,\unit{GB}$ each\\
Start-up            & 37\,\unit{s} before and after the time stepping, of which 18\,\unit{s} to read 62\,\unit{GB} of mesh files and load 444.3~million cells per GPU \\[1.5mm]
\multicolumn{2}{@{}l}{\textit{Input data on the full rectangle}} \\
Bed                 & USGS 3DEP \citep{usgs3dep} 10\,\unit{m}, conditioned by breaching and filling; the nearshore bed deepens with the distance from the shore, to $-0.55\,\unit{m}$ at the ring (no bathymetric data); 23\,\unit{GB}\\
Land cover          & NLCD 2021 \citep{dewitz2023nlcd}, 10\,\unit{m}; 5.8\,\unit{GB}\\
Masks               & active cells and karst basins; 5.8\,\unit{GB} each\\
Coastal ring        & 855,850 cells, 24 NOAA CO-OPS gauges \citep{noaacoops}; 102\,\unit{MB}\\
Rainfall            & MRMS \citep{zhang2016mrms}, 145 time slices of 512,050 values; 0.30\,\unit{GB}, kept in CPU memory. Active cells outside this grid (2.7\,\%, up to 22\,\unit{km} away, all in Alabama and Georgia) take the nearest value\\
Mesh files          & 62\,\unit{GB} ($4\times15.5\,\unit{GB}$)\\
\bottomhline
\end{tabular}
\end{table}

\section{CONUS application details}
\label{app:conus-details}

This appendix adds to Sect.~\ref{sec:conus} a check of areas without rain, a summary of the run, the
exchange with the sea over time, and the vertical datums of the gauges.

\subsection{Check of areas without rain}
\label{app:conus-check}

Where no rain has fallen and no water has arrived, nothing should change. After about 2\,\unit{h} of
simulated time, 7.74~billion cells had received no rain and lay at least 30\,\unit{km} from the
coastal ring. Of those that were dry at the start, 99.99\,\% were still dry to within
1\,\unit{mm}, and the water level of the others had changed by no more than one rounding step of
the saved 16-bit fields. Water can cross the edge of this region, so this is not an exact
balance.

\subsection{Summary of the CONUS run}
\label{app:conus-run}

Table~\ref{tab:conus-summary} summarizes the CONUS run in the same way as
Table~\ref{tab:florida-summary}.

\begin{table}[!htbp]
\centering
\caption{Summary of the CONUS run at 30\,\unit{m}. The mesh files are built from the input data and
replace them during the run.}
\label{tab:conus-summary}
\setlength{\tabcolsep}{4pt}
\begin{tabular}{@{}>{\raggedright\arraybackslash}p{0.235\linewidth}
                  >{\raggedright\arraybackslash}p{0.725\linewidth}@{}}
\tophline
Quantity & Value \\
\middlehline
\multicolumn{2}{@{}l}{\textit{Domain}} \\
Resolution, projection & 30\,\unit{m}, EPSG:5070 (CONUS Albers, the projection of NLCD)\\
Rectangle              & $154{,}180\times97{,}279 = 15.00$~billion cells, the extent of the land-cover data\\
Rectangle of the input files & $197{,}456\times104{,}152 = 20.57$~billion cells; 0.1\,\% of the active cells lie in its margin\\
Active cells           & 8.88~billion (59\,\% of the rectangle; land and water, including the 1.86~million cells of the ring)\\
Simulated time         & 72\,\unit{h} of Hurricane Helene from 25 September 2024, 00:00\,UTC \\[1.5mm]
\multicolumn{2}{@{}l}{\textit{GPUs and memory}} \\
GPUs                 & 8 NVIDIA RTX~PRO~6000 Blackwell Server Edition (1 node)\\
Division             & eight strips with equal numbers of active cells (differences below 0.05\,\%)\\
Cells per GPU        & 1,110~million active, 1,113.1~million stored with the halo\\
Memory on first GPU       & 48.1\,\unit{GB} after loading, 55.9\,\unit{GB} during the run\\
Memory on all GPUs   & 442\,\unit{GB} during the run, recorded by the job scheduler (55.3\,\unit{GB} per GPU on average) \\[1.5mm]
\multicolumn{2}{@{}l}{\textit{Time stepping}} \\
Steps                & 382,557\\
Wall time per step   & 84\,\unit{ms} on average, 57 to 94\,\unit{ms} from hour to hour; 63\,\unit{ms} without the output\\
$\Delta t$ at rest   & 1.83\,\unit{s} (set by the deepest cell, 6.85\,\unit{m} in the St.~Lawrence estuary)\\
$\Delta t$ during the flood & 0.62 to 0.75\,\unit{s} (hourly means from hour 6, limited by the flow velocity)\\
Wall time            & 31,968\,\unit{s} $=$ 8.9\,\unit{h} (8.1 times faster than real time), of which 7,688\,\unit{s} for 73 depth fields\\
Largest depth        & 6.85\,\unit{m} at rest, 35.9\,\unit{m} at $t=72\,\unit{h}$ (in a reservoir without an outlet in the model, not a physical flood depth) \\[1.5mm]
\multicolumn{2}{@{}l}{\textit{Water balance}} \\
Land losses          & none; the rain stays on the surface until it flows out at the edges of the domain\\
Sea                  & the open ocean is not simulated; the coastal ring, 500\,\unit{m} offshore, is the seaward boundary\\
Saved fields         & hourly depths in 16-bit numbers; $\Delta h=h(t)-h(t_0)$ is neither a calibrated hindcast nor an upper bound\\
\bottomhline
\end{tabular}
\end{table}

\begin{table}[!htbp]
\ContinuedFloat
\centering
\caption{Continued: checkpoints, start-up, and input data of the CONUS run.}
\setlength{\tabcolsep}{4pt}
\begin{tabular}{@{}>{\raggedright\arraybackslash}p{0.235\linewidth}
                  >{\raggedright\arraybackslash}p{0.725\linewidth}@{}}
\tophline
Quantity & Value \\
\middlehline
\multicolumn{2}{@{}l}{\textit{Checkpoints and start-up}} \\
Checkpoints          & every 6\,\unit{h} of simulated time, $8\times13.3\,\unit{GB}\approx107\,\unit{GB}$ each\\
Start-up             & 109\,\unit{s} before and after the time stepping, of which 66\,\unit{s} to read 479\,\unit{GB} of the mesh files$^{\mathrm{a}}$ and load 1,113.1~million cells per GPU \\[1.5mm]
\multicolumn{2}{@{}l}{\textit{Input data on the rectangle of the input files}} \\
Bed                  & USGS 3DEP \citep{usgs3dep} 30\,\unit{m}, conditioned by breaching and filling, with closed pits smaller than 1\,\unit{km^2} and at least 4\,\unit{m} deep filled; the nearshore bed deepens with the distance from the shore (no bathymetric data); 82\,\unit{GB}\\
Land cover           & NLCD 2021 \citep{dewitz2023nlcd}, 30\,\unit{m}; 21\,\unit{GB}\\
Mask                 & land, inland water, and the nearshore band inside the ring; low ground connected to the sea counts as sea, which leaves out 89\,\unit{km^2} of developed land in New Orleans; 21\,\unit{GB}\\
Coastal ring         & 1.86~million cells, 185 NOAA CO-OPS gauges \citep{noaacoops}; 1.6\,\unit{GB}\\
Rainfall             & MRMS \citep{zhang2016mrms}, 145 time slices of 14.68~million values; 8.5\,\unit{GB}, kept in CPU memory. Missing, negative, and values above 1,000\,\unit{mm\,h^{-1}} are set to zero\\
Mesh files           & 550\,\unit{GB} ($8\times69\,\unit{GB}$)\\
\bottomhline
\end{tabular}
\belowtable{$^{\mathrm{a}}$ The files also hold fields for storage below the grid scale, which this run does not use and
does not read.}
\end{table}

\subsection{Exchange with the sea over time}
\label{app:conus-exchange}

\begin{figure}[!htbp]
  \centering
  \includegraphics[width=\linewidth]{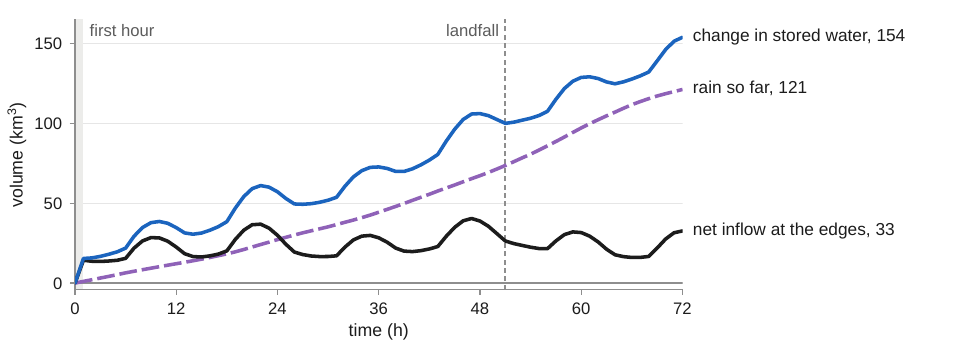}
  \caption{Water balance of the CONUS run, from the saved hourly fields: change in stored water, rain
  fallen so far, and their difference, the inferred net inflow through the edges of the domain. In the
  first hour, the water near the shore adjusts to the gauge levels. The net inflow rises and falls with the tide, about twice a day. Its average over a
  tidal cycle stays between 20 and 30\,\unit{km^3}, and it ends at 33\,\unit{km^3} of the total gain of
  154\,\unit{km^3}.}
  \label{fig:conus-budget}
\end{figure}

Figure~\ref{fig:conus-budget} shows the cumulative net inflow inferred from the water
balance. We subtract the cumulative rainfall from the change in storage over the same active
cells, using the prepared rainfall tables and the saved hourly depth fields. The estimated
rounding error from storing depths at 16-bit precision is 0.11\,\unit{km^3} for the first and
last fields together, or 0.3\,\% of the final difference of 32.8\,\unit{km^3}. This estimate
uses a relative rounding bound of $2^{-11}$ for normal values. It excludes any mass error
in the solver itself, which we cannot separate from boundary exchange without measuring the
boundary fluxes directly.

\subsection{Vertical datums of the coastal gauges}
\label{app:datum}

The gauges of the CONUS coastal ring refer to two vertical datums. Our query to CO-OPS
returned 259 stations. We leave out the 52 gauges of the Great
Lakes and the St.~Lawrence River, whose levels lie roughly 74 to
183\,\unit{m} above sea level. Another 22, on distant islands and on the Columbia River, are never among the
four gauges nearest to a ring cell and so have no influence. The remaining 185 gauges give levels from $-2.95$ to
+3.31\,\unit{m} on the ring.

Of these gauges, 151 report in NAVD~88, the vertical datum of the DEM, and 34, for which CO-OPS publishes
no level in NAVD~88, in local mean sea level. We do not convert between the two, so these 34 gauges carry their local offset into the ring.

\end{document}